\documentclass[mnsc,nonblindrev]{informs3}


\OneAndAHalfSpacedXI

\let\theoremstyle\relax
\usepackage[utf8]{inputenc}
\usepackage{amssymb,amsmath,amsthm,amsbsy}

\makeatletter
\gdef\th@TH{%
  \def\theorem@headerfont{\normalfont\TheoremHeaderFont}%
  \thm@preskip=6pt plus 3pt minus 2pt\relax
  \thm@postskip=6pt plus 3pt minus 2pt\relax
  \if@MOOR\labelsep1em\else\labelsep0.5em\fi
  \def\@begintheorem##1##2[##3]{\normalfont\TheoremTextFont
    \def\@tempa{##3}%
    \item[\if@OPRE\else\hspace*{1em}\fi\hskip\labelsep
      \theorem@headerfont ##1\ ##2%
      \ifx\@tempa\@empty .\else\ {\bfseries(##3)}.\fi]}%
}
\gdef\th@EX{%
  \def\theorem@headerfont{\normalfont\ExampleHeaderFont}%
  \thm@preskip=6pt plus 3pt minus 2pt\relax
  \thm@postskip=6pt plus 3pt minus 2pt\relax
  \if@MOOR\labelsep1em\else\labelsep0.5em\fi
  \def\@begintheorem##1##2[##3]{\normalfont\ExampleTextFont
    \def\@tempa{##3}%
    \item[\if@OPRE\else\hspace*{1em}\fi\hskip\labelsep
      \theorem@headerfont ##1\ ##2%
      \ifx\@tempa\@empty .\else\ {(##3)}.\fi]}%
}
\makeatother

\usepackage{mathtools}
\usepackage{natbib}
\bibpunct[, ]{(}{)}{,}{a}{}{,}%
\def\bibfont{\small}%

\EquationsNumberedThrough
\MANUSCRIPTNO{}

\usepackage{graphicx}
\usepackage{microtype}
\usepackage{tikz}
\usepackage{pgfplots}
\usepackage{xcolor}
\usepackage{booktabs}
\usepackage{array}
\usepackage{hyperref}
\usepackage[nameinlink,capitalise,noabbrev]{cleveref}

\pgfplotsset{compat=1.18}
\usetikzlibrary{arrows.meta,positioning}
\definecolor{navy}{RGB}{26,71,131}
\definecolor{rust}{RGB}{166,64,22}
\definecolor{teal}{RGB}{0,105,94}

\hypersetup{
  colorlinks=true,
  linkcolor={red!50!black},
  citecolor={blue!50!black},
  urlcolor={blue!50!black},
  pdftitle={Robust Multi-Unit Auctions}
}
\hypersetup{pdfauthor={Jerry Anunrojwong}}
\allowdisplaybreaks[1]

\theoremstyle{TH}
\newtheorem{theorem}{Theorem}
\newtheorem{proposition}{Proposition}
\newtheorem{lemma}{Lemma}
\newtheorem{corollary}{Corollary}
\theoremstyle{EX}
\newtheorem{definition}{Definition}
\newtheorem{example}{Example}

\newcommand{\E}{\mathbb{E}}
\newcommand{\Prob}{\mathbb{P}}
\newcommand{\one}{\mathbf{1}}
\newcommand{\dd}{\,\mathrm{d}}
\newcommand{\Bin}{\operatorname{Bin}}
\newcommand{\Rev}{\operatorname{Rev}}
\newcommand{\Bench}{\operatorname{Bench}}
\newcommand{\Loss}{\mathcal{R}}
\newcommand{\calM}{\mathcal{M}}
\newcommand{\calF}{\mathcal{F}}
\newcommand{\Vick}{\mathsf{Vick}}
\newcommand{\Pool}{\mathsf{Pool}}
\newcommand{\Std}{\mathrm{std}}
\newcommand{\Rand}{\mathrm{rand}}
\newcommand{\Det}{\mathrm{det}}
\newcommand{\VS}{V_{\Std}}
\newcommand{\VR}{V_{\Rand}}
\newcommand{\VD}{V_{\Det}}

\newcommand{\astd}{\alpha_{\Std}}
\newcommand{\arand}{\alpha_{\Rand}}
\newcommand{\adet}{\alpha_{\Det}}
\newcommand{\HV}{H_{\mathrm V}}
\newcommand{\HP}{H_{\mathrm P}}
\newcommand{\alo}{\underline{a}}
\newcommand{\ahi}{\overline{a}}
\newcommand{\Fstar}{F^\star}
\newcommand{\qstar}{q^\star}
\newcommand{\sstar}{s^\star}
\newcommand{\Mstar}{M^\star}
\newcommand{\Fp}{\widetilde F_{\pi,r}}
\newcommand{\vmi}{v_{-i}}
\newcommand{\pos}[1]{\left[#1\right]_+}

\makeatletter
\newcommand{\companioncontents}{%
  \begingroup
  \SingleSpacedXI\small
  \setlength{\parskip}{0pt}%
  \let\linkedCref\Cref\def\Cref##1{\linkedCref*{##1}}%
  \let\linkedref\ref\def\ref##1{\linkedref*{##1}}%
  \def\@pnumwidth{3.6em}\def\@tocrmarg{4.6em}%
  \def\l@section##1##2{%
    \ifnum\c@tocdepth>\z@
      \addpenalty\@secpenalty\addvspace{9pt}%
      \@tempdima 1.7em
      {\parindent\z@\leftskip1.5em\rightskip\@tocrmarg\parfillskip-\rightskip
       \leavevmode\bfseries\advance\leftskip\@tempdima\hskip-\@tempdima
       ##1\nobreak\hfil\nobreak\hb@xt@\@pnumwidth{\hss##2}\par}%
    \fi}%
  \def\l@subsection{\@dottedtocline{2}{3.2em}{2.3em}}%
  \@starttoc{toc}%
  \endgroup}
\makeatother
\AtBeginDocument{\addtocontents{toc}{\protect\setcounter{tocdepth}{0}}}

\newcommand{\proofhead}[1]{\par\addvspace{6pt}\noindent\phantomsection\textit{#1}\enspace\ignorespaces}
\makeatletter
\newcommand{\ps@companion}{%
  \let\@oddhead\@empty\let\@evenhead\@empty
  \def\@oddfoot{\raisebox{-24pt}[0pt][0pt]{\hbox to\textwidth{\normalfont\normalsize\hfil\thepage\hfil}}}\let\@evenfoot\@oddfoot}
\newcommand{\companionstyle}{%
  \SingleSpacedXI\normalsize
  \def\@seccntformat##1{\csname the##1\endcsname\hskip1em\relax}%
  \let\@appseccntformat\@seccntformat
  \def\th@TH{\th@plain\thm@preskip=9pt plus 2pt minus 1pt\relax\thm@postskip=\thm@preskip}%
  \def\th@EX{\th@definition\thm@preskip=9pt plus 2pt minus 1pt\relax\thm@postskip=\thm@preskip}%
  \def\section{\@startsection{section}{1}{\z@}{-18pt plus -5pt minus -2pt}{9pt plus 1pt}{\Large\bfseries\RAGG}}%
  \def\subsection{\@startsection{subsection}{2}{\z@}{-13pt plus -4pt minus -1pt}{6pt plus 1pt}{\large\bfseries\RAGG}}%
  \def\paragraph{\@startsection{paragraph}{4}{\z@}{6pt plus 2pt minus 1pt}{-0.5em}{\normalsize\bfseries}}}
\makeatother

\def\supplycuts{1/0.0536114/0.059228,2/0.0914109/0.1055919,3/0.1328555/0.1615208,4/0.1769799/0.2287225,5/0.2230944/0.311092,6/0.2706186/0.417159,7/0.3190292/0.5707253}
\def\switchpoint{0.8525868}

\def\plotVick{%
(0.3,0) (0.314,0.0231519) (0.328,0.0459419) (0.342,0.0683723) (0.3447382,0.0727175)%
(0.356,0.0904466) (0.37,0.1121693) (0.384,0.1335457) (0.398,0.1545814) (0.412,0.1752826)%
(0.426,0.1956558) (0.44,0.2157075) (0.454,0.2354447) (0.468,0.254874) (0.482,0.2740025)%
(0.496,0.2928368) (0.51,0.3113839) (0.524,0.3296505) (0.538,0.347643) (0.552,0.3653682)%
(0.566,0.3828323) (0.58,0.4000415) (0.594,0.4170021) (0.608,0.4337199) (0.622,0.4502008)%
(0.636,0.4664505) (0.65,0.4824744) (0.664,0.4982779) (0.678,0.5138663) (0.692,0.5292447)%
(0.706,0.5444179) (0.72,0.5593907) (0.734,0.5741679) (0.748,0.5887539) (0.762,0.6031532)%
(0.776,0.6173699) (0.79,0.6314082) (0.804,0.6452722) (0.818,0.6589656) (0.832,0.6724924)%
(0.846,0.6858562) (0.8525868,0.6920883)%
}
\def\plotPool{%
(0.8525868,0.6920883) (0.86,0.7086683) (0.874,0.7396139) (0.888,0.7701025) (0.902,0.8001578)%
(0.916,0.8298014) (0.93,0.8590528) (0.944,0.8879297) (0.958,0.9164486) (0.972,0.9446243)%
(0.986,0.9724706) (1,1)%
}
\def\plotRand{%
(0.3,0.3272884) (0.314,0.3272884) (0.328,0.3272884) (0.342,0.3272884) (0.3447382,0.3272884)%
(0.356,0.3296231) (0.37,0.3373306) (0.384,0.3484235) (0.398,0.3616812) (0.412,0.3763615)%
(0.426,0.3919893) (0.44,0.4082475) (0.454,0.4249172) (0.468,0.4418438) (0.482,0.4589155)%
(0.496,0.47605) (0.51,0.4931864) (0.524,0.5102786) (0.538,0.5272919) (0.552,0.5441998)%
(0.566,0.5609823) (0.58,0.5776242) (0.594,0.5941139) (0.608,0.6104431) (0.622,0.6266053)%
(0.636,0.6425963) (0.65,0.6584131) (0.664,0.674054) (0.678,0.689518) (0.692,0.7048051)%
(0.706,0.7199158) (0.72,0.734851) (0.734,0.7496122) (0.748,0.764201) (0.762,0.7786194)%
(0.776,0.7928695) (0.79,0.8069534) (0.804,0.8208737) (0.818,0.8346328) (0.832,0.8482332)%
(0.846,0.8616775) (0.8525868,0.8679496) (0.86,0.8749683) (0.874,0.8881081) (0.888,0.9010997)%
(0.902,0.9139456) (0.916,0.9266483) (0.93,0.9392104) (0.944,0.9516346) (0.958,0.9639231)%
(0.972,0.9760786) (0.986,0.9881035) (1,1)%
}
\def\plotOptTail{%
(0.3,1) (0.314,0.955414) (0.328,0.9146341) (0.342,0.877193) (0.3447382,0.8702257)%
(0.356,0.8426966) (0.37,0.8108108) (0.384,0.78125) (0.398,0.7537688) (0.412,0.7281553)%
(0.426,0.7042254) (0.44,0.6818182) (0.454,0.660793) (0.468,0.6410256) (0.482,0.6224066)%
(0.496,0.6048387) (0.51,0.5882353) (0.524,0.5725191) (0.538,0.5576208) (0.552,0.5434783)%
(0.566,0.5300353) (0.58,0.5172414) (0.594,0.5050505) (0.608,0.4934211) (0.622,0.4823151)%
(0.636,0.4716981) (0.65,0.4615385) (0.664,0.4518072) (0.678,0.4424779) (0.692,0.433526)%
(0.706,0.4249292) (0.72,0.4166667) (0.734,0.4087193) (0.748,0.4010695) (0.762,0.3937008)%
(0.776,0.3865979) (0.79,0.3797468) (0.804,0.3731343) (0.818,0.3667482) (0.832,0.3605769)%
(0.846,0.3546099) (0.8525868,0.3518703) (0.86,0.3488372) (0.874,0.3432494) (0.888,0.3378378)%
(0.902,0.3325942) (0.916,0.3275109) (0.93,0.3225806) (0.944,0.3177966) (0.958,0.3131524)%
(0.972,0.308642) (0.986,0.3042596) (1,0.3)%
}
\def\plotRandTail{%
(0.3,0.7774215) (0.314,0.7774215) (0.328,0.7774215) (0.342,0.7774215) (0.3447382,0.7774215)%
(0.356,0.7528282) (0.37,0.7243428) (0.384,0.6979345) (0.398,0.673384) (0.412,0.6505021)%
(0.426,0.6291241) (0.44,0.6091065) (0.454,0.5903235) (0.468,0.5726642) (0.482,0.5560308)%
(0.496,0.5403364) (0.51,0.5255036) (0.524,0.5114635) (0.538,0.498154) (0.552,0.4855197)%
(0.566,0.4735103) (0.58,0.4620808) (0.594,0.45119) (0.608,0.4408007) (0.622,0.4308792)%
(0.636,0.4213944) (0.65,0.4123182) (0.664,0.4036248) (0.678,0.3952903) (0.692,0.3872931)%
(0.706,0.3796131) (0.72,0.3722317) (0.734,0.3651319) (0.748,0.3582979) (0.762,0.351715)%
(0.776,0.3453697) (0.79,0.3392492) (0.804,0.3333419) (0.818,0.3276367) (0.832,0.3221236)%
(0.846,0.316793) (0.8525868,0.3143455) (0.86,0.3116359) (0.874,0.306644) (0.888,0.3018095)%
(0.902,0.2971251) (0.916,0.2925839) (0.93,0.2881794) (0.944,0.2839056) (0.958,0.2797566)%
(0.972,0.2757272) (0.986,0.2718122) (1,0.2680068)%
}
\def\plotRatioOne{%
(0,0) (0.0002,0.1435234) (0.001,0.1828767) (0.0025,0.214606) (0.005,0.2452617)%
(0.01,0.2836346) (0.015,0.3106033) (0.02,0.3321639) (0.03,0.3665027) (0.04,0.3940512)%
(0.06,0.4380445) (0.08,0.4734012) (0.1,0.503472) (0.13,0.5420672) (0.16,0.5752978)%
(0.19,0.6047275) (0.22,0.6312928) (0.25,0.6556054) (0.28,0.67809) (0.31,0.6990552)%
(0.34,0.7187329) (0.37,0.7373031) (0.4,0.7549079) (0.43,0.7716625) (0.46,0.7876611)%
(0.49,0.8029822) (0.52,0.8176921) (0.55,0.831847) (0.58,0.8454954) (0.61,0.8586793)%
(0.64,0.8714351) (0.67,0.8837952) (0.7,0.895788) (0.73,0.9074388) (0.76,0.9187702)%
(0.79,0.9298026) (0.82,0.9405542) (0.85,0.9510417) (0.88,0.96128) (0.91,0.971283)%
(0.94,0.9810631) (0.97,0.9906319) (1,1)%
}
\def\plotRatioTwo{%
(0,0) (0.0002,0.1261935) (0.001,0.1583545) (0.0025,0.1852242) (0.005,0.2123738)%
(0.01,0.2471705) (0.015,0.2720433) (0.02,0.2921806) (0.03,0.324713) (0.04,0.351214)%
(0.06,0.3942489) (0.08,0.4294426) (0.1,0.4597773) (0.13,0.4992229) (0.16,0.5336203)%
(0.19,0.5643993) (0.22,0.5924242) (0.25,0.6182639) (0.28,0.6423166) (0.31,0.6648731)%
(0.34,0.686154) (0.37,0.7063307) (0.4,0.72554) (0.43,0.7438927) (0.46,0.7614804)%
(0.49,0.7783794) (0.52,0.7946545) (0.55,0.8103609) (0.58,0.8255464) (0.61,0.8402524)%
(0.64,0.8545153) (0.67,0.8683671) (0.7,0.8818363) (0.73,0.8949482) (0.76,0.9077255)%
(0.79,0.9201888) (0.82,0.9323565) (0.85,0.9442454) (0.88,0.9558708) (0.91,0.9672466)%
(0.94,0.9783858) (0.97,0.9892999) (1,1)%
}
\def\plotRatioFour{%
(0,0) (0.0002,0.1141856) (0.001,0.1398947) (0.0025,0.1604637) (0.005,0.1805447)%
(0.01,0.2063708) (0.015,0.2252159) (0.02,0.2408186) (0.03,0.2668762) (0.04,0.2890663)%
(0.06,0.3274231) (0.08,0.3613195) (0.1,0.3915043) (0.13,0.4315109) (0.16,0.4670692)%
(0.19,0.4993974) (0.22,0.5292376) (0.25,0.5570821) (0.28,0.5832779) (0.31,0.6080804)%
(0.34,0.6316843) (0.37,0.6542421) (0.4,0.6758762) (0.43,0.6966864) (0.46,0.7167553)%
(0.49,0.7361528) (0.52,0.754938) (0.55,0.7731617) (0.58,0.7908681) (0.61,0.8080958)%
(0.64,0.8248787) (0.67,0.8412468) (0.7,0.857227) (0.73,0.8728432) (0.76,0.8881171)%
(0.79,0.9030682) (0.82,0.9177143) (0.85,0.9320714) (0.88,0.9461543) (0.91,0.9599767)%
(0.94,0.9735509) (0.97,0.9868885) (1,1)%
}
\def\plotRatioSix{%
(0,0) (0.0002,0.1086051) (0.001,0.1316096) (0.0025,0.1496571) (0.005,0.1669785)%
(0.01,0.1888344) (0.015,0.2044914) (0.02,0.2172733) (0.03,0.2382635) (0.04,0.2557969)%
(0.06,0.2853973) (0.08,0.3109254) (0.1,0.3341058) (0.13,0.3662052) (0.16,0.3963382)%
(0.19,0.425295) (0.22,0.4535499) (0.25,0.4814134) (0.28,0.5090987) (0.31,0.5363248)%
(0.34,0.5625106) (0.37,0.5877706) (0.4,0.6122057) (0.43,0.635899) (0.46,0.6589199)%
(0.49,0.681327) (0.52,0.7031704) (0.55,0.7244936) (0.58,0.7453343) (0.61,0.7657258)%
(0.64,0.7856973) (0.67,0.805275) (0.7,0.8244824) (0.73,0.8433405) (0.76,0.8618684)%
(0.79,0.8800834) (0.82,0.8980012) (0.85,0.9156363) (0.88,0.9330019) (0.91,0.9501102)%
(0.94,0.9669725) (0.97,0.9835992) (1,1)%
}
\def\plotRatioEight{%
(0,0) (0.0002,0.105073) (0.001,0.1264581) (0.0025,0.1430315) (0.005,0.1587726)%
(0.01,0.1784067) (0.015,0.1923186) (0.02,0.2035821) (0.03,0.2218988) (0.04,0.23703)%
(0.06,0.2622324) (0.08,0.2836293) (0.1,0.3027931) (0.13,0.3289235) (0.16,0.3530349)%
(0.19,0.3758365) (0.22,0.3977523) (0.25,0.4190598) (0.28,0.4399539) (0.31,0.4605784)%
(0.34,0.4810445) (0.37,0.5014411) (0.4,0.5218415) (0.43,0.5423082) (0.46,0.5628955)%
(0.49,0.5836519) (0.52,0.6046218) (0.55,0.6258461) (0.58,0.6473635) (0.61,0.6692113)%
(0.64,0.6914256) (0.67,0.7140421) (0.7,0.7370962) (0.73,0.7606236) (0.76,0.7846603)%
(0.79,0.8092433) (0.82,0.8344105) (0.85,0.860201) (0.88,0.8866558) (0.91,0.9138173)%
(0.94,0.9417301) (0.97,0.9704411) (1,1)%
}

\def\plotClassFloor{%
(0,0) (0.0002,0.0019585) (0.001,0.0069797) (0.0025,0.0143154) (0.005,0.0245463)%
(0.01,0.0418662) (0.015,0.0570237) (0.02,0.0708681) (0.03,0.095967) (0.04,0.118689)%
(0.06,0.1594429) (0.08,0.1959005) (0.1,0.2293102) (0.13,0.2751896) (0.16,0.3171969)%
(0.19,0.356194) (0.22,0.3927504) (0.25,0.427269) (0.28,0.4600483) (0.31,0.4913181)%
(0.34,0.52126) (0.37,0.5500207) (0.4,0.5777212) (0.43,0.6044625) (0.46,0.6303302)%
(0.49,0.6553978) (0.52,0.6797285) (0.55,0.703378) (0.58,0.7263946) (0.61,0.7488217)%
(0.64,0.7706974) (0.67,0.7920562) (0.7,0.8129289) (0.73,0.8333434) (0.76,0.853325)%
(0.79,0.8728969) (0.82,0.8920801) (0.85,0.9108939) (0.88,0.9293561) (0.91,0.9474833)%
(0.94,0.9652904) (0.97,0.9827916) (1,1)%
}
\def\plotClassRand{%
(0,0) (0.0002,0.107677) (0.001,0.1302491) (0.0025,0.1479005) (0.005,0.1647947)%
(0.01,0.1860462) (0.015,0.2012257) (0.02,0.2135902) (0.03,0.2338416) (0.04,0.2507069)%
(0.06,0.2790739) (0.08,0.3034299) (0.1,0.3254554) (0.13,0.3558021) (0.16,0.3841076)%
(0.19,0.4111153) (0.22,0.4372566) (0.25,0.4628004) (0.28,0.4879205) (0.31,0.51273)%
(0.34,0.5373006) (0.37,0.561674) (0.4,0.5858696) (0.43,0.6098888) (0.46,0.6337185)%
(0.49,0.6573341) (0.52,0.6807004) (0.55,0.703774) (0.58,0.7265038) (0.61,0.7488325)%
(0.64,0.7706974) (0.67,0.7920562) (0.7,0.8129289) (0.73,0.8333434) (0.76,0.853325)%
(0.79,0.8728969) (0.82,0.8920801) (0.85,0.9108939) (0.88,0.9293561) (0.91,0.9474833)%
(0.94,0.9652904) (0.97,0.9827916) (1,1)%
}
\def\plotLargeHalf{%
(0,0.7821883) (0.04,0.7791574) (0.08,0.7759955) (0.12,0.772692) (0.16,0.7692348)%
(0.2,0.7656104) (0.24,0.7618032) (0.28,0.7577956) (0.32,0.753567) (0.36,0.7490938)%
(0.4,0.744348) (0.44,0.7392967) (0.48,0.7339005) (0.52,0.7281117) (0.56,0.7218718)%
(0.6,0.7151077) (0.64,0.7077263) (0.68,0.6996066) (0.72,0.6905859) (0.76,0.6804383)%
(0.8,0.6688341) (0.84,0.6552608) (0.88,0.6388444) (0.92,0.6212085) (0.96,0.6052077)%
(1,0.5906161)%
}
\def\stdLargeHalf{0.5906161}
\def\plotLargeQuarter{%
(0,0.623618) (0.04,0.6188158) (0.08,0.6138235) (0.12,0.6086268) (0.16,0.6032095)%
(0.2,0.5975533) (0.24,0.5916377) (0.28,0.5854392) (0.32,0.5789308) (0.36,0.5720816)%
(0.4,0.5648554) (0.44,0.5572098) (0.48,0.5490945) (0.52,0.540449) (0.56,0.5311999)%
(0.6,0.5212562) (0.64,0.5105033) (0.68,0.4987932) (0.72,0.4859582) (0.76,0.4735168)%
(0.8,0.4622886) (0.84,0.4520916) (0.88,0.4427794) (0.92,0.4342327) (0.96,0.4263533)%
(1,0.4190598)%
}
\def\stdLargeQuarter{0.4190598}
\def\plotLargeTenth{%
(0,0.4759631) (0.04,0.4700553) (0.08,0.4639413) (0.12,0.4576069) (0.16,0.4510363)%
(0.2,0.4442118) (0.24,0.4371135) (0.28,0.4297189) (0.32,0.4220025) (0.36,0.413935)%
(0.4,0.4054828) (0.44,0.3966065) (0.48,0.3872601) (0.52,0.3773886) (0.56,0.3672735)%
(0.6,0.358197) (0.64,0.3501035) (0.68,0.3428271) (0.72,0.3362383) (0.76,0.3302348)%
(0.8,0.3247342) (0.84,0.3196694) (0.88,0.3149853) (0.92,0.3106358) (0.96,0.3065827)%
(1,0.3027931)%
}
\def\stdLargeTenth{0.3027931}

\makeatletter\newcommand{\keepwithtable}{\@beginparpenalty=10000 }\makeatother
\begin{document}

\RUNAUTHOR{Anunrojwong}
\RUNTITLE{Robust Multi-Unit Auctions}

\TITLE{Robust Multi-Unit Auctions}

\ARTICLEAUTHORS{%
\AUTHOR{Jerry Anunrojwong}
\AFF{Yale School of Management, \EMAIL{jerry.anunrojwong@yale.edu}}
}

\ABSTRACT{%
A seller has $k$ identical units and faces $n$ buyers who each want one unit. Buyer values are independent and identically distributed, but the seller knows only that they lie in an interval $[a,b]$. We characterize an optimal dominant-strategy incentive-compatible mechanism for both minimax regret and the maximin ratio, measured against the revenue attainable if she knew the values. Two auction formats suffice. Both draw a random threshold and first serve the bids above it. A Vickrey auction leaves the remaining units unsold, so the threshold is a reserve price. A pooling auction allocates them by a uniform lottery among the other buyers. Under regret, the seller uses Vickrey auctions if $a/b$ is low, pooling auctions if it is high, and both in between. In the middle range, every optimal mechanism sometimes leaves units unsold and sometimes serves a buyer who is not among the $k$ highest bidders. Additional units favor the Vickrey auction, and additional buyers favor the pooling auction. Under the ratio, some pooling is always optimal. We also study standard mechanisms, which may serve only the $k$ highest bidders. If $k=1$, the best one is a Vickrey auction with a random reserve. If $1<k<n$, the seller can do strictly better on an interval of $a/b$, by sometimes setting a higher reserve for a buyer who competes for the last unit. In large markets where a fixed fraction of the buyers can be served, such reserves no longer improve the maximin ratio, but the lottery still does. Our results offer one rationale for why sellers use reserve prices, and why some combine an auction with a lottery.
}

\KEYWORDS{robust mechanism design; multi-unit auctions; minimax regret; maximin ratio; support information; reserve prices; pooling
\endgraf\vskip5pt\noindent\hangindent1em{\it Lean formalization\/}{\kern0.7pt}:\enskip
\url{https://github.com/jerryanunroj/robust-multi-unit-auctions}}

\maketitle

\section{Introduction}
\label{sec:intro}

A promoter has a block of premium seats for a one-time event and wants to sell them by auction. If she knew the distribution of buyer values, and this distribution were regular, she could use a textbook solution: serve the highest bidders whose bids exceed a reserve price, and set the reserve using the distribution \citep{myerson,maskin-riley}. But the event has no precedent, so she may have no reliable data from which to estimate the distribution. A reserve calibrated to the wrong distribution can be costly. If it is too low, it does little, and if it is too high, seats stay empty. A manufacturer who releases a limited number of units of a new product and a platform that sells a fixed number of slots to businesses face the same problem.

What the seller often does have is a reasonable \emph{range} for the values. The promoter may know that no serious buyer values a premium seat below the price of a regular one, or above the price of the best seat at a more famous event. We therefore study a seller who knows a lower bound $a$ and an upper bound $b$ on buyer values and nothing else about their distribution. She wants a mechanism that performs well in the worst case, whatever the distribution turns out to be. We call $a/b$ the \emph{support information}. It ranges from zero, when values may differ by orders of magnitude, to one, when they are known precisely.

The main question is what to do with units that high bidders do not take. The seller can leave them unsold, as with a reserve price. She then earns nothing on these units, but buyers have a reason to bid high. Or she can sell them to the remaining buyers at a low price, for example by lottery. Both are used in practice. Under a 1987 reform of federal oil and gas leasing in the United States, tracts were first offered in an auction with a reserve price, and those that did not sell were then offered by lottery \citep{evans-vossler-flores}. Several Chinese cities auction some vehicle licenses and allocate others by lottery \citep{huang-wen}. Lotteries are often justified by fairness. They can also raise revenue when the seller knows the distribution and it is irregular \citep{loertscher-muir}. We show that a lottery can protect the seller's revenue for a different reason: she does not know the distribution. The lottery comes at a cost, because the seller must charge high bidders less to keep them from bidding low and entering it.

With a single unit, this question arises only if nobody bids high. With several units, it also arises when some units have already been sold to high bidders. Low bids are also a larger concern. Consider two units and three buyers. An auction without a reserve charges both winners the third-highest bid, so one buyer who bids very little lowers the price of \emph{both} units.

More formally, a seller has $k$ identical units and faces $n$ buyers who each want at most one unit. Values are independent and identically distributed (i.i.d.) draws from an unknown distribution on $[a,b]$. Since the buyers need not know the distribution either, we require dominant-strategy incentive compatibility (DSIC). The seller compares her expected revenue with a \emph{benchmark}, the revenue she could collect if she knew the values and charged the $k$ highest-value buyers their values. She evaluates a mechanism by its worst case over all distributions on $[a,b]$, using one of two classical criteria. The \emph{regret} is the difference between the benchmark and her revenue, and the \emph{ratio} is her revenue as a fraction of the benchmark. We ask two questions. (i)~What is the optimal mechanism? (ii)~How much does the seller lose if she may serve only the $k$ highest bidders, or must use a simple format such as a Vickrey auction with a reserve?

We answer the first question completely, for every $n$ and $k$, every interval $[a,b]$, and both criteria. Two simple formats suffice. In both, the seller draws a random threshold and first serves the highest bidders who meet it. A \emph{Vickrey auction} then leaves the remaining units unsold. A \emph{pooling auction} allocates them by a uniform lottery among the buyers below the threshold, regardless of their bids. For the second question, we determine when each restriction is costly. In our computations, serving lower bidders can raise the seller's guarantee substantially. But if she may not do so, she loses little by using a Vickrey auction with a random reserve instead of a more elaborate mechanism.

These results offer one rationale for two practices. The first is to sell to the highest bidders subject to a reserve price. If the seller knows little about values, such an auction, with a random reserve, minimizes regret among all mechanisms. The second is to combine an auction with a lottery, as in the federal oil and gas leases above. If the seller has a more precise range for the values, leaving units unsold costs her more than the discount that a lottery requires for high bidders. She should then offer the units that high bidders do not take by lottery. Additional units favor the reserve price, and additional buyers favor the lottery.

\subsection{Summary of Main Contributions}
\label{sec:contributions}

\paragraph{Characterization of the optimal auction.}
We extend the single-unit characterization of \citet{abb-support} to any number of units. Let $k<n$, so that not every buyer can be served. \Cref{thm:main} shows that two cutoffs $0<\alo<\ahi<1$ in the support information $a/b$ determine the optimal auction under regret. As \Cref{tab:regimes} shows, the seller uses Vickrey auctions below the lower cutoff, pooling auctions above the upper cutoff, and both in between. We also derive the threshold distribution, a worst-case distribution of values, and the minimax regret in quasi-closed form. The auction is easy to run. The seller draws one threshold and one random priority order, and bidding truthfully remains optimal even if buyers observe both draws before they bid. The auction also remains optimal if the seller knows that the distribution is regular, or if values are positively dependent (\Cref{sec:discussion}).

\begin{table}[t]
\centering
\caption{The Optimal Auction Under Regret}
\label{tab:regimes}
\small
\renewcommand{\arraystretch}{1.12}
\begin{tabular*}{\textwidth}{@{\extracolsep{\fill}}llll@{}}
\toprule
Support information & Optimal auction & Units withheld? & Lower bidders served?\\
\midrule
Low, $a/b\le\alo$ & Vickrey with a random reserve & Sometimes & Never\\
Moderate, $\alo<a/b<\ahi$ & Mixture of the two formats & Sometimes & Sometimes\\
High, $a/b\ge\ahi$ & Pooling with a random threshold & Never & Sometimes\\
\bottomrule
\end{tabular*}

\smallskip
\begin{minipage}{\textwidth}\footnotesize
\emph{Note.} Here $k<n$. A lower bidder is one who is not among the $k$ highest bidders. The cutoffs $\alo$ and $\ahi$ are values of $a/b$. For the ratio, the first regime does not occur.
\end{minipage}
\end{table}

\paragraph{The role of supply and competition.}
A seller who receives additional units may switch from selling everything to sometimes withholding units. With eight buyers and $a/b=0.2$, for example, a seller who minimizes regret always pools if she has at most three units, mixes the two formats if she has four, and always uses a reserve if she has five or more. This may seem counterintuitive, since more units mean that more of them can go unsold. The reason is that additional units weaken competition. A high bidder then more often pays the seller's threshold rather than a rival's bid. These are exactly the payments that a lottery erodes, because a high bidder who could also win the lottery must be given a discount. In general, both cutoffs increase strictly in the number of units and decrease strictly in the number of buyers (\Cref{prop:cs}). Supply also affects how much the seller can guarantee. Additional units raise the minimax regret and lower the maximin ratio, and additional buyers do the opposite (\Cref{prop:cs,prop:ratio-cs}).

\paragraph{What optimal mechanisms have in common.}
The optimal mechanism need not be unique. But between the two cutoffs, \emph{every} optimal mechanism must sometimes leave units unsold and must sometimes serve a buyer who is not among the $k$ highest bidders (\Cref{thm:necessary}). These features are thus not artifacts of our construction. In fact, all optimal mechanisms are equivalent at the worst-case distribution. On average over buyers, each bid wins with the same probability and pays the same amount. These results are new even for a single unit.

\paragraph{The cost of standard mechanisms.}
A mechanism is \emph{standard} if it never serves a buyer whose bid is strictly below the $k$th highest bid. This class includes most auctions used in practice, but also more elaborate ones, in which a buyer's price can depend on all rival bids. For a single unit, we show that such prices do not help, and a common random reserve is optimal in this class. For $1<k<n$, they do help on an interval of $a/b$ that we determine exactly (\Cref{thm:std}). The seller can then gain by sometimes raising a buyer's price when exactly $k-1$ rivals bid high, so that the buyer competes for the last unit. The higher price risks less in this case, because a buyer with a low value would have been less likely to win anyway. With a single unit, a buyer who bids low can win only when no rival bids high, and there is nothing to condition on.

These gains are small in our computations. With eight buyers, the more elaborate prices add at most $1.3$ percentage points to the share of the benchmark that a common random reserve guarantees, for any number of units and any $a/b$. In every column of \Cref{tab:ratio}, serving lower bidders is worth more. With four units and values known to within a factor of two ($a/b=0.5$), the optimal mechanism guarantees $74.2\%$ of the benchmark, whereas no standard mechanism guarantees more than $67.0\%$. We also solve for the best Vickrey auctions with no reserve, a fixed reserve, and a random reserve (\Cref{thm:fixed,thm:rand}), and we determine when each restriction is costly (\Cref{tab:map}).

\paragraph{Large markets.}
Under the ratio, the gain from more elaborate prices vanishes as the market grows, whereas the gain from the lottery does not (\Cref{prop:large}). As the number of units increases, the best standard mechanism and the best common random reserve guarantee the same share of the benchmark in the limit. This share is what the seller could guarantee with a single buyer. If units and buyers grow in proportion, the optimal mechanism guarantees strictly more. With half as many units as buyers and $a/b=0.5$, the limits are $59.1\%$ and $73.1\%$.

\paragraph{Regret versus ratio.}
Under the ratio, some pooling is optimal for \emph{every} positive $a/b<1$, even where a Vickrey auction alone minimizes regret (\Cref{thm:ratio}). The two criteria differ in how they treat a market in which all values are low. A seller who always sets a reserve above these values sells nothing. Her regret is small, because there was little to earn, but her ratio is zero. Under the ratio, she must therefore sometimes sell at the lowest possible price. A Vickrey auction can do this only by giving up its reserve, and then high bidders who face little competition also pay the lowest price. A pooling auction sells to low bidders and still charges high bidders more.

\paragraph{Methodology.}
For the unrestricted problem and for common reserves, we construct a saddle point between the seller and an adversarial Nature. The standard class requires a different argument, because if $k<n$ and $a/b$ exceeds $\alo$, no single distribution can certify the seller's optimal value (\Cref{prop:no-saddle}). A seller who knows the distribution can exploit its details. For example, she can use the exact bids of low rivals to infer how likely a buyer is to win, and adjust that buyer's price. We therefore let Nature choose the distribution after observing the mechanism. Nature can always find low values at which the mechanism responds, up to a small error, only to the \emph{order} of the low bids, which makes this information useless. \citet{correa} use a similar reduction to relative ranks for prophet inequalities with an unknown distribution.

\subsection{Related Work}
\label{sec:related}

\paragraph{Robust auctions with support information.}
The closest paper to ours is \citet{abb-support}, who solve the single-unit problem with known bounds $a$ and $b$ for both regret and the ratio. They introduce pooling auctions and show that the optimal mechanism moves from a random reserve to pooling as $a/b$ increases. \citet{abb-zero} solve the case $a=0$ under regret, where a second-price auction with a random reserve is optimal. We adopt their formulation, and our results for the unrestricted problem and for Vickrey auctions reduce to theirs when $k=1$. Our result for standard mechanisms differs from theirs, because we find that a common random reserve is optimal for a single unit (\Cref{app:one}). With several units, two new questions arise: how supply changes the optimal auction, and whether prices should depend on the number of units that are still available. We also show what all optimal mechanisms have in common.

\paragraph{Robust pricing and revenue management.}
For a single buyer whose value lies in a known range, \citet{bergemann} derive the minimax regret price and \citet{eren} the maximin ratio price; see also \citet{caldentey-regret} for an intertemporal version. When $k=n$, our problem reduces to $n$ copies of this one, even though the seller may condition each price on all other bids (\Cref{sec:main-theorem}). Other papers study sellers who know that the distribution is close to a given one \citep{bs-robust}, who know its moments or other summary statistics \citep{chen-hu-perakis,chen-hu-wang,wang-liu-zhang,wang-menus,van-eck}, who know only the highest price at which they can sell \citep{cohen-perakis-pindyck}, or who have a few samples or the probability of sale at one price \citep{pricing-samples,single-point}. For a buyer of several goods with known bounds on values, selling the goods separately is optimal under regret \citep{kocyigit-pricing} and under the ratio \citep{wang-multi}. In a broad class of repeated problems, a principal who minimizes regret does not gain from dynamic mechanisms \citep{balseiro-kim-russo}. Revenue management studies the allocation of limited capacity, and robust versions evaluate booking policies by their competitive ratio or regret \citep{ball-queyranne,lan,perakis-roels}. There prices are given and demand is uncertain, whereas here competition for the units helps to set the prices.

\paragraph{Multi-unit auctions.}
\citet{vickrey} introduces the auction that charges all winners the highest losing bid. \citet{maskin-riley} characterize revenue-maximizing multi-unit auctions when the distribution is known. \citet{vulcano} and \citet{caldentey-vulcano} study auctions of limited inventory to buyers who arrive over time, when the seller knows the demand model. For an unknown distribution, the seller can infer demand from the other bids \citep{segal}, attract more buyers or limit supply \citep{roughgarden}, or use truthful auctions that perform well relative to a benchmark computed from the bids \citep{goldberg} or to the optimal auction for the true distribution \citep{devanur}. These papers provide asymptotic or approximate guarantees, often for broad classes of environments, whereas we look for the exact optimum when the range of values is known. \citet{tang} consider a seller who knows the distribution of an order statistic of the values, for example of the highest losing bid in a multi-unit auction. \citet{bandi-bertsimas}, \citet{kocyigit}, and \citet{zhang} study robust auctions of several goods in which the same buyer may win more than one.

\paragraph{Robust mechanism design.}
Our paper belongs to a literature that asks for mechanisms that rely less on detailed knowledge of the environment \citep{wilson}; see \citet{carroll-survey} and \citet{hartline-survey} for surveys. For the sale of one item, researchers have studied sellers who know moments of the distribution \citep{carrasco,che-mean,bachrach,suzdaltsev}, who know the distribution of each value but not the correlation \citep{he-li}, who know only that the distribution belongs to an ambiguity set, such as all distributions on a given range \citep{kocyigit-dr}, who have samples from it \citep{single-sample}, or who know only a shape restriction such as regularity or a monotone hazard rate \citep{allouah-besbes,scale-free}. In most of the work on auctions, the optimal or proposed mechanisms serve only the highest bidder. Besides the pooling auctions above, an exception is \citet{scale-free}, who studies a seller who knows only a shape restriction and has no bounds on the values. For any number of bidders, sometimes serving the second-highest bidder improves her guarantee if the distribution is regular, but not if its hazard rate is monotone. We show how the value of serving lower bidders depends on supply.

\paragraph{Pooling and lotteries.}
In \citet{myerson}, a seller who knows the distribution pools types when the distribution is irregular. \citet{loertscher-muir} show that this can explain why event tickets are often sold at low prices and rationed. Here pooling has a different source. Our worst-case distribution is regular, and a seller who knew it would not need to pool. She pools because she does not know the distribution, and the lottery insures her against distributions that leave units unsold. Lotteries are also used when prices are not. \citet{arnosti-randolph} study the lotteries that allocate hunting permits in Alaska and show that leaving some permits unallocated can direct popular ones to the applicants who want them most. In our setting, the seller withholds units to protect her revenue.

\paragraph{Organization.}
\Cref{sec:model} presents the model and the two auction formats. \Cref{sec:main} states the main theorem and discusses it, and \Cref{sec:proof} explains why the auction is optimal and what every optimal mechanism must do. \Cref{sec:vickrey} solves for the best Vickrey auctions, \Cref{sec:standard} studies standard mechanisms, and \Cref{sec:ratio} turns to the maximin ratio and quantifies the value of each feature. \Cref{sec:conclusion} concludes.

\section{Model}
\label{sec:model}

A seller has $k$ identical units and faces $n$ buyers, where $1\le k\le n$. The seller has no cost and no value for unsold units. Each buyer is risk neutral, wants at most one unit, and has quasilinear utility. Buyer $i$'s value $v_i$ is drawn independently from a common distribution $F$ supported in $[a,b]$, where $0\le a\le b<\infty$. The seller knows $a$ and $b$ but not $F$. We allow every probability distribution on $[a,b]$, including distributions with atoms and gaps, and write $\calF$ for this set. Let $v^{(1)}\ge\dots\ge v^{(n)}$ be the ordered values, and set $v^{(n+1)}=0$.

\subsection{Mechanisms}
\label{sec:mechanisms}

Since the buyers need not know $F$ either, we require that each buyer have a dominant strategy. By the revelation principle, we can then restrict attention to direct mechanisms in which truthful reporting is dominant. A direct mechanism $M=(x,p)$ specifies, for every profile of reports $v=(v_i,\vmi)$, the probability $x_i(v)$ that buyer $i$ receives a unit and her expected payment $p_i(v)$. Both are measurable, and the expectations are over the internal randomization of the mechanism. In each realization at most $k$ buyers are served, and each receives one unit, so that $0\le x_i(v)\le1$ and $\sum_ix_i(v)\le k$. The mechanism is dominant-strategy incentive compatible (DSIC) and ex post individually rational (IR) if, for every buyer $i$, value $v_i$, report $\hat v_i$, and rival reports $\vmi$,
\[
v_i\,x_i(v_i,\vmi)-p_i(v_i,\vmi)\ \ge\ \max\bigl\{0,\ v_i\,x_i(\hat v_i,\vmi)-p_i(\hat v_i,\vmi)\bigr\}.
\]
Let $\calM$ denote the class of all such mechanisms. We do not require them to be symmetric, and we allow negative payments. In $\calM$ the constraints hold in expectation over the mechanism's coins. Our auctions satisfy a stronger property: they remain truthful after the coins are revealed.

\subsection{The Seller's Objective}
\label{sec:objective}

The seller commits to a mechanism $M$. Nature observes $M$, but not the realization of its coins, and chooses $F$. Let
\[
\Bench(F)=\E\!\left[\sum_{j=1}^kv^{(j)}\right],
\qquad
\Rev(M,F)=\E\!\left[\sum_{i=1}^np_i(v)\right],
\]
where the $n$ values are i.i.d.\ draws from $F$. The \emph{benchmark} $\Bench(F)$ is the expected revenue of a seller who knows the values and charges the $k$ highest-value buyers their values. It is used, for example, by \citet{bergemann} and \citet{caldentey-regret}. The \emph{regret} of $M$ at $F$ is $\Bench(F)-\Rev(M,F)$, and the \emph{ratio} is $\Rev(M,F)/\Bench(F)$. To study both criteria at once, we follow \citet{abb-support} and define, for a weight $\lambda>0$ and a class of mechanisms $\mathcal C\subseteq\calM$, the \emph{$\lambda$-regret} and its minimax value
\begin{equation}
\Loss_\lambda(M,F)=\lambda\Bench(F)-\Rev(M,F),
\qquad
V_{\mathcal C}(\lambda)=\inf_{M\in\mathcal C}\ \sup_{F\in\calF}\ \Loss_\lambda(M,F).
\label{eq:game}
\end{equation}
We also call $\Loss_\lambda(M,F)$ the \emph{loss} of $M$ at $F$. The minimax regret is $V_{\mathcal C}(1)$. The maximin ratio is
\[
\alpha_{\mathcal C}=\sup_{M\in\mathcal C}\ \inf_{F\in\calF:\,\Bench(F)>0}\ \frac{\Rev(M,F)}{\Bench(F)} .
\]
For $a>0$ it is the weight at which the minimax $\lambda$-regret is zero (\Cref{sec:ratio}). We therefore solve the problem for every $\lambda>0$ and specialize later.

\subsection{Vickrey and Pooling Auctions}
\label{sec:formats}

Our two formats use a threshold $s\in[a,b]$ and a priority order of the buyers, drawn uniformly at random and independently of the bids. We call a bid \emph{high} if it is at least $s$ and \emph{low} otherwise.

\begin{definition}[Vickrey and pooling auctions]
\label{def:auctions}
Both auctions first serve the high bidders, from the highest bid down, until the units or the high bidders run out. Ties are broken by priority.
\begin{itemize}
\item The \emph{Vickrey auction} $\Vick(s)$ leaves any remaining units unsold.
\item The \emph{pooling auction} $\Pool(s)$ allocates any remaining units to the low bidders in priority order, ignoring their bids.
\end{itemize}
A winner pays her \emph{critical bid}, the infimum of the bids in $[a,b]$ with which she would still have won, given the priority order and the other bids. A losing buyer pays nothing.
\end{definition}

Fix the priority order and the rivals' bids. In both auctions the set of winning bids is then an interval that extends up to $b$, or it is empty, so charging the critical bid makes truthful bidding a dominant strategy. In $\Vick(s)$, all winners pay $\max\{s,v^{(k+1)}\}$. The threshold $s$ is a common reserve price, and $\Vick(a)$ is the auction without a reserve. In $\Pool(s)$, the payment depends on whether the buyer could also have won with a low bid. If at least $k$ rivals are high, a low bid never wins, and the winners pay the highest losing bid. If fewer than $k$ rivals are high, a high bid wins for sure, and a low bid wins if the buyer's priority is high enough for one of the units allocated by lottery. A high bidder whose priority is high enough to win with a low bid pays only $a$. Any other high bidder pays $s$. For a single unit, the formats are the second-price auction with a reserve and the pooling auction of \citet{abb-support}.

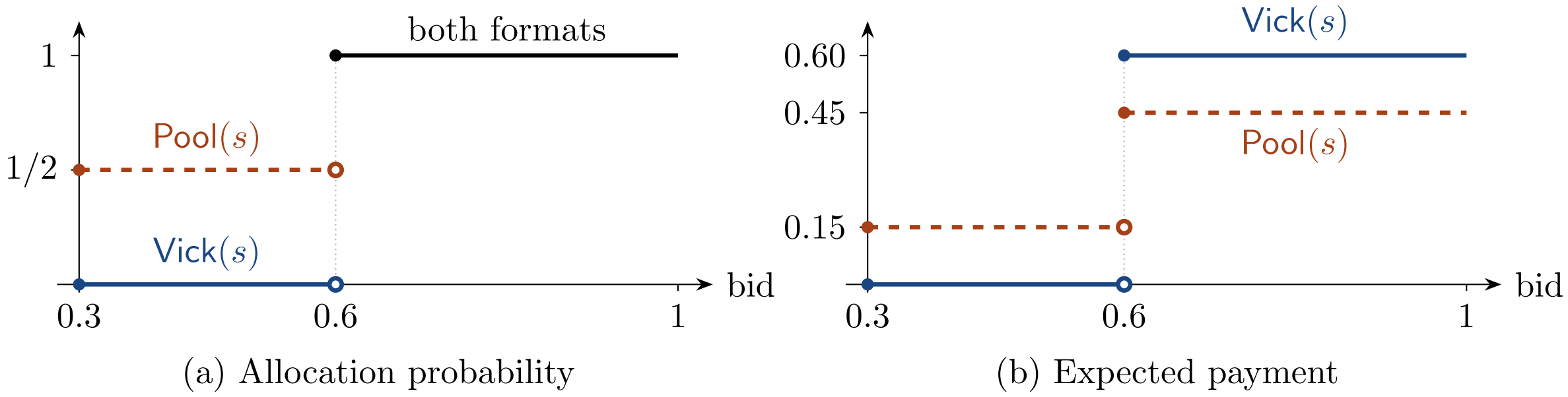
\begin{figure}[t]
\centering
\begin{tikzpicture}[x=1cm,y=.82cm,font=\small,>=Stealth,
   res/.style={navy,line width=1.25pt},poo/.style={rust,line width=1.25pt,dashed}]
\foreach \off/\lab in {0/{(a) Allocation probability},7.9/{(b) Expected payment}}{
 \begin{scope}[xshift=\off cm]
 \draw[->] (-.22,0)--(6.35,0) node[right] {bid};
 \draw[->] (0,-.1)--(0,3.22);
 \foreach \u/\v in {0/0.3,2.57/0.6,6/1} {
   \draw (\u,0)--++(0,-.08) node[below] {$\v$}; }
 \draw[thin,gray!60,densely dotted] (2.57,0)--(2.57,2.8);
 \node at (3,-1.1) {\lab};
 \draw[res] (0,0)--(2.57,0);
 \draw[res,fill=white] (2.57,0) circle (1.75pt);
 \fill[navy] (0,0) circle (1.75pt);
 \end{scope}}
\foreach \y/\v in {1.4/{1/2},2.8/{1}}{
 \draw (0,\y)--++(-.08,0) node[left] {$\v$}; }
\draw[poo] (0,1.4)--(2.57,1.4);
\draw[poo,solid,fill=white] (2.57,1.4) circle (1.75pt);
\fill[rust] (0,1.4) circle (1.75pt);
\draw[black,line width=1.2pt] (2.57,2.8)--(6,2.8) node[midway,above] {both formats};
\fill (2.57,2.8) circle (1.75pt);
\node[rust,above] at (1.28,1.4) {$\Pool(s)$};
\node[navy,above] at (1.28,0) {$\Vick(s)$};
\begin{scope}[xshift=7.9cm]
\foreach \y/\v in {.7/0.15,2.1/0.45,2.8/0.60}{
 \draw (0,\y)--++(-.08,0) node[left] {$\v$}; }
\draw[poo] (0,.7)--(2.57,.7);
\draw[poo,solid,fill=white] (2.57,.7) circle (1.75pt);
\fill[rust] (0,.7) circle (1.75pt);
\draw[res] (2.57,2.8)--(6,2.8) node[midway,above] {$\Vick(s)$};
\draw[poo] (2.57,2.1)--(6,2.1) node[midway,below] {$\Pool(s)$};
\fill[navy] (2.57,2.8) circle (1.75pt);
\fill[rust] (2.57,2.1) circle (1.75pt);
\end{scope}
\end{tikzpicture}
\caption{Allocation and Expected Payment in \Cref{ex:pay}}
\label{fig:payment}

\smallskip
\begin{minipage}{\textwidth}\footnotesize
\emph{Note.} Pooling sells to a low bidder with positive probability, and in return it must charge a high bidder less.
\end{minipage}
\end{figure}

\begin{example}[The price of a lottery]
\label{ex:pay}
Let $k=2$, $n=3$, $[a,b]=[0.3,1]$, and $s=0.6$, and suppose that the rivals of a buyer with value $0.7$ bid $0.8$ and $0.45$. In $\Vick(s)$ the buyer wins and pays $0.6$. In $\Pool(s)$ she also wins for sure, but her payment depends on the priority order. If she is ahead of the rival who bids $0.45$, which happens with probability $1/2$, she would have won the last unit even with the lowest bid, $0.3$, so she pays $0.3$. Otherwise she would have needed a bid of at least $0.6$, so she pays $0.6$. Her expected payment is $0.45$. This discount is necessary. If the seller always charged her $0.6$, a truthful bid would give her a utility of $0.7-0.6=0.1$. A low bid would win with probability $1/2$ at the price $0.3$ and give her $\frac12(0.7-0.3)=0.2$, so she would bid low. With the discount, a truthful bid gives her $0.7-0.45=0.25$. \Cref{fig:payment} shows the allocation and the expected payment as functions of her bid.
\end{example}

\subsection{Classes of Mechanisms}
\label{sec:classes}

We compare the unrestricted class $\calM$ with four nested subclasses. The first restriction concerns who may be served.

\begin{definition}[Standard mechanism]
\label{def:standard}
A mechanism is \emph{standard} if $x_i(v)=0$ whenever ${v_i<v^{(k)}}$.
\end{definition}

In other words, only the $k$ highest bidders can win, and some units may stay unsold. A standard mechanism may break ties at $v^{(k)}$ in any feasible way, and it may let a buyer's price depend on all rival bids. The other three classes consist of Vickrey auctions. In $\calM_{\Rand}$ the seller draws a random reserve $s$ from a distribution, independently of the bids, and runs $\Vick(s)$. We call this a \emph{common random reserve}. In $\calM_{\Det}$ the reserve is fixed in advance, and in $\calM_a$ it equals $a$, so that there is effectively no reserve. We may take reserves in $[a,b]$, because raising a lower reserve to $a$ never reduces revenue and a reserve above $b$ never sells. The classes are nested,
\[
\calM_a\subseteq\calM_{\Det}\subseteq\calM_{\Rand}\subseteq\calM_{\Std}\subseteq\calM ,
\]
and we use the same subscripts for the minimax values $V_a,\VD,\VR,\VS$ and the ratios. The subscript $a$ thus stands for no reserve. We write $V$ and $\alpha$ for the unrestricted class.

\paragraph{Normalization.}
If $a=b$, the seller can sell all $k$ units at the known value, so we assume $a<b$. From now on, we normalize $b=1$. All values then lie in $[a,1]$, and $a$ also denotes the support information $a/b$. We refer to $a$ as the \emph{floor}. To return to a general $b$, replace $a$ by $a/b$, and multiply thresholds, payments, values, and minimax $\lambda$-regret by $b$. Ratios, probabilities, and the cutoffs for $a/b$ do not change. We write $V(\lambda,a)$ when the dependence on the floor matters. Unless stated otherwise, we assume $0\le a<1$ and $\lambda>0$.

\section{The Optimal Auction}
\label{sec:main}

Before stating the main theorem, we build intuition in \Cref{sec:arithmetic} with a concrete example of the tradeoff between the two formats. \Cref{sec:main-theorem} states the theorem, and \Cref{sec:discussion,sec:supply} discuss its implications.

\subsection{Tradeoffs Between Vickrey and Pooling Auctions}
\label{sec:arithmetic}

When fewer than $k$ buyers bid above the threshold, should the seller leave the remaining units unsold, as in the Vickrey auction, or give them to low bidders, as in the pooling auction? We compare the two formats at a given threshold, first in an example and then in general.

Consider again two units, three buyers, the interval $[0.3,1]$, and the threshold $s=0.6$. Let $j$ be the number of high bids. If $j\le2$, the expected revenue of each format depends only on $j$.
\begin{center}
\small\medskip
\begin{tabular}{@{}lccc@{}}
\toprule
Expected revenue when $j$ bids are high & $j=0$ & $j=1$ & $j=2$\\
\midrule
Vickrey auction $\Vick(0.6)$ & $0$ & $0.6$ & $1.2$\\
Pooling auction $\Pool(0.6)$ & $0.6$ & $0.7$ & $0.9$\\
\bottomrule
\end{tabular}
\medskip
\end{center}
The Vickrey auction charges each high bidder $0.6$ and leaves the other units unsold. The pooling auction always sells both units, and a low bidder who wins pays the floor price $0.3$. It therefore earns $0.6$ even if nobody bids high. In return, it must charge high bidders less, as in \Cref{ex:pay}. If two buyers bid high, each would have won with probability $1/2$ by bidding low, so she pays $0.45$ on average, and the seller earns $0.9$ instead of $1.2$. If only one buyer bids high, she would have won with probability $2/3$ by bidding low. She pays $0.4$ on average, and the seller earns $0.4+0.3=0.7$. Pooling thus insures the seller against having few high bids, at the cost of lower revenue when high bidders claim both units.

The same tradeoff arises for any number of units and buyers. Pooling sells the units that high bidders do not take, which we call \emph{unclaimed}, at the price $a$. In return, a high bidder receives a discount of $s-a$ whenever she would also have won with a low bid. Which effect is larger depends on how many buyers bid high. Suppose that each buyer bids high with probability $q<1$, independently of the others. The expected revenue from the additional sales is $a$ times the expected number of unclaimed units. For the discounts, note that whether a low bid wins depends on the rivals' bids and the priority order, but not on the buyer's own value. A buyer is therefore $q/(1-q)$ times as likely to bid high and receive the discount as she is to bid low and win. Since the low bidders win exactly the unclaimed units, the expected total discount is $(s-a)q/(1-q)$ times the expected number of unclaimed units, so that
\begin{equation}
\E\bigl[\Pool(s)-\Vick(s)\bigr]\ =\ \frac{a-sq}{1-q}\ \E\bigl[\text{unclaimed units}\bigr].
\label{eq:avgtradeoff}
\end{equation}
Pooling is better exactly when the floor $a$ exceeds $sq$, the expected revenue from offering the price $s$ to a single buyer. A higher floor thus favors pooling, and at $a=0$ pooling never earns more.

The Vickrey auction thus earns more when high bids are likely, and the pooling auction earns more when they are not. A seller who knew $q$ could simply choose the better one. Here, however, she does not know $q$, and Nature chooses the distribution after observing the mechanism.

Of course, the seller could also use many other mechanisms. The main theorem shows that she does not need to, because a suitable randomization over these two formats and their thresholds is optimal among all mechanisms in $\calM$.

\subsection{Main Theorem}
\label{sec:main-theorem}

Our main theorem characterizes the structure of the robustly optimal multi-unit auction. \Cref{prop:full} in \Cref{app:mainproof} gives the full version, with explicit formulas for the threshold distribution, the worst-case distribution, and the minimax $\lambda$-regret.

\begin{theorem}[Optimal multi-unit auction]
\label{thm:main}
Let $k<n$, $0\le a<1$, and $\lambda>0$. There are two cutoffs $0<\alo<\ahi<1$, which depend only on $n$, $k$, and $\lambda$, such that the following auction minimizes the worst-case $\lambda$-regret over all mechanisms in $\calM$. The seller draws a threshold $s$ from a distribution that does not depend on the bids.
\begin{itemize}
\item \emph{Low support information.} If $a\le\alo$, she runs $\Vick(s)$.
\item \emph{Moderate support information.} If $\alo<a<\ahi$, she runs $\Vick(s)$ if $s$ is below a switching point $\sstar$ and $\Pool(s)$ if it is above.
\item \emph{High support information.} If $a\ge\ahi$, she runs $\Pool(s)$.
\end{itemize}
This auction has a unique worst-case distribution $\Fstar$, which is also a worst case for every other optimal mechanism.
\end{theorem}

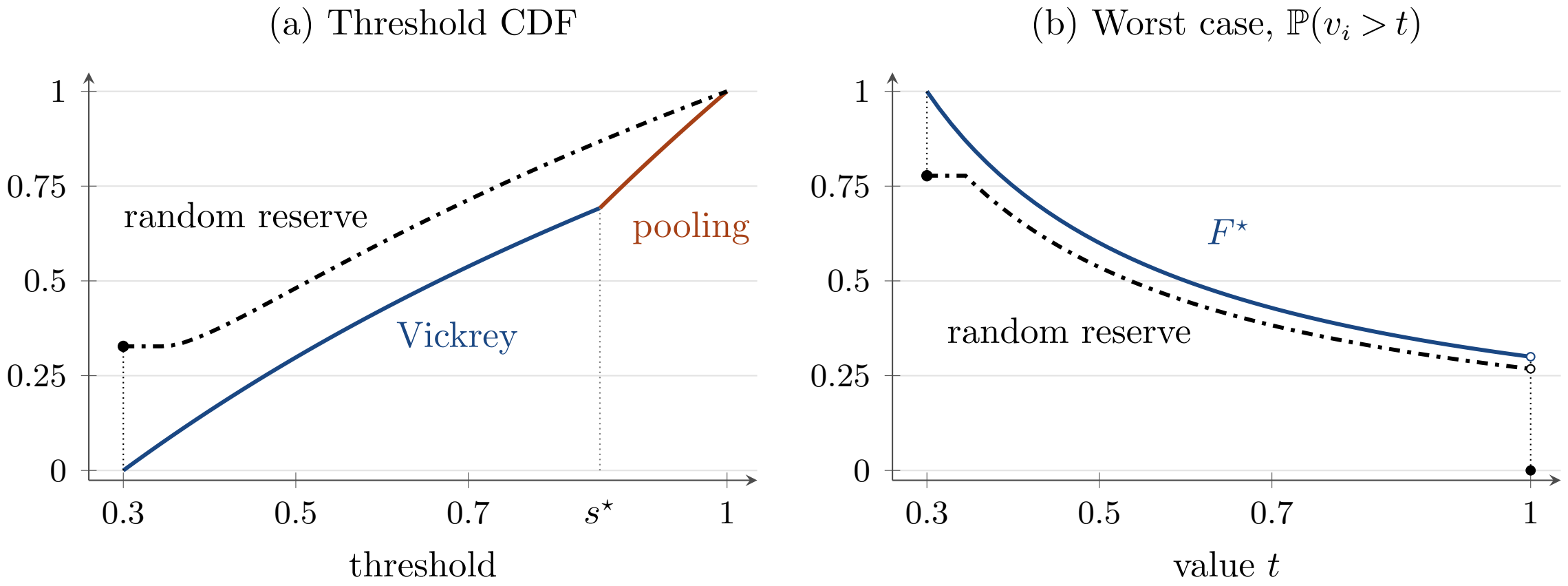
\begin{figure}[t]
\centering
\begin{tikzpicture}
\pgfplotsset{compare/.style={
  width=.485\linewidth,height=5.5cm,xmin=.26,xmax=1.035,ymin=-.026,ymax=1.05,
  xtick={.3,.5,.7,1},ytick={0,.25,.5,.75,1},tick label style={font=\footnotesize},
  tick align=outside,axis lines=left,axis line style={black!70},tick style={black!70},
  ymajorgrids=true,grid style={black!11},clip=false,font=\small,
  title style={font=\small,yshift=-2pt},every axis plot/.append style={no marks,line width=1.1pt}}}
\begin{axis}[compare,name=prices,title={(a) Threshold CDF},xlabel={threshold}]
 \addplot[navy] coordinates {\plotVick};
 \addplot[rust] coordinates {\plotPool};
 \addplot[black,dashdotted] coordinates {\plotRand};
 \draw[black,densely dotted] (axis cs:.3,0)--(axis cs:.3,.3272884);
 \fill[black] (axis cs:.3,.3272884) circle (1.55pt);
 \draw[gray,densely dotted] (axis cs:\switchpoint,0)--(axis cs:\switchpoint,.6920883);
 \node[below] at (axis cs:\switchpoint,-.04) {$\sstar$};
 \node[navy,anchor=west] at (axis cs:.60,.35) {Vickrey};
 \node[rust,anchor=west,fill=white,inner sep=1pt] at (axis cs:.885,.64) {pooling};
 \node[black,anchor=east] at (axis cs:.60,.675) {random reserve};
\end{axis}
\begin{axis}[compare,at={(prices.east)},anchor=west,xshift=1.3cm,title={(b) Worst case, $\Prob(v_i>t)$},xlabel={value $t$}]
 \addplot[navy] coordinates {\plotOptTail};
 \addplot[black,dashdotted] coordinates {\plotRandTail};
 \draw[black,densely dotted] (axis cs:.3,1)--(axis cs:.3,.7774215);
 \fill[black] (axis cs:.3,.7774215) circle (1.55pt);
 \draw[black,densely dotted] (axis cs:1,.30)--(axis cs:1,0);
 \draw[navy,fill=white] (axis cs:1,.3) circle (1.1pt);
 \draw[black,fill=white] (axis cs:1,.2680068) circle (1.1pt);
 \fill (axis cs:1,0) circle (1.4pt);
 \node[navy] at (axis cs:.65,.63) {$\Fstar$};
 \node at (axis cs:.465,.37) {random reserve};
\end{axis}
\end{tikzpicture}
\caption{Threshold and Worst-Case Distributions for Two Units and Three Buyers on $[0.3,1]$ Under Regret}
\label{fig:cdfs}

\smallskip
\begin{minipage}{\textwidth}\footnotesize
\emph{Note.} The cutoffs are $\alo\approx0.244$ and $\ahi\approx0.391$, so support information is moderate at $a=0.3$. Panel (a) shows the CDF of the threshold in the optimal auction. The seller runs a Vickrey auction if the threshold is below $\sstar\approx0.853$ (blue) and a pooling auction if it is above (red). Panel (b) shows the worst-case distribution $\Fstar$. The minimax regret is $0.674$. The dash-dotted curves show the CDF of the best random reserve and its worst case (\Cref{sec:random}).
\end{minipage}
\end{figure}

\Cref{fig:cdfs} shows the optimal threshold distribution and Nature's worst case for two units and three buyers when support information is moderate. The seller uses a threshold below $\sstar$ as a reserve and a threshold above $\sstar$ as a pooling threshold.

We now explain where the cutoffs come from, starting with the distribution that Nature chooses.

\emph{Nature's distribution.} Nature wants the seller to earn little even though values are often high. It therefore uses an equal-revenue distribution, under which every posted price between the lowest and the highest value earns the same expected revenue from a single buyer, so that no price stands out. The highest value $1$ has positive probability $\mu$, which we call the atom. The price $1$ thus earns $\mu$. The lowest value, as a price, is always accepted and earns itself, so it must equal $\mu$ as well. If $\mu$ is below the floor $a$, the lowest values are not allowed. In this case the seller always pools, so all $k$ units are sold whatever the threshold. Nature then only has to make the seller indifferent about which buyers below the top receive them. An extra sale must be worth the same amount $c$ at every price, but $c$ need not be zero. In other words, $(t-c)\Prob(v_i>t)$ must be the same at every price $t$ below $1$. It equals $(1-c)\mu$ near the top, where the probability of a sale is $\mu$, and $a-c$ at the lowest value $a$, where a sale is certain. Equating the two gives $c=(a-\mu)/(1-\mu)$, which we call the shift because it moves the values up. If $\mu\ge a$, no shift is needed, and $c=0$. The lowest value is therefore $u=c+(1-c)\mu$, and a buyer's value exceeds a price $t$ with probability
\begin{equation}
\qstar(t)=
\begin{cases}
1,&a\le t<u,\\
\dfrac{u-c}{t-c},&u\le t<1,\\
0,&t=1.
\end{cases}
\label{eq:law}
\end{equation}
The worst case $\Fstar$ in \Cref{thm:main} is this distribution with the atom that Nature chooses.

\emph{The two cutoffs.} It remains to choose the size of the atom. A larger atom raises the benchmark, which Nature wants, but it also raises what the seller can earn. Nature balances the two. Where the balance lies depends on whether the floor keeps the lowest value from moving. There are therefore two cutoffs, one for each case. If the floor is below $\alo$, it does not constrain Nature, which chooses the atom $\alo$. If the floor is above $\ahi$, Nature chooses the atom $\ahi$ and keeps the lowest value at the floor. In between, the atom equals the floor.

\emph{The seller's formats.} Nature's choice also determines which formats the seller uses. By \eqref{eq:avgtradeoff}, at Nature's distribution the Vickrey auction earns more than the pooling auction with the same threshold if $a<\alo$, it earns less if $a>\ahi$, and the two earn the same in between. The seller randomizes over thresholds so that Nature, in turn, cannot gain by changing the distribution. \Cref{sec:proof} makes this argument precise.

If there is a unit for every buyer ($k=n$), the lottery has no role. Buyers do not compete, so every mechanism is standard, and a pooling auction sells every unit at the floor price, just like the auction without a reserve. By \Cref{prop:full}, a common random reserve is therefore optimal. The seller offers all buyers the same random price, which is at most $t$ with probability $1+\lambda\log t$ for $\mu\le t\le1$, where $\mu=\max\{a,e^{-1/\lambda}\}$. She could make each buyer's price depend on the other bids, but she cannot gain from this. The minimax $\lambda$-regret is $n\mu(\lambda-1-\lambda\log\mu)$. For $a=0$ and $\lambda=1$, the random price is that of \citet{bergemann}, and the regret is $n/e$. From now on, we assume $k<n$ unless stated otherwise.

\subsection{Properties and Extensions}
\label{sec:discussion}

We highlight four features of the theorem and then extend it to dependent values and to buyers who want several units.

First, \emph{the lower bound matters only when it is high enough}. For $a\le\alo$, Nature never draws a value below $\alo$, even though it could, and the seller never sets a reserve below $\alo$. The auction, the worst-case distribution, and the minimax $\lambda$-regret therefore do not depend on $a$. In particular, a Vickrey auction with the same random reserve is optimal for $a=0$.

Second, \emph{with moderate support information the seller needs both formats}. The two formats earn the same at $\Fstar$, but each of them alone would give Nature a reason to choose another distribution. If the seller only used reserves, Nature would gain by moving some values down to the floor, because buyers at the floor would hardly ever be served. If she only used pooling, Nature would gain by making the highest value more likely. The order of the two formats in the theorem is not essential. The seller could also pool at low thresholds and use reserves at high ones, with a different distribution of thresholds. But every optimal mechanism must sometimes serve low bidders and sometimes leave units unsold (\Cref{sec:necessity}).

Third, \emph{with high support information the seller always sells all $k$ units}. When the floor is high, every lost sale is costly, and little is gained by threatening not to sell. The random threshold then never causes a unit to be withheld. It only determines who receives priority and how much the high bidders pay.

Fourth, \emph{knowing that the distribution is regular does not help the seller}. The worst case $\Fstar$ is an equal-revenue distribution, shifted if $a>\ahi$. It is regular in both cases, because its virtual value is constant below the highest value and larger at the highest value. Nature can therefore still choose it when only regular distributions are allowed, and the same auction remains optimal with the same minimax $\lambda$-regret.

The theorem also extends to dependent values. Values may move together, for example because they all reflect the unobserved quality of the units. We call values \emph{positively dependent} if they are exchangeable and affiliated \citep{milgrom-weber} or if they are i.i.d.\ conditional on an unobserved common state.

\begin{proposition}[Positive dependence]
\label{prop:dependence}
Let $k<n$, $0\le a<1$, and $\lambda>0$. Suppose that Nature may choose any joint distribution of positively dependent values in $[a,1]$. Then the auction in \Cref{thm:main} is still optimal, the minimax $\lambda$-regret is the same as for i.i.d.\ values, and i.i.d.\ draws from $\Fstar$ are still a worst case.
\end{proposition}

The reason is that the loss at each price level depends only on the number of values above it. Consider a level at which the seller sets thresholds. If no value is above it, nothing is lost there. If more than $k$ values are above it, competition among the buyers helps the seller. The loss is largest in between, whereas positive dependence makes the two extremes more likely. \citet{abb-support} note the same extension for a single unit. Without any restriction on the dependence, the loss of the auction can be larger. Suppose that there are two buyers and one unit, and that one buyer, chosen at random, has value $1$ and the other has value $a$. There is then always a buyer with the highest value, but she never faces competition.

Finally, the theorem extends to buyers who want several units. Suppose that each buyer values up to $d$ units equally. Both formats serve the buyers in the same order as before, now with up to $d$ units each, and the last buyer who is served receives the units that are left. For example, if $d=2$ and there are five units, two buyers receive two units each and a third receives one.

\begin{proposition}[Demand for several units]
\label{prop:demand}
Let $d\le k<nd$. \Cref{thm:main} continues to hold, with cutoffs that depend on $d$. If $k$ is a multiple of $d$, they are the cutoffs for $k/d$ units under unit demand. Otherwise, they lie strictly between those for $\lfloor k/d\rfloor$ and $\lfloor k/d\rfloor+1$ units under unit demand, except that $\ahi$ may equal one if $\lfloor k/d\rfloor+1=n$.
\end{proposition}

If $k$ is a multiple of $d$, every $d$ units act as a single unit. Otherwise, the benchmark and the revenue of each format are weighted averages of their values with $k$ rounded down and rounded up to a multiple of $d$. For example, if three buyers want up to two units each, a format with three units earns the average of what it earns with two and with four. In the exceptional case $\ahi=1$, pooling alone is never optimal. \Cref{app:demand} gives the condition for this case and the explicit formulas.

\subsection{The Effect of Supply and Competition}
\label{sec:supply}

We now describe how the minimax regret and the optimal auction change with the numbers of units and buyers.

\begin{proposition}[Supply and competition]
\label{prop:cs}
Let $0\le a<1$.
\begin{enumerate}
\item[(i)] For $k\le n$, the minimax regret ($\lambda=1$) increases strictly with the number of units $k$ and decreases strictly with the number of buyers $n$.
\item[(ii)] For $k<n$ and every weight $\lambda>0$, the cutoffs $\alo$ and $\ahi$ increase strictly with the number of units $k$ and decrease strictly with the number of buyers $n$. They also increase strictly with $\lambda$.
\end{enumerate}
\end{proposition}

Additional units raise the regret for two reasons. More revenue is at stake, and competition for each unit is weaker. Even the regret per unit increases (\Cref{app:cs}). Additional buyers can raise the benchmark, but they also add competition, and in the worst case the second effect is stronger.

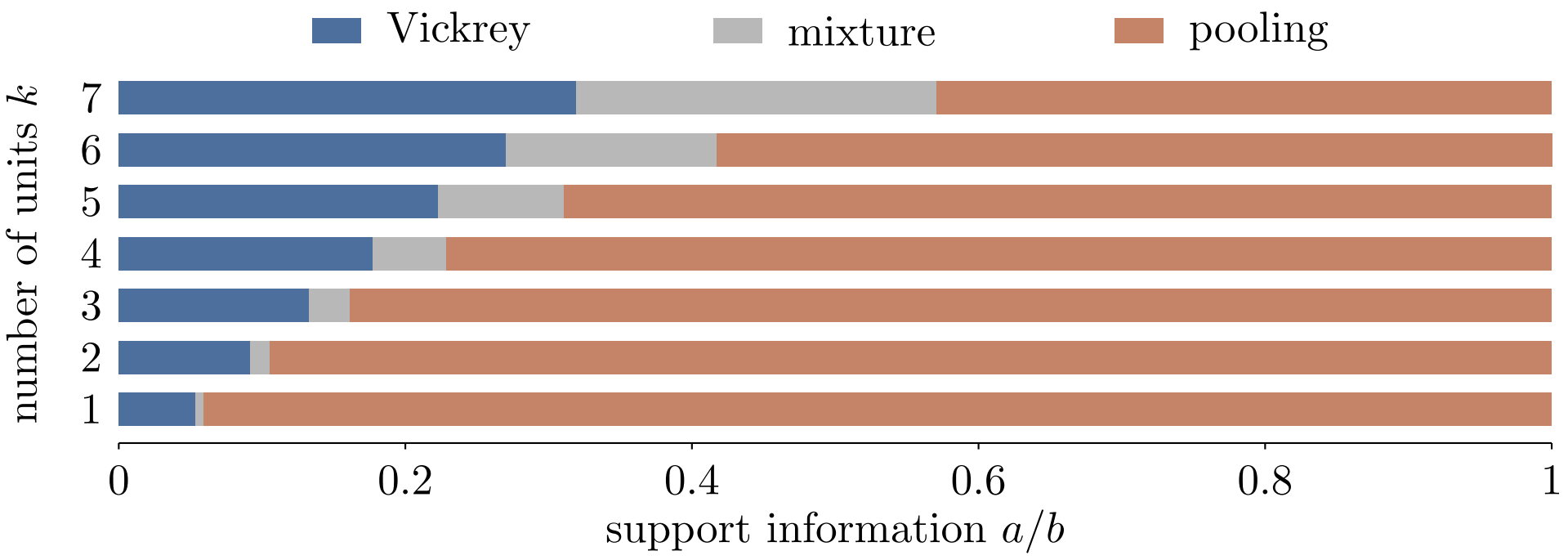
\begin{figure}[t]
\centering
\begin{tikzpicture}[x=11.6cm,y=.42cm,font=\small]
 \foreach \k/\lo/\hi in \supplycuts {
   \fill[navy!78] (0,\k-.32) rectangle (\lo,\k+.32);
   \fill[black!28] (\lo,\k-.32) rectangle (\hi,\k+.32);
   \fill[rust!65] (\hi,\k-.32) rectangle (1,\k+.32);
   \node[left] at (0,\k) {$\k$};
 }
 \draw[thin] (0,.35)--(1,.35);
 \foreach \v in {0,0.2,0.4,0.6,0.8,1}
   \draw (\v,.35)--++(0,-.12) node[below] {$\v$};
 \node at (.5,-1.35) {support information $a/b$};
 \node[rotate=90] at (-.068,4) {number of units $k$};
 \foreach \xx/\shade/\txt in {.135/navy!78/Vickrey,.415/black!28/mixture,.695/rust!65/pooling}{
  \fill[\shade] (\xx,8.05) rectangle ++(.034,.48);
  \node[anchor=west] at (\xx+.04,8.29) {\txt}; }
\end{tikzpicture}
\caption{Optimal Formats for Eight Buyers Under Regret}
\label{fig:supply}

\smallskip
\begin{minipage}{\textwidth}\footnotesize
\emph{Note.} The mixture region is $\alo<a/b<\ahi$. At $a/b=0.2$, the optimal auction always pools for $k\le3$, mixes the two formats for $k=4$, and always uses a reserve for $k\ge5$.
\end{minipage}
\end{figure}

\Cref{fig:supply} illustrates the second part for eight buyers under regret. Suppose that values are known to within a factor of five, so that $a=0.2$. A seller with three units should always sell all of them. A seller with five units should use a random reserve and accept that some units may go unsold.

If the seller knew the distribution, the number of units would not affect which format is better at a given threshold, because the sign of \eqref{eq:avgtradeoff} does not depend on $k$. It matters because the auction must protect her against all distributions. With few units, high bidders compete with each other, and this keeps the price up even though the lottery gives them a discount. With many units, a high bidder often faces fewer than $k$ high rivals, so only the threshold makes her pay a high price. The lottery weakens the threshold and is therefore less attractive. More buyers have the opposite effect, because they add competition.

\section{Why the Auction Is Optimal}
\label{sec:proof}

This section explains why the auction in \Cref{thm:main}, which we call $\Mstar$, is optimal when $k<n$. We show that $\Mstar$ and Nature's distribution $\Fstar$ form a saddle point:
\begin{equation}
\Loss_\lambda(\Mstar,F)\ \le\ \Loss_\lambda(\Mstar,\Fstar)\ \le\ \Loss_\lambda(M,\Fstar)
\qquad\text{for all }F\in\calF,\ M\in\calM.
\label{eq:saddle}
\end{equation}
The second inequality fixes the distribution $\Fstar$ and says that no mechanism does better there than $\Mstar$. The first fixes the auction $\Mstar$ and says that no distribution is worse for it than $\Fstar$.

\Cref{sec:bound} fixes a distribution, bounds the loss of every mechanism, and lets Nature choose the distribution with the highest bound. \Cref{sec:layer} fixes an auction and finds its worst distribution. \Cref{sec:construct} chooses the auction so that this worst distribution is $\Fstar$. \Cref{sec:necessity} then uses $\Fstar$ to describe what every optimal mechanism must do. Complete proofs are in \Cref{app:main,app:lotteries}.

Throughout, $q$ is the probability that a buyer's value exceeds a given price. Let $A(q)$ be the expected number of units that can be sold to buyers above this price, and let $D(q)$ be the probability that fewer than $k$ of a buyer's $n-1$ rivals are above it:
\[
A(q)=\E\min\{Y,k\},\qquad D(q)=\Prob(Z<k),
\qquad Y\sim\Bin(n,q),\quad Z\sim\Bin(n-1,q).
\]
One more buyer above the price adds a sale exactly when fewer than $k$ rivals are above it, so $A'(q)=nD(q)$.

\subsection{The Best Mechanism for a Fixed Distribution}
\label{sec:bound}

We first fix a distribution and ask how much any mechanism can earn. Nature looks for a distribution under which the benchmark is high but every mechanism earns little. We consider equal-revenue distributions with an atom at the highest value, possibly shifted upward, as in \eqref{eq:law}. Let $F_{\mu,c}$ denote the distribution with an atom of size $\mu\in(0,1]$ at the value $1$ and with shift $c<1$. Its lowest value is $u=c+(1-c)\mu$, which must be at least $a$, and a buyer's value exceeds a price $t\in[u,1)$ with probability $(1-c)\mu/(t-c)$.

As \Cref{sec:main-theorem} explains, Nature chooses this distribution so that an extra sale to a buyer below the top is worth $c$, whatever the price. In the terms of \citet{myerson}, such a buyer has virtual value $c$, and a buyer at the top has virtual value one. A sale to a buyer below the top thus contributes at most $c$ to expected revenue, and a sale to a buyer at the top contributes at most $1$. To state the benchmark and the resulting bound on revenue, let
\[
I(q)=\int_q^1\frac{D(z)}z\dd z\qquad\text{and}\qquad W(q)=A(q)+nqI(q).
\]

\begin{lemma}[Revenue bound]
\label{lem:revenue}
The benchmark at $F_{\mu,c}$ is $\Bench(F_{\mu,c})=ck+(1-c)W(\mu)$. Every mechanism $M\in\calM$ satisfies
\begin{equation}
\Rev(M,F_{\mu,c})\ \le\ c\,\E\!\left[\sum_{i=1}^nx_i(v)\right]+(1-c)A(\mu).
\label{eq:bound}
\end{equation}
\end{lemma}

The first term counts $c$ for every sale, and the second adds $1-c$ for every sale to a buyer at the top. Each buyer is at the top with probability $\mu$, so at most $A(\mu)$ units can be sold to such buyers in expectation. If $c=0$, the seller can do no better than charge $1$ and sell only to buyers at the top, which earns $A(\mu)$. A seller who knows the values also sells the remaining units, to the highest buyers below the top at their values. A buyer whose value is exceeded with probability $q$ has value $\mu/q$ and receives a unit with probability $D(q)$. These sales therefore add $n\int_\mu^1(\mu/q)D(q)\dd q=n\mu I(\mu)$, so the benchmark is $W(\mu)$. A shift turns each value $w$ into $c+(1-c)w$, which adds $c$ for each of the $k$ units and scales the rest by $1-c$.

We can now bound the loss of every mechanism from below. We let Nature use the smallest nonnegative shift that keeps all values at or above the floor, which is zero if $\mu\ge a$. The seller sells at most $k$ units, so the first term in \eqref{eq:bound} is at most $ck$. Subtracting the bound on revenue from the weighted benchmark, we find that every mechanism loses at least
\[
\Psi(\mu)=(\lambda-1)ck+(1-c)\bigl(\lambda W(\mu)-A(\mu)\bigr),\qquad c=\frac{\pos{a-\mu}}{1-\mu}.
\]

\paragraph{How large should the atom be?}
It remains to choose the atom $\mu$ that maximizes $\Psi$. A larger atom raises the benchmark, which is good for Nature, but it also raises what the seller can earn from buyers at the top. The comparison depends on whether the floor binds.

\emph{The floor does not bind} if $\mu\ge a$. There is then no shift. A larger atom raises every value $\mu/q$ below the top, so the benchmark grows at rate $nI(\mu)$. It also adds a sale at the top if fewer than $k$ rivals are there, so the revenue bound grows at rate $nD(\mu)$. Nature gains if $\lambda I(\mu)>D(\mu)$.

\emph{The floor binds} if $\mu<a$. The lowest value is then fixed at $a$. A larger atom means a smaller shift $c$, so each sale to a buyer below the top is worth less to the seller. Let
\[
L(q)=\int_q^1D(z)\dd z=\frac{k-A(q)}n\qquad\text{and}\qquad J(q)=(1-q)D(q)-L(q).
\]
Then $nL(\mu)$ is the expected number of units left over after the buyers at the top are served. The benchmark now increases in proportion to $I(\mu)-L(\mu)$ and the revenue bound in proportion to $J(\mu)$, with the same factor. Nature gains if $\lambda(I(\mu)-L(\mu))>J(\mu)$.

The ratios
\[
\HV(q)=\frac{I(q)}{D(q)}\qquad\text{and}\qquad\HP(q)=\frac{I(q)-L(q)}{J(q)}
\]
thus measure how fast the benchmark grows relative to revenue when Nature enlarges an atom of size $q$, without and with a binding floor. Nature gains if the ratio exceeds $1/\lambda$. The subscripts stand for Vickrey and pooling, because the same ratios determine the seller's thresholds in these two formats (\Cref{sec:construct}).

\begin{lemma}[Benchmark gains relative to revenue gains]
\label{lem:averages}
For $k<n$, both $\HV$ and $\HP$ decrease strictly on $(0,1)$ from infinity to zero, and $\HV<\HP$.
\end{lemma}

Nature therefore gains from enlarging a small atom but not a large one. It stops where $\lambda\HV=1$ if the floor does not bind and where $\lambda\HP=1$ if it does. These two points are the cutoffs in \Cref{thm:main}. They are the unique solutions in $(0,1)$ to
\begin{equation}
\lambda I(\alo)=D(\alo),\qquad \lambda\bigl[I(\ahi)-L(\ahi)\bigr]=J(\ahi),
\label{eq:cuts}
\end{equation}
and $\alo<\ahi$ because $\HV<\HP$. This gives three cases.
\begin{itemize}
\item If $a\le\alo$, Nature chooses the atom $\alo$, and the floor does not matter.
\item If $a\ge\ahi$, Nature chooses the atom $\ahi$, and the floor binds.
\item If $\alo<a<\ahi$, Nature gains from enlarging the atom as long as it is smaller than $a$ and loses once it is larger. It chooses exactly $\mu=a$.
\end{itemize}
These are the three cases in \Cref{thm:main}. We write $V(\lambda,a)$ for the maximum of $\Psi$ and $\Fstar$ for the distribution that attains it. Every mechanism loses at least $V(\lambda,a)$ at $\Fstar$. The next two subsections show that the seller can attain this bound.

\subsection{The Worst Distribution for a Fixed Auction}
\label{sec:layer}

We now fix an auction and ask which distribution is worst for it. We only consider auctions that draw the threshold and the format at random. This is enough, because we only need one auction whose loss never exceeds the bound $V(\lambda,a)$ from \Cref{sec:bound}.

A distribution $F$ is described by the probabilities $q_t=\Prob_F(v_i>t)$ that a buyer's value exceeds $t$, one for each price level $t$. The benchmark and the revenue are both sums over price levels, and the part at level $t$ depends on $F$ only through $q_t$. Finding the worst distribution therefore separates into simple problems: at each level $t$, Nature chooses the number $q_t$ that is worst for the seller.

\paragraph{The benchmark.}
The benchmark is the expected sum of the $k$ highest values. Each of these values is at least $a$, and the expected number of them that exceed a level $t$ is $A(q_t)$. Adding up over levels,
\begin{equation}
\Bench(F)=ka+\int_a^1A(q_t)\dd t.
\label{eq:fb}
\end{equation}

\paragraph{The revenue of each format.}
Fix a threshold $s$, and call a buyer high if she bids at least $s$. The Vickrey auction sells only to high bidders, each for at least $s$. The pooling auction sells all $k$ units, each for at least $a$. If more than $k$ buyers are high, the highest losing bid $v^{(k+1)}$ sets the price in both formats, and each winner pays $v^{(k+1)}-s$ more. Let $q=\Prob_F(v_i\ge s)$ be the probability that a buyer is high. Three expected values determine the revenue, and they depend on $s$ only through $q$.
\begin{itemize}
\item $A(q)$ is, as before, the expected number of units sold to high bidders.
\item $A_{\mathrm P}(q)=(A(q)-kq)/(1-q)$ is the expected number of high bidders who pay at least $s$ under pooling. The other high winners pay only $a$, because they would also have won with a low bid.
\item $C(q)=k\Prob(Y>k)$, where $Y$ is again the number of high buyers, is the expected number of units for which there is competition above the price, because a losing bidder is also high.
\end{itemize}
The expected revenues are
\begin{align}
\Rev(\Vick(s),F)&=s\,A(q)+\int_s^1C(q_t)\dd t,\label{eq:vick}\\
\Rev(\Pool(s),F)&=ka+(s-a)A_{\mathrm P}(q)+\int_s^1C(q_t)\dd t.\label{eq:pool}
\end{align}
The Vickrey auction earns $s$ on each unit sold to a high bidder. The pooling auction earns the floor price on all $k$ units and the premium $s-a$ from some of the high bidders. The integral is the additional revenue in both formats when the highest losing bid exceeds $s$. \Cref{app:count} gives the revenue at each bid profile in \eqref{eq:prices} and derives $A_{\mathrm P}$ in \eqref{eq:AP}.

\paragraph{The loss.}
In the following lemma, $g_{\mathrm V}(t)$ and $g_{\mathrm P}(t)$ describe how often the seller uses the threshold $t$ with each format, and $G(t)$ is the probability that her threshold is at most $t$. We also allow an auction without a reserve, which we need in \Cref{sec:vickrey}.

\begin{lemma}[Loss at each price level]
\label{lem:layer}
Let $k<n$, and consider a lottery $M$ that runs $\Vick(a)$ with probability $\beta$ and otherwise draws the threshold and the format from densities $g_{\mathrm V}$ and $g_{\mathrm P}$ on $[a,1]$. Let $G$ be the CDF of the threshold, including the mass $\beta$ at $a$. For every $F\in\calF$,
\begin{equation}
\Loss_\lambda(M,F)=ka\left(\lambda-\beta-\int_a^1g_{\mathrm P}(t)\dd t\right)+\int_a^1\ell_t(q_t)\dd t,
\label{eq:layers}
\end{equation}
where
\[
\ell_t(q)=\lambda A(q)-t\,g_{\mathrm V}(t)A(q)-(t-a)g_{\mathrm P}(t)A_{\mathrm P}(q)-G(t)C(q).
\]
For almost every $t$ with $G(t)>0$, the function $\ell_t$ has a unique maximizer on $[0,1]$. If $\ell_t'(q)=0$ at some $q\in(0,1)$, then this $q$ is the maximizer.
\end{lemma}

The first term of the loss does not depend on $F$. It compares the weighted floor value of the $k$ units, $\lambda ka$, with the floor price that the seller collects on all of them when she pools or sets no reserve. The function $\ell_t$ collects everything that happens at price level $t$. Its first term is the weighted benchmark. The next two are the revenue from thresholds at $t$. Under pooling, this is only the premium $t-a$ over the floor, because the floor price is already counted. The last term is the revenue from competition. If the threshold is below $t$ and more than $k$ values exceed $t$, the highest losing bid pushes the price of all $k$ units above $t$.

Nature can thus be treated as if it chose $q_t$ separately at each price level. A distribution requires in addition that $q_t$ not increase with $t$, but ignoring this requirement can only help Nature. If its separate choices satisfy the requirement anyway, they form a worst-case distribution.

\subsection{Choosing the Auction to Complete the Saddle Point}
\label{sec:construct}

It remains to choose the auction so that its worst distribution is $\Fstar$. Recall that under $\Fstar$ a value exceeds $t$ with probability $\qstar(t)$. This probability falls from one at the lowest value $u$ to the size $\mu$ of the atom as $t$ approaches the highest value. The seller must choose her lottery so that $\qstar(t)$ is Nature's best choice at \emph{every} price level $t\in(u,1)$. By \Cref{lem:layer}, it suffices that Nature neither gains nor loses at the margin when it makes values above $t$ slightly more likely.

\paragraph{Nature's marginal gain.}
We measure this gain per additional expected sale, that is, we divide $\ell_t'(q)$ by $A'(q)$. The weighted benchmark then increases at rate $\lambda$. On the other side, the seller gains in two ways.
\begin{itemize}
\item \emph{Competition.} One more high buyer adds a sale if fewer than $k$ rivals are high. If exactly $k$ rivals are high, she adds competition for all $k$ units instead. The seller collects this gain when her threshold is below $t$, which has probability $G(t)$.
\item \emph{Thresholds at $t$.} These are now met more often. How much the seller gains depends on the format that she uses there.
\end{itemize}

\paragraph{The two solutions.}
The seller sets Nature's marginal gain to zero at $q=\qstar(t)$. This condition determines how fast $G$ must rise at $t$, given its current level. If she uses only one format near $t$, it is a linear differential equation for $G$ (\Cref{app:mainproof}). The equation depends on the format, because a threshold earns less under pooling, where some high bidders pay only the floor price. Each equation has one free constant. We choose it so that the Vickrey solution starts at zero at the lowest value and the pooling solution ends at one at the highest value:
\begin{equation}
G_{\mathrm V}(t)=\lambda\HV(q),\qquad G_{\mathrm P}(t)=\lambda\HP(q)-\frac{\Delta(\mu)}{J(q)},\qquad q=\qstar(t).
\label{eq:two}
\end{equation}
Here $\Delta(\mu)=\lambda[I(\mu)-L(\mu)]-J(\mu)$.

\paragraph{Why both formats may be needed.}
A CDF must rise from zero to one. The Vickrey solution starts at zero, but at the highest value it reaches only $\lambda\HV(\mu)$, which equals one only if $a\le\alo$. The pooling solution ends at one, but it starts at zero only if $\Delta(\mu)=0$, that is, if $a\ge\ahi$. Otherwise it is negative near the lowest value. With low support information the seller can therefore use reserves alone, and with high support information she can use pooling alone.

With moderate support information, neither solution works by itself. But the two cross exactly once, at a threshold $\sstar$. Since each differential equation only restricts how often the seller uses thresholds near $t$, she may switch where the solutions meet. She follows the Vickrey solution up to $\sstar$ and the pooling solution afterward. \Cref{fig:cdfs}(a) shows the combined distribution. In all three cases the threshold distribution is the larger of the two solutions, $G=\max\{G_{\mathrm V},G_{\mathrm P}\}$. \Cref{prop:full} writes it out.

\paragraph{The saddle point.}
The resulting auction is $\Mstar$. By construction, $\qstar(t)$ is Nature's best choice at every price level in $(u,1)$. Below $u$ the seller sets no thresholds, so Nature wants every value to exceed these levels. These choices form the distribution $\Fstar$, which is therefore the worst case for $\Mstar$. Conversely, $\Mstar$ earns the most that any mechanism can earn at $\Fstar$ by \Cref{lem:revenue}. It serves as many buyers at the top as capacity allows, never serves a buyer who bids below $u$, and sells every unit when $c>0$. Its loss at $\Fstar$ is thus $V(\lambda,a)$, and no mechanism has a smaller loss there. This proves both inequalities in \eqref{eq:saddle}. The auction is therefore optimal, and $V(\lambda,a)$ is the minimax $\lambda$-regret.

\subsection{What Every Optimal Mechanism Must Do}
\label{sec:necessity}

With moderate support information, the auction in \Cref{thm:main} is not the only optimal one. \Cref{prop:lotteries} in \Cref{app:lotteryset} describes all optimal lotteries over the two formats. Each of them sometimes serves low bidders and sometimes leaves units unsold. Are these features really needed, or could a more familiar auction do as well? The next theorem shows that \emph{every} optimal mechanism must have both, even if it is not a lottery over these two formats. It describes them at $\Fstar$, which is a worst case for every optimal mechanism, because every mechanism loses at least $V(\lambda,a)$ there and an optimal one never loses more.

\begin{theorem}[Service and unsold units]
\label{thm:necessary}
Let $k<n$, and let $\Fstar$ be the distribution in \Cref{thm:main}. Every optimal mechanism in $\calM$ has the following properties at $\Fstar$.
\begin{enumerate}
\item[(i)] A buyer who bids the floor $a$, and whose rivals' values are drawn from $\Fstar$, is served with positive probability, averaged over buyers, if and only if $a>\alo$.
\item[(ii)] Units remain unsold with positive probability if and only if $a<\ahi$.
\end{enumerate}
The probability in (i) and the expected number of unsold units are the same for every optimal mechanism. If $a>\alo$, standard mechanisms are strictly worse: $\VS(\lambda,a)>V(\lambda,a)$.
\end{theorem}

At $\Fstar$, with low support information, an optimal mechanism must sometimes withhold units but never serves a buyer at the floor. With high support information, it sells every unit and must sometimes serve such a buyer. Between the two cutoffs, it must do both. We average over buyers because an optimal mechanism may favor some of them. In fact, \Cref{lem:service} in \Cref{app:lotteries} shows that all optimal mechanisms serve each bid with the same probability at $\Fstar$, averaged over buyers, and hence collect the same expected payment from it. They can still differ in how they achieve this and in how they perform at other distributions.

\paragraph{Why low bidders must be served.}
Let $a>\alo$, and suppose that Nature changes $\Fstar$ slightly, so that each buyer's value is $a$ with a small probability and is drawn from $\Fstar$ otherwise. High bidders are then less common, and the seller earns less from them. The weighted benchmark falls too, but by less because $a>\alo$. Nature would therefore gain if the seller earned nothing from buyers at the floor. But $\Fstar$ is already a worst case for every optimal mechanism, so Nature cannot gain, and the mechanism must sometimes serve these buyers. A standard mechanism never does, because it serves only the highest bidders, and at least $k$ rivals bid above the floor.

\paragraph{Why units must be withheld.}
Let $a<\ahi$, and suppose that Nature makes the highest value slightly more likely but keeps the lowest value fixed. If the seller sold every unit, the weighted benchmark would grow faster than her revenue because $a<\ahi$, and Nature would gain. Since $\Fstar$ is already a worst case, an optimal mechanism must prevent this by sometimes leaving units unsold. This helps because, after the change, a sale to a buyer below the top costs more in discounts to higher bidders than it brings in.

Some sellers cannot withhold units, for example because unsold units are costly to dispose of. The following corollary describes the best mechanism under this additional constraint.

\begin{corollary}[Mandatory sale]
\label{cor:sale}
Let $k<n$, and consider only the mechanisms in $\calM$ that allocate all $k$ units at every bid profile. Among them, $\Pool(s)$ with a random threshold $s$ is optimal for every $a$. This restriction raises the minimax $\lambda$-regret if and only if $a<\ahi$.
\end{corollary}

\section{The Cost of Using Vickrey Auctions}
\label{sec:vickrey}

A Vickrey auction with a reserve price is simpler to explain and more familiar than an auction with a lottery. This section asks how well the seller can do if she uses only this format. We start with no reserve, then let her announce a fixed reserve, and finally let her draw the reserve at random.

As in \Cref{sec:layer}, $q_t$ is the probability that a buyer's value exceeds $t$. If each buyer is above a price with probability $q$, then $A(q)$ is the expected number of units sold to buyers above it, and $C(q)$ is the expected number of units for which there is competition above it.

\subsection{No Reserve or a Fixed Reserve}
\label{sec:fixed}

Many sellers announce a single reserve price, or none at all. We start with the latter.

\paragraph{No reserve.}
Without a reserve, the seller sells every unit for at least $a$ and earns more only through competition. By \Cref{lem:layer}, the loss at each price level $t$ is $B(q_t)$, where
\[
B(q)=\lambda A(q)-C(q)
\]
is the weighted benchmark minus the revenue from competition. This function is the same at every level, so Nature wants the same $q_t$ at every level. The value then never lies strictly between $a$ and $1$, so it is $1$ with this probability and $a$ otherwise.

How likely should the high value be? Let
\[
h(q)=\frac{C'(q)}{A'(q)}=\frac{k\,\Prob(Z=k)}{\Prob(Z<k)},\qquad Z\sim\mathrm{Bin}(n-1,q),
\]
be the gain from competition per additional sale. Each additional sale raises the weighted benchmark by $\lambda$ and the revenue from competition by $h(q)$, which increases in $q$. Nature stops at the probability $\pi_0\in(0,1)$ at which the two are equal, $h(\pi_0)=\lambda$. Hence
\begin{equation}
V_a(\lambda,a)=ka(\lambda-1)+(1-a)B(\pi_0),
\label{eq:VA}
\end{equation}
and in the unique worst case each buyer's value is $1$ with probability $\pi_0$ and $a$ otherwise.

\paragraph{A fixed reserve.}
A fixed reserve $s$ above the floor has an immediate cost. Nature can place values just below it, so that the seller loses sales that still count in the benchmark. In the limit, the worst case again has only two values, $1$ and a value just below $s$.

Raising $s$ slightly has two effects. The seller earns more on each unit that is sold at the reserve price. But the values just below the reserve rise too, so each unsold unit adds more to the benchmark. The first effect is larger if high values are likely, and the second if they are unlikely. At the best reserve, the two effects are equal at the probability that Nature chooses.

\begin{theorem}[Optimal fixed reserve]
\label{thm:fixed}
Let $k<n$. There are a reserve $t_f\in(0,1)$ and a cutoff $a_f$ with $0<a_f<t_f$, neither of which depends on $a$. If $a<a_f$, the unique best fixed reserve is $t_f$. If $a>a_f$, it is best to use no reserve. At $a=a_f$, both are optimal.
\end{theorem}

\Cref{prop:fixed-full} in \Cref{app:rand} gives $t_f$, $a_f$, and the minimax value in closed form. The optimal fixed reserve does not adjust gradually to the support information. With the reserve $t_f$, a higher floor does not help the seller, because Nature's values, $1$ and just below $t_f$, are above the floor anyway. Without a reserve it does help, because she sells every unit for at least $a$. She therefore uses the same reserve $t_f$ as long as $a<a_f$, and no reserve once $a>a_f$.

\subsection{A Random Reserve}
\label{sec:random}

A random reserve is optimal among all mechanisms if $a\le\alo$. If $a>\alo$, the optimal mechanism uses a lottery, which is not available here. A seller who can only choose a reserve then protects herself against low bids by using \emph{no} reserve with some probability $\beta$. Otherwise she draws a reserve from an interval $[r,1]$ that starts strictly above the floor. She never uses a reserve slightly above the floor, because it risks a sale for a small gain in price.

\paragraph{The worst-case distribution.}
Nature's distribution has the same gap between $a$ and $r$. A buyer's value equals the floor with probability $1-\pi$. With probability $\pi$, it is drawn from the equal-revenue distribution that starts at $r$. We denote this distribution by $\Fp$, where $0<\pi\le1$ and $a\le r\le1$ with $r>0$. A value thus exceeds $t$ with probability $\pi$ if $a\le t<r$ and with probability $\pi r/t$ if $r\le t<1$. Every price in $[r,1]$ earns the same expected revenue $\pi r$ from a single buyer.

Three conditions determine $\beta$, $\pi$, and $r$.
\begin{itemize}
\item \emph{Nature does not want to use the gap.} The seller must use no reserve often enough. Otherwise Nature would move values from the floor into the gap, where they raise the benchmark but are not served when a reserve is drawn.
\item \emph{The seller is indifferent between no reserve and a reserve in $[r,1]$.} Without a reserve, a buyer often pays only $a$, but she wins more often.
\item \emph{Nature does not want to change the values above $r$.} As in \Cref{sec:construct}, this gives a differential equation for the CDF of the reserve, which must reach one at the highest value.
\end{itemize}
If the floor is high enough, no $r<1$ satisfies all three conditions. The seller then uses no reserve, which is a best response to the worst case without a reserve (\Cref{sec:fixed}).

\begin{theorem}[Optimal random reserve]
\label{thm:rand}
Let $k<n$. There is a cutoff $a_0<1$, larger than both $a_f$ and $\ahi$, such that the optimal random reserve and its worst case are as follows.
\begin{itemize}
\item If $a\le\alo$, they are the auction and the distribution in \Cref{thm:main}, and $\VR=V$.
\item If $\alo<a<a_0$, the seller uses no reserve with probability $\beta\in(0,1)$ and otherwise draws a reserve from a continuous distribution on $[r,1]$, where $a<r<1$. The worst case is $\Fp$ with $\pi_0<\pi<1$.
\item If $a\ge a_0$, the seller uses no reserve, the worst case is as in \Cref{sec:fixed}, and $\VR=V_a$.
\end{itemize}
The optimal reserve distribution on $[a,1]$ and its worst-case distribution are unique. Randomizing the reserve strictly improves on the best fixed reserve if and only if $a<a_0$.
\end{theorem}

\Cref{prop:rand-full} in \Cref{app:rand} gives the cutoff, the reserve distribution, its worst case, and the minimax value in closed form, up to one equation for $\pi$. Since $a_0>\ahi$, there is a range of $a$ in which the unrestricted optimum always sells every unit, whereas the best random reserve still sometimes withholds units.

As $a$ increases from $\alo$ to $a_0$, the probability $\beta$ of using no reserve increases continuously from zero to one. At the same time Nature places more weight on the floor, as $\pi$ decreases from $1$ to $\pi_0$.

How much does each additional tool help? Consider regret with two units and three buyers at $a=0.3$, the setting of \Cref{fig:cdfs}. Without a reserve, the seller's regret is $0.808$. A fixed reserve does not lower it, because $a>a_f\approx0.176$. A random reserve lowers it to $0.683$, and the optimal auction, which can also serve low bidders by lottery, lowers it only a little further, to $0.674$. In this example, most of the gain thus comes from randomizing the reserve. The lottery can matter much more. With four units, eight buyers, and $a=0.5$, a random reserve lowers the regret only from $1.138$ to $1.116$, whereas the optimal auction lowers it to $0.867$.

\section{Standard Mechanisms}
\label{sec:standard}

In many auctions, the highest bids win. The optimal auction does not always have this property, because it may allocate leftover units by lottery, and a buyer can then lose to someone who bid less. Selling to a lower bidder over a higher one can look arbitrary, and some sellers may not be allowed to do it. We therefore consider standard mechanisms, in which only the $k$ highest bidders can win, although some units may stay unsold. The Vickrey auctions of \Cref{sec:vickrey} are standard, but they use the same reserve whatever the buyers bid. A standard mechanism can also set each buyer's price based on the rival bids. This flexibility does not help the seller if there is a single unit. With several units, it helps for intermediate values of $a$. If $a$ is low, a common reserve is already optimal among all mechanisms, and if $a$ is high, the seller should accept every bid.

\subsection{When Do Standard Mechanisms Beat a Common Reserve?}
\label{sec:std-result}

The next theorem compares the minimax value $V$ over all mechanisms, $\VS$ over standard mechanisms, and $\VR$ over common reserves. Recall that $V_a$ is the worst-case loss without a reserve, and that the best common reserve is no reserve if and only if $a\ge a_0$.

\begin{theorem}[Standard mechanisms and common reserves]
\label{thm:std}
Let $k<n$. There is a cutoff $a_s\in[a_0,1)$ such that an auction without a reserve is optimal among standard mechanisms if and only if $a\ge a_s$. If $k=1$, then $a_s=a_0$, and $\VS=\VR$ for every $a$. If $k>1$, then $a_s>a_0$, and
\par\vspace{4pt}
\begin{equation*}
\renewcommand{\arraystretch}{1.25}
\begin{array}{rcll}
V&=&\VS=\VR&\text{if }\ 0\le a\le\alo,\\[2pt]
V&<&\VS<\VR&\text{if }\ \alo<a<a_s,\\[2pt]
V&<&\VS=\VR=V_a&\text{if }\ a_s\le a<1.
\end{array}
\end{equation*}
\end{theorem}

Why can a standard mechanism do better than a common reserve? A reserve raises the price that a buyer pays if her value is high, but it may lose a sale if her value is low. This risk depends on the rivals. Suppose that there are three buyers and two units. If no rival bids high, three low bidders share two units, and each wins with probability $2/3$. If one rival bids high, two low bidders share the last unit, and each wins with probability $1/2$. The seller therefore has less to lose from a reserve in the second case. A standard mechanism can use a higher reserve only in that case, whereas a common reserve must be the same in both.

This also suggests when a standard mechanism does not help. With a single unit, a low bid can win only if no rival bids high, so there is only one case to consider.\footnote{Theorem~2 of \citet{abb-support} states that a different standard mechanism is optimal for a single unit when $a\ge\alo$. \Cref{app:one} shows that this fails for $\alo<a<a_0$.} If $a\ge a_s$, a sale at the floor is worth so much that the seller should not risk it even for the last unit.

The cutoff $a_s$ has a simple formula, which we give in \Cref{sec:improve}. For $\alo<a<a_s$, however, we do not know the exact value of $\VS$ or an optimal standard mechanism. \Cref{lem:ramsey} below gives a lower bound. In the setting of \Cref{fig:cdfs}, it implies that $\VS$ is at least $0.682$, compared with $\VR\approx0.683$, so the gain is small there.

The next two subsections explain the main steps of the proof. \Cref{sec:improve} constructs a standard mechanism that is better than every common reserve for $k>1$ and $\alo<a<a_s$. \Cref{sec:stdlower} shows that no such mechanism exists if $k=1$ or $a\ge a_s$. The other parts of the theorem follow from \Cref{thm:main,thm:necessary}.

\subsection{Improving on a Common Reserve}
\label{sec:improve}

Let $1<k<n$ and $\alo<a<a_s$. We construct a standard mechanism with a smaller worst-case loss than every common reserve. Start from the optimal common reserve of \Cref{thm:rand} and its worst case $\Fp$. With probability $\beta>0$ this auction uses no reserve, where $\beta=1$ if $a\ge a_0$. Choose a price $t$ between $a$ and $r$, where $\Fp$ places no values, and add this rule when no reserve is used.
\begin{center}
\emph{If exactly $k-1$ rivals bid at least $t$, then a buyer must also bid at least $t$ to win.}
\end{center}
Everything else stays the same. A winner must be among the $k$ highest bidders, ties are broken by priority, and a winner pays her critical bid. If the rule excludes a buyer, her unit stays unsold. The auction remains truthful because the rule for each buyer depends only on her rivals' bids, and it remains standard because the rule never adds a winner.

How does revenue change at $\Fp$? Recall from \Cref{sec:random} that under $\Fp$ a value is equal to the floor with probability $1-\pi$, and otherwise it is at least $r$, in which case we call it high. Without a reserve, a buyer who faces $j<k$ high rivals wins for sure if her value is high. Otherwise she competes with the other low bidders for the remaining $k-j$ units. She thus wins with probability
\begin{equation}
g_j(\pi)=\pi+(1-\pi)\frac{k-j}{n-j},
\label{eq:gj}
\end{equation}
which decreases with $j$. The new rule matters to her only if exactly $k-1$ of her rivals are high, which has probability $P_{k-1}(\pi)=\Prob(\Bin(n-1,\pi)=k-1)$. She then pays $t$ if her value is high, or $\pi t$ in expectation, instead of $a\,g_{k-1}(\pi)$. Since no reserve is used with probability $\beta$, the expected gain from all buyers is $n\beta P_{k-1}(\pi)\bigl(\pi t-a\,g_{k-1}(\pi)\bigr)$. This is positive for $t$ close to $r$ if $\pi r>a\,g_{k-1}(\pi)$. For $a<a_0$, the seller is indifferent between no reserve and the reserve $r$, so $\pi r$ equals $a$ times the average of the $g_j(\pi)$, weighted by the probability of $j$ high rivals given that fewer than $k$ are high. This average is larger than its smallest term $g_{k-1}(\pi)$, and the inequality follows. For $a\ge a_0$, we have $\pi=\pi_0$ and $r=1$, and the inequality holds if and only if $a<\pi_0/g_{k-1}(\pi_0)$. This is the cutoff $a_s$ in \Cref{thm:std}.

The rule thus raises revenue at $\Fp$, but it may lower revenue at other distributions. We therefore use it only with a small probability. Since the worst case $\Fp$ is unique, it suffices to consider two kinds of distributions. If the common reserve performs almost as poorly at $F$ as at $\Fp$, then $F$ places almost the same probability above $t$ and almost all remaining values close to the floor. The rule is still profitable at such an $F$. At every other distribution, the loss of the common reserve is below its worst case by at least a fixed amount, which covers the cost of the rule if its probability is small enough. The worst-case loss therefore falls. \Cref{app:construct} gives an explicit probability.

\subsection{When a Common Reserve Is Optimal}
\label{sec:stdlower}

It remains to show that no standard mechanism improves on a common reserve if $k=1$ or $a\ge a_s$. If low values are almost equal, the seller should not be able to tell which low bids will win. The only useful information in the rivals' bids is then how many of them are high. For each such number, she can either reject a buyer's low bids by charging $r$, or accept them. The next lemma says that no standard mechanism can do better than this.

\begin{lemma}[Lower bound for standard mechanisms]
\label{lem:ramsey}
Let $0<\pi<1$ and $a<r\le1$. Suppose that values are drawn from $\Fp$ and ties are broken at random, and that the seller chooses, for each number $j<k$ of high rivals, whether to accept or reject a buyer's low bids. The worst-case loss of every standard mechanism is at least the smallest loss that she can achieve in this way.
\end{lemma}

A common reserve must make the same choice for every $j$. It is optimal if different choices do not help. If $k=1$, there is only one choice to make, because a low bid can win only if no rival is high. If $a\ge a_s$, then in the worst case without a reserve it is best to accept low bids for every $j$. In both cases, the bound in the lemma equals $\VR$. \Cref{app:ramsey} gives the bound as a formula.

Why can the seller not predict which low bids will win? At $\Fp$ itself she can, because she can choose how to break ties. If there are two buyers and one unit, and the first buyer wins every tie, the second buyer cannot win with a low bid when the first one bids low. The seller can then charge the second buyer a higher price without losing a sale. Adding a little noise to the low values does not help Nature if the seller knows its distribution, because a rival's low bid then shows how likely another low bid is to win.

Nature can prevent this by choosing the low values \emph{after} observing the mechanism. She looks for low values close to the floor to which the mechanism responds in almost the same way. Such values always exist. If we round the probabilities with which the mechanism serves a buyer, there are only finitely many possible responses but infinitely many low bids, so infinitely many low bids lead to the same response. With more than two buyers, the same argument applies to groups of low rival bids (\Cref{app:ramsey}).

\subsection{No Saddle Point for Standard Mechanisms}
\label{sec:order}

We proved that the optimal auction and the best common reserve are optimal by finding a saddle point, that is, a mechanism and a distribution that are best responses to each other (\Cref{thm:main,thm:rand}). \Cref{sec:stdlower} took a different route, because the seller can exploit the ties in $\Fp$. The next result shows that no other distribution would have worked either.

\begin{proposition}[No saddle point]
\label{prop:no-saddle}
Let $k<n$. If $\alo<a<1$, then
\[
\sup_{F\in\calF}\ \inf_{M\in\calM_{\Std}}\Loss_\lambda(M,F)\ <\ \inf_{M\in\calM_{\Std}}\ \sup_{F\in\calF}\Loss_\lambda(M,F).
\]
If $a\le\alo$, the two sides are equal.
\end{proposition}

On the left, the seller knows the distribution when she designs the mechanism. On the right, she does not. A saddle point would make the two sides equal, so standard mechanisms have none for $a>\alo$. Whatever distribution Nature chooses, some standard mechanism has a loss below $\VS$ against it. This is true even when a common reserve is optimal among standard mechanisms, for example with a single unit. The common reserve then has the smallest worst-case loss, but a seller who knew its worst-case distribution could do better with another standard mechanism. A tight lower bound must therefore let the distribution depend on the mechanism, as in \Cref{sec:stdlower}. For $a\le\alo$, the optimal auction is itself a common reserve, so the saddle point in \Cref{thm:main} also applies to standard mechanisms.

\section{The Maximin Ratio}
\label{sec:ratio}

Regret measures the seller's loss in absolute terms. The maximin ratio instead measures the share of the benchmark that she can guarantee at every distribution. \Cref{sec:ratio-opt} characterizes the optimal mechanism, and \Cref{sec:ratio-classes} turns to Vickrey auctions and standard mechanisms. \Cref{sec:numbers} uses the ratio to quantify how much each feature of the auction is worth. We assume $0<a<1$, because no mechanism guarantees a positive ratio when $a=0$ (\Cref{app:zero}).

\subsection{The Optimal Mechanism}
\label{sec:ratio-opt}

As in \citet{abb-support}, the ratio follows from the $\lambda$-regret. A mechanism guarantees the share $\lambda$ of the benchmark if and only if its loss $\lambda\Bench(F)-\Rev(M,F)$ is at most zero at every distribution. The maximin ratio $\alpha$ is therefore the weight at which the minimax $\lambda$-regret is zero, and there is exactly one such weight (\Cref{app:zero}). The optimal mechanism is the auction in \Cref{thm:main} at this weight.

\begin{theorem}[Optimal ratio]
\label{thm:ratio}
Let $k<n$ and $0<a<1$. The auction and the distribution in \Cref{thm:main} at the weight $\lambda=\alpha$ form a saddle point for the ratio. There is a cutoff $\tau\in(0,1)$, which depends only on $n$ and $k$, such that this auction uses both formats if $a<\tau$ and only pooling if $a\ge\tau$. Moreover, $\alpha$ is strictly larger than $\astd$, the ratio of the best standard mechanism.
\end{theorem}

The most important difference from regret is that the first regime of \Cref{thm:main}, in which a random reserve is optimal, never arises. For regret, distributions with uniformly low values are harmless, because there is little revenue to lose. But a mechanism that never sells when all values are close to the floor has a ratio of zero there, so the seller must sell at the floor with positive probability. A Vickrey auction can do this only by sometimes giving up its reserve altogether, whereas a pooling auction sells to low bidders and still charges high bidders more. The last part of the theorem extends this conclusion to all standard mechanisms: however small $a$ is, serving only the $k$ highest bidders lowers the guarantee.

The cutoff $\tau$ separates the region where the seller sometimes leaves units unsold from the region where she always sells everything. It is low if units are scarce: with eight buyers, it is below $0.01$ for one or two units but $0.48$ for seven. It is also always lower than the corresponding cutoff $\ahi$ for regret, so the seller sells every unit more often under the ratio. In the setting of \Cref{fig:cdfs}, with three buyers, two units, and $a=0.3$, the ratio-optimal auction only pools, whereas the regret-optimal auction uses both formats.

The next result describes how the ratio and the cutoff change with supply and competition.

\begin{proposition}[Supply and competition under the ratio]
\label{prop:ratio-cs}
Let $0<a<1$.
\begin{enumerate}
\item[(i)] For $k\le n$, the ratio $\alpha$ decreases strictly with the number of units $k$ and increases strictly with the number of buyers $n$.
\item[(ii)] For $k<n$, the cutoff $\tau$ increases strictly with the number of units $k$ and decreases strictly with the number of buyers $n$.
\end{enumerate}
\end{proposition}

Additional units weaken competition, so the seller can guarantee only a smaller share of the benchmark. Additional buyers have the opposite effect. The cutoff $\tau$ moves in the same direction as the cutoffs for regret in \Cref{prop:cs}. As there, additional units make reserves more attractive, because a high bidder more often pays the seller's threshold rather than a rival's bid. There is also an opposing effect. The ratio itself falls, and a lower weight on the benchmark favors pooling. The first effect is stronger.

The ratio itself is easy to compute. For $a\le\tau$, Nature uses the equal-revenue distribution that starts at $a$. The seller earns $A(a)$ there and the benchmark is $W(a)$ (\Cref{sec:bound}), so $\alpha=A(a)/W(a)$. For $a>\tau$, the ratio solves one equation in one unknown (\Cref{app:zero}). If $k=n$, it is $1/(1-\log a)$, as for a single buyer in \citet{eren}. A common random reserve then attains it, whereas the auction without a reserve guarantees only the fraction $a$.

\subsection{Vickrey Auctions and Standard Mechanisms}
\label{sec:ratio-classes}

We compare the ratios $\alpha_a$ without a reserve, $\adet$ with a fixed reserve, $\arand$ with a random reserve, and $\astd$ for the best standard mechanism. A fixed reserve above the floor sells nothing when all values equal the floor, so its ratio is zero. The best fixed reserve is thus no reserve, and $\adet=\alpha_a$. A random reserve or another standard mechanism can guarantee more, but only if $a$ is not too high.

\begin{proposition}[When no reserve is best]
\label{prop:ratio-reserve}
Let $k<n$. There are cutoffs $0<\tau_0\le\tau_s<1$, which depend only on $n$ and $k$, such that for every $a\in(0,1)$
\[
\arand=\alpha_a\iff a\ge\tau_0,\qquad\astd=\alpha_a\iff a\ge\tau_s.
\]
If $k=1$, then $\tau_0=\tau_s$ and $\astd=\arand$ for every $a$. If $1<k<n$, then $\tau_0<\tau_s$, and $\astd>\arand$ if and only if $a<\tau_s$.
\end{proposition}

The cutoffs $\tau_0$ and $\tau_s$ play the same role as $a_0$ and $a_s$ under regret (\Cref{thm:rand,thm:std}): above them, a random reserve, or any other standard mechanism, does no better than no reserve. As before, letting prices depend on the rivals' bids helps only if there are several units. But under regret it does not help if $a\le\alo$, because a random reserve is then optimal among all mechanisms. Under the ratio, this case never arises, and such prices help for every $a<\tau_s$.

\subsection{How Much Is Each Feature Worth?}
\label{sec:numbers}

\Cref{tab:map} collects the comparisons from \Cref{sec:proof,sec:vickrey,sec:standard,sec:ratio}. Each entry gives the values of $a$ at which a restriction on the auction strictly lowers the seller's guarantee. Under regret, every restriction is costless for some values of $a$. Under the ratio, serving only the highest bidders is always costly, and a fixed reserve above the floor never helps.

\begin{table}[t]
\centering
\caption{When Restrictions on the Auction Are Costly}
\label{tab:map}
\small
\renewcommand{\arraystretch}{1.12}
\begin{tabular*}{\textwidth}{@{\extracolsep{\fill}}llll@{}}
\toprule
Mechanism class & Additional restriction & Regret increases if & Ratio decreases if\\
\midrule
All DSIC mechanisms & Sell every unit & $a<\ahi$ & $a<\tau$\\
All DSIC mechanisms & Standard & $a>\alo$ & Always\\
Standard mechanisms & Vickrey, random reserve & $k>1$, $\alo<a<a_s$ & $k>1$, $a<\tau_s$\\
Vickrey, random reserve & Fixed reserve & $a<a_0$ & $a<\tau_0$\\
Vickrey, fixed reserve & No reserve & $a<a_f$ & Never\\
\bottomrule
\end{tabular*}

\smallskip
\begin{minipage}{\textwidth}\footnotesize
\emph{Note.} Here $0<a<1$ and $1\le k<n$. Each row compares the best performance in the class with the best performance under the additional restriction. For two units and three buyers, the regret cutoffs are $\alo\approx0.244$, $\ahi\approx0.391$, $a_f\approx0.176$, $a_0\approx0.715$, and $a_s\approx0.732$, and the ratio cutoffs are $\tau\approx0.212$, $\tau_0\approx0.675$, and $\tau_s\approx0.699$.
\end{minipage}
\end{table}

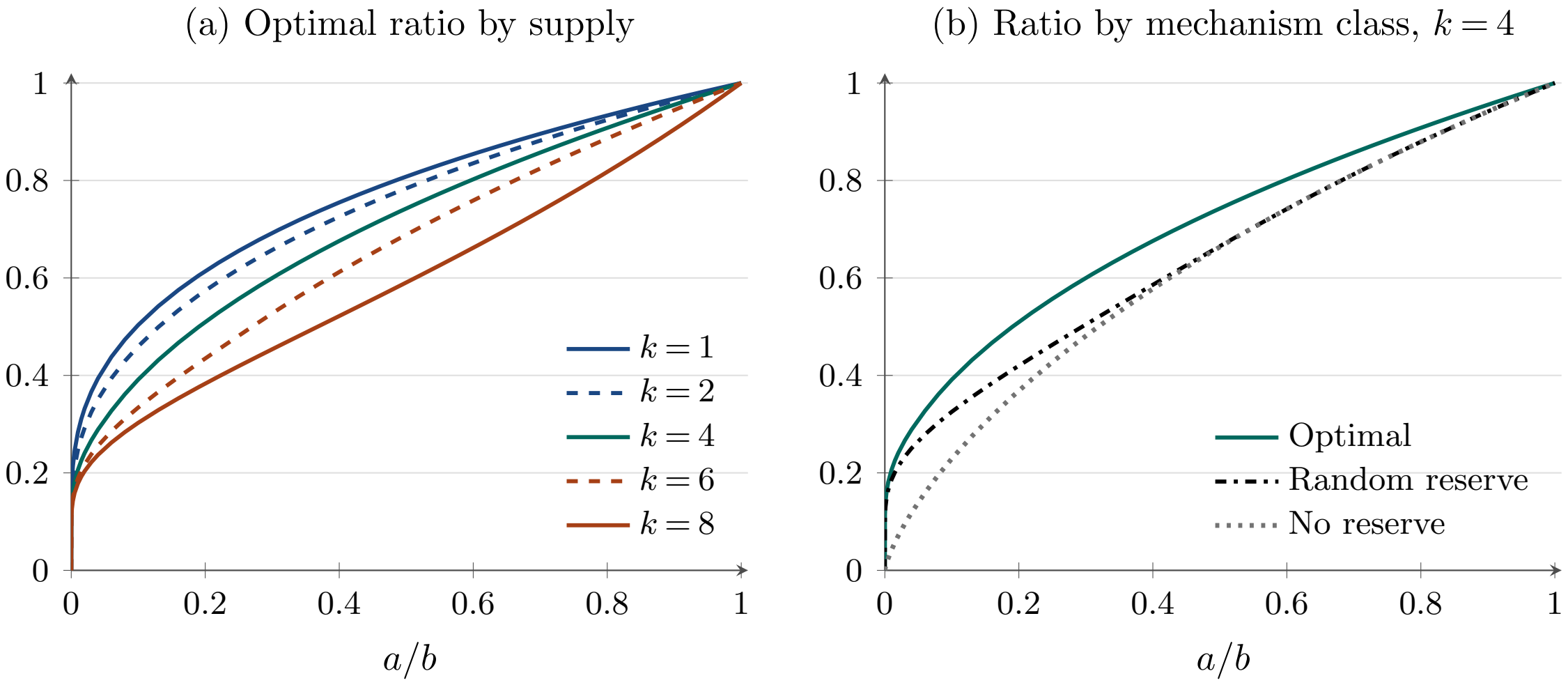
\begin{figure}[t]
\centering
\begin{tikzpicture}
\pgfplotsset{lev/.style={
  width=.485\linewidth,height=6.3cm,xmin=0,xmax=1.01,ymin=0,ymax=1.02,
  xtick={0,.2,.4,.6,.8,1},ytick={0,.2,.4,.6,.8,1},
  tick label style={font=\footnotesize},tick align=outside,axis lines=left,
  tick style={black!70},axis line style={black!70},ymajorgrids=true,grid style={black!12},
  title style={font=\small,yshift=-2pt},font=\small,xlabel={$a/b$},
  every axis plot/.append style={no marks,line width=1.1pt},
  legend style={font=\footnotesize,draw=none,fill=none,at={(.98,.03)},anchor=south east,legend cell align=left}}}
\begin{axis}[lev,name=lv,title={(a) Optimal ratio by supply}]
 \addplot[navy] coordinates {\plotRatioOne};
 \addplot[navy,dashed] coordinates {\plotRatioTwo};
 \addplot[teal] coordinates {\plotRatioFour};
 \addplot[rust,dashed] coordinates {\plotRatioSix};
 \addplot[rust] coordinates {\plotRatioEight};
 \legend{$k=1$,$k=2$,$k=4$,$k=6$,$k=8$}
\end{axis}
\begin{axis}[lev,at={(lv.east)},anchor=west,xshift=1.3cm,title={(b) Ratio by mechanism class, $k=4$}]
 \addplot[teal] coordinates {\plotRatioFour};
 \addplot[black,dashdotted] coordinates {\plotClassRand};
 \addplot[black!55,dotted,line width=1.3pt] coordinates {\plotClassFloor};
 \legend{Optimal,Random reserve,No reserve}
\end{axis}
\end{tikzpicture}
\caption{Maximin Ratios for Eight Buyers}
\label{fig:ratio}

\smallskip
\begin{minipage}{\textwidth}\footnotesize
\emph{Note.} In panel (b), the best fixed reserve coincides with no reserve, and the best standard mechanism lies between the random reserve and the optimum.
\end{minipage}
\end{figure}

To see how large these costs are, we compute the ratios for eight buyers. \Cref{fig:ratio} shows them for all values of $a/b$, and \Cref{tab:ratio} reports them for one, four, and seven units when values are known to within a factor of four or a factor of two. For several units and $a<\tau_s$, the table reports an upper bound for the best standard mechanism, which follows from \Cref{lem:ramsey} (\Cref{app:stdbound}).

\begin{table}[t]
\centering
\caption{Guaranteed Share of the Benchmark for Eight Buyers (in Percent)}
\label{tab:ratio}
\small
\begin{tabular}{@{}lccc@{\hspace{2.6em}}ccc@{}}
\toprule
& \multicolumn{3}{c@{\hspace{2.6em}}}{$a/b=0.25$} & \multicolumn{3}{c@{}}{$a/b=0.5$}\\
\cmidrule(l{\tabcolsep}r{2.6em}){2-4}\cmidrule{5-7}
Number of units $k$ & 1 & 4 & 7 & 1 & 4 & 7\\
\midrule
No reserve or best fixed reserve & 56.4 & 42.7 & 34.1 & 75.6 & 66.4 & 59.0\\
Best common random reserve & 56.8 & 46.3 & 43.0 & 75.6 & 66.5 & 61.1\\
Best standard mechanism, at most & 56.8 & 47.6 & 43.5 & 75.6 & 67.0 & 61.6\\
Optimal mechanism & 65.6 & 55.7 & 44.6 & 80.8 & 74.2 & 64.4\\
\bottomrule
\end{tabular}
\end{table}

Even coarse support information is valuable. With eight buyers, if the upper bound is ten times the lower bound, the seller guarantees between about $30\%$ and $50\%$ of the benchmark for one to eight units. If it is twice the lower bound, she guarantees between $59\%$ and $81\%$. The guarantee falls with the number of units, as competition for each unit weakens (\Cref{prop:ratio-cs}).

Which feature matters most depends on supply and on support information. With a single unit, competition already limits the role of a reserve. Randomizing the reserve adds at most $0.4$ percentage points in \Cref{tab:ratio}, whereas serving lower bidders adds another $8.8$ points if $a/b=0.25$ and $5.2$ points if $a/b=0.5$. With seven units, nearly every buyer can be served. Prices are then set by the seller rather than by rivals, and it is more important that Nature cannot predict them. If $a/b=0.25$, randomizing the reserve adds $8.9$ points, and the optimal mechanism adds only another $1.6$ points. If $a/b=0.5$, the order is reversed, with gains of $2.1$ and $3.3$ points.

If only the $k$ highest bidders may win, prices that depend on the rivals' bids add little. With eight buyers, they add at most $1.3$ points to the best random reserve for every $k$ and $a/b$ (\Cref{app:stdbound}). This gain disappears in large markets, whereas the gain from the lottery does not.

\begin{proposition}[Large markets]
\label{prop:large}
Let $0<a<1$, and let $k$ grow without bound, with $n\ge k$.
\begin{enumerate}
\item[(i)] Both $\arand$ and $\astd$ converge to $1/(1-\log a)$, the maximin ratio for a single buyer.
\item[(ii)] If $k/n$ converges to some $\theta\in(0,1)$, then $\alpha$ converges to a strictly larger number.
\end{enumerate}
\end{proposition}

In a large market, Nature can make high values about as common as units. Few units are then left for low bidders, and high bidders face little competition. The seller earns about as much from each unit as she would from a single buyer. The number of high bids is also nearly certain, so there is little to gain from prices that depend on it. The lottery, in contrast, remains valuable. A standard mechanism that accepts low bids gives up its threshold. In a pooling auction, the lottery has more buyers than units, so a low bid wins only some of the time, and the threshold still raises what high bidders pay.

\begin{figure}[t]
\centering
\begin{tikzpicture}
\begin{axis}[width=.62\linewidth,height=6.4cm,xmin=0,xmax=1.01,ymin=0,ymax=1.02,
  xtick={0,.2,.4,.6,.8,1},ytick={0,.2,.4,.6,.8,1},
  tick label style={font=\footnotesize},tick align=outside,axis lines=left,
  tick style={black!70},axis line style={black!70},ymajorgrids=true,grid style={black!12},
  font=\small,xlabel={$\theta=k/n$ (units per buyer)},ylabel={Maximin ratio},
  every axis plot/.append style={no marks,line width=1.1pt},
  legend style={font=\footnotesize,draw=none,fill=none,at={(1.04,.5)},anchor=west,legend cell align=left}]
 \addlegendimage{black,line width=1.1pt}\addlegendentry{Optimal}
 \addlegendimage{black,dashed,line width=.8pt}\addlegendentry{Standard}
 \addplot[forget plot,navy] coordinates {\plotLargeHalf};
 \addplot[forget plot,rust] coordinates {\plotLargeQuarter};
 \addplot[forget plot,teal] coordinates {\plotLargeTenth};
 \addplot[forget plot,navy,dashed,line width=.8pt] coordinates {(0,\stdLargeHalf) (1,\stdLargeHalf)};
 \addplot[forget plot,rust,dashed,line width=.8pt] coordinates {(0,\stdLargeQuarter) (1,\stdLargeQuarter)};
 \addplot[forget plot,teal,dashed,line width=.8pt] coordinates {(0,\stdLargeTenth) (1,\stdLargeTenth)};
 \begin{scope}[every node/.style={font=\footnotesize,anchor=south west,inner sep=1.5pt}]
  \node[navy] at (axis cs:.015,.781) {$a/b=0.5$};
  \node[rust] at (axis cs:.015,.622) {$a/b=0.25$};
  \node[teal] at (axis cs:.015,.474) {$a/b=0.1$};
 \end{scope}
\end{axis}
\end{tikzpicture}
\caption{Maximin Ratios in Large Markets}
\label{fig:large}

\smallskip
\begin{minipage}{\textwidth}\footnotesize
\emph{Note.} The figure shows the limits as the number of units grows and $k/n$ converges to $\theta$ (\Cref{prop:large}).
\end{minipage}
\end{figure}
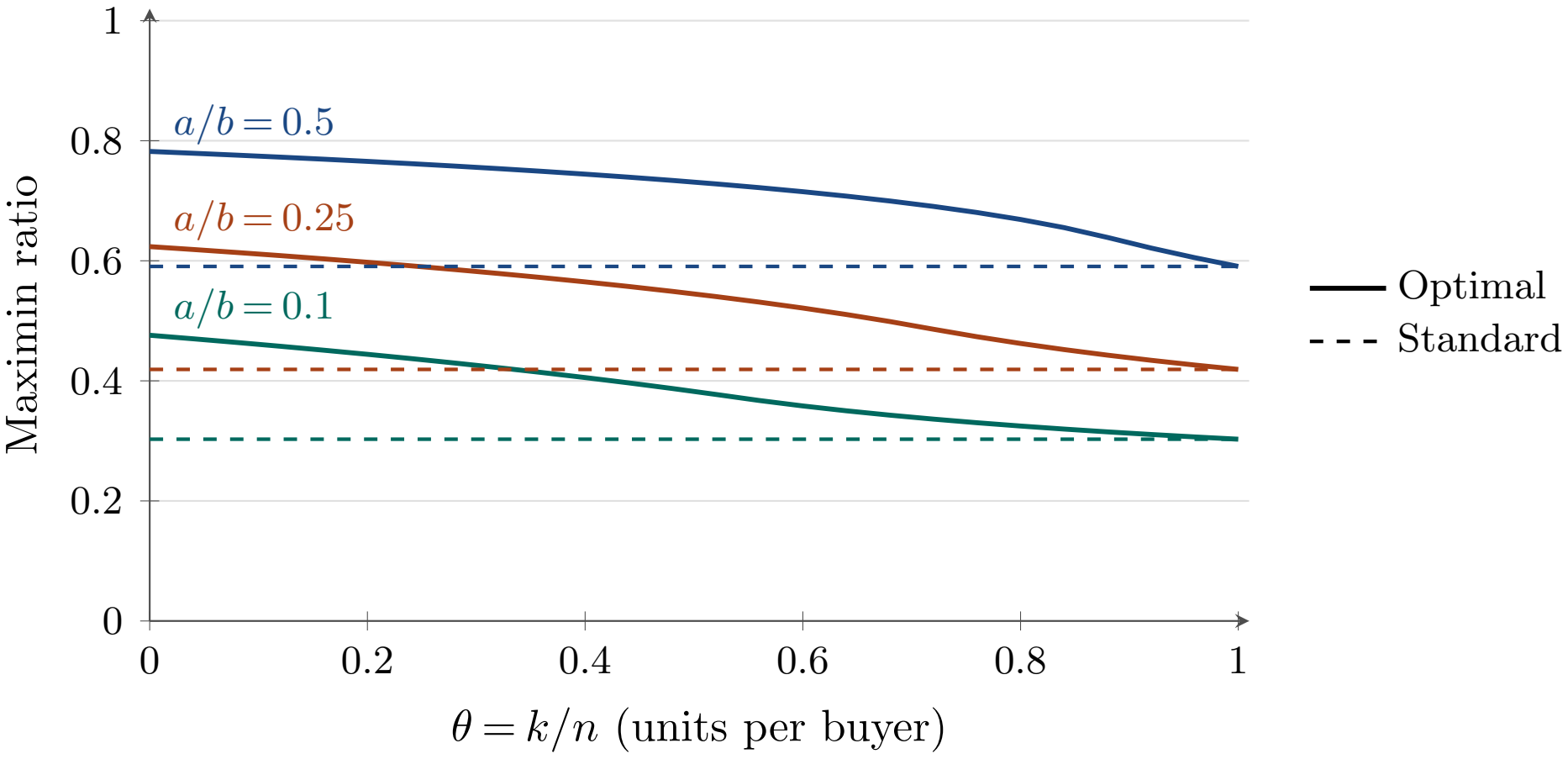

\Cref{fig:large} shows both limits for three values of $a/b$. The gap between the solid and the dashed line of the same color is the gain from the lottery. The best standard mechanism does not benefit from scarcity, so its line is flat. The gain is therefore largest when there are few units per buyer. As $\theta$ approaches zero, it is between $17$ and $21$ percentage points. It vanishes as the number of units approaches the number of buyers.

The limit in part~(ii) has an explicit formula. It is \mbox{$1/[1+\log(\theta/a)]$} if $a$ is small enough for the given $\theta$. This is the maximin ratio for a single buyer whose value is known to be at least $a/\theta$ rather than $a$. The reason is that, in the worst case, the $k$ highest values are almost exactly those above $a/\theta$. For example, let $\theta=0.75$ and $a/b=0.25$. The lottery is then worth as much as raising the lower bound from one quarter of $b$ to one third. The limit is $47.7\%$ of the benchmark, compared with $41.9\%$ for the best standard mechanism. \Cref{app:stdbound} gives the exact condition on $a$ and the limit for larger $a$.

The advantage of the lottery can also grow with the market. Let $k=n/2$ and $a/b=0.5$. The optimal mechanism guarantees $3.9$ percentage points more than the best random reserve with two buyers, $7.7$ more with eight, and $12.7$ more with $64$. In the limit, it guarantees $73.1\%$ of the benchmark, compared with $59.1\%$ for the best standard mechanism.

\section{Conclusion}
\label{sec:conclusion}

A seller with several units who knows only the range of buyer values can protect herself against an unfavorable distribution in two ways. She can refuse to sell at low prices, or she can sell every unit and offer some of them by lottery. This paper shows when to use each if there are fewer units than buyers. With little support information, a random reserve minimizes regret. With precise support information, the seller should always sell all units and use a random threshold to decide who receives priority and what they pay. In between, she should mix the two. Additional supply moves the optimal design toward reserve prices, and additional buyers move it toward the lottery. If the seller cares about the share of the benchmark that she can guarantee, she should always use the lottery to some extent.

When there are fewer units than buyers, auctions that serve only the highest bidders are optimal under regret if and only if support information is low, and they never attain the optimal ratio. Among them, a common random reserve is the best choice for a single unit. With several units this fails on an interval of $a/b$, because the profitability of a higher price depends on how many units are still contested. In large markets, the gain from adjusting prices in this way disappears under the ratio, but the gain from the lottery remains if units and buyers grow in proportion.

There are two natural directions for future work. One is to relax the assumption of unit demand beyond buyers who value several units equally (\Cref{prop:demand}). If a buyer's value decreases with the number of units, she has several values rather than one, and a lottery affects the prices of several units at once. The other is to allow resale. A buyer who wins a unit by lottery may then sell it to a buyer with a higher value, which gives high-value buyers less reason to bid high in the auction. When the seller knows the distribution of values, optimal auctions with resale have been studied by \citet{zheng-resale} and, if she does not know how resale takes place, by \citet{carroll-segal}. Resale then reduces the gain from a lottery but need not eliminate it \citep{loertscher-muir}. It is an open question how she should sell if she knows neither the distribution nor how resale takes place. Both directions matter for auctions of carbon allowances and Treasury bills, in which bidders typically want many units and can trade them afterward.

\bibliographystyle{informs2014}
\bibliography{references}

\clearpage
\pagenumbering{arabic}
\renewcommand{\thepage}{App-\arabic{page}}
\setcounter{page}{0}%
\setcounter{footnote}{0}
\pagestyle{companion}
\addtocontents{toc}{\protect\setcounter{tocdepth}{2}}

\begin{center}
{\Large\bfseries Electronic Companion:\\[4pt] Robust Multi-Unit Auctions\par}
\medskip
{\large Jerry Anunrojwong\footnote{Yale School of Management. Email: \texttt{jerry.anunrojwong@yale.edu}.}\par}
\end{center}

\bigskip
\noindent{\LARGE\bfseries Appendix\par}

\bigskip
\noindent{\large\bfseries Table of Contents\par}
\nobreak\vskip2pt\hrule
\companioncontents
\vskip9pt\hrule

\clearpage
\renewcommand{\theHsection}{appendix.\Alph{section}}
\renewcommand{\theHsubsection}{\theHsection.\arabic{subsection}}

\begin{APPENDICES}
\companionstyle

\numberwithin{equation}{section}
\renewcommand{\theequation}{\Alph{section}-\arabic{equation}}
\renewcommand{\theHequation}{appendix.\Alph{section}.\arabic{equation}}
\numberwithin{proposition}{section}
\renewcommand{\theproposition}{\Alph{section}-\arabic{proposition}}
\renewcommand{\theHproposition}{appendix.\theproposition}
\numberwithin{example}{section}
\renewcommand{\theexample}{\Alph{section}-\arabic{example}}
\renewcommand{\theHexample}{appendix.\theexample}
\crefname{appendix}{Appendix}{Appendices}
\crefalias{section}{appendix}
\crefalias{subsection}{appendix}

Unless stated otherwise, we assume $1\le k<n$, $0\le a<1$, and $\lambda>0$, and we normalize $b=1$ as in \Cref{sec:model}. We recall the notation of \Cref{sec:proof}. Each buyer is high with probability $q$, independently of the others. Then $Y\sim\Bin(n,q)$ is the number of high buyers, and $Z\sim\Bin(n-1,q)$ is the number of high rivals of a given buyer. We use the functions
\begin{gather*}
A(q)=\E\min\{Y,k\},\qquad C(q)=k\Prob(Y>k),\qquad D(q)=\Prob(Z<k),\\
L(q)=\int_q^1D(z)\dd z=\frac{k-A(q)}n,\qquad J(q)=(1-q)D(q)-L(q),\\
I(q)=\int_q^1\frac{D(z)}z\dd z,\qquad W(q)=A(q)+nqI(q),
\end{gather*}
and the derivative $A'=nD$. We also write $P_j(q)=\Prob(Z=j)$, so that $D=\sum_{j<k}P_j$.

\section{Proofs for Section \ref{sec:main}}
\label{app:main}

\subsection{Proofs for Section \ref{sec:arithmetic}}
\label{app:count}

This subsection collects counting identities that we use in all proofs, computes the revenue of both formats at each bid profile, and derives \eqref{eq:avgtradeoff}. The identities hold for $q\in(0,1)$, and values at the endpoints are understood by continuity.

\paragraph{Sales and competition.}
The ratio $h=C'/A'$, used in \Cref{sec:fixed}, is the gain from competition per additional sale. We show that
\begin{equation}
A-C=nqD,\qquad C'=nkP_k=-nqD',\qquad h=\frac{kP_k}{D}=-\frac{qD'}{D}.
\label{eq:count}
\end{equation}
Since $\min\{Y,k\}-k\one\{Y>k\}=Y\one\{Y\le k\}$, the difference $A-C$ is the expected number of high buyers with fewer than $k$ high rivals, which is $nqD$. For the first expression for $C'$, raise the probability of being high for one buyer at a time. For each of the $n$ buyers, $\Prob(Y>k)$ increases at rate $P_k$, the probability that exactly $k$ of her rivals are high. The second expression follows by differentiating $A-C=nqD$ and using $A'=nD$. Dividing by $A'$ gives both expressions for $h$.

The function $h$ increases strictly from zero to infinity. Indeed, $D/P_k=\sum_{j<k}P_j/P_k$ is a sum of positive multiples of the powers $(q/(1-q))^{j-k}$. The exponents are negative, so this ratio decreases strictly from infinity to zero.

\paragraph{The lottery.}
Suppose that a buyer faces $j<k$ high rivals and bids low in a pooling auction. Then $k-j$ units are left for $n-j$ low bidders, and she wins with probability $(k-j)/(n-j)$. If $j\ge k$, she loses. The expected number of units left for low bidders is $k-A(q)=nL(q)$. By symmetry, $L(q)$ is thus the probability that a given buyer bids low and wins, so that
\begin{equation}
\begin{gathered}
L(q)=(1-q)\sum_{j<k}P_j(q)\frac{k-j}{n-j},\\
\gamma(q)=\frac{J(q)}{(1-q)D(q)}=1-\frac{L(q)}{(1-q)D(q)}=\E\!\left[\frac{n-k}{n-Z}\,\middle|\,Z<k\right],
\end{gathered}
\label{eq:conditional}
\end{equation}
where the first equality in the second line defines $\gamma$ and the last uses $1-(k-j)/(n-j)=(n-k)/(n-j)$. Thus $\gamma(q)$ is the probability that a low bid loses, given that fewer than $k$ rivals are high. In particular, $(n-k)/n\le\gamma<1$.

The function $\gamma$ is nondecreasing, and hence $\gamma(q)/(1-q)$ is strictly increasing. To see this, note that the conditional distribution of $Z$ given $Z<k$ has weights proportional to $\binom{n-1}j(q/(1-q))^j$. The derivative of $\gamma$ with respect to $\log(q/(1-q))$ is therefore the conditional covariance of $Z$ and $(n-k)/(n-Z)$, which is nonnegative because both are increasing in $Z$.

\paragraph{Revenue at each bid profile.}
Fix a threshold $s$ and a bid profile with $j$ high bids. In $\Pool(s)$, let $b_j$ be the expected number of high winners who would not have won with a low bid, where the expectation is over the priority order. These winners pay at least $s$, and all other winners pay $a$. We claim that the revenues, averaged over the priority order, are
\begin{equation}
\begin{aligned}
\Vick(s):\quad&s\min\{j,k\}+k\pos{v^{(k+1)}-s},\\
\Pool(s):\quad&ka+(s-a)\,b_j+k\pos{v^{(k+1)}-s},
\end{aligned}
\qquad
b_j=\begin{cases}\dfrac{j(n-k)}{n-j+1},&j\le k,\\ k,&j>k.\end{cases}
\label{eq:prices}
\end{equation}
If $j\le k$, then all high bidders win and $v^{(k+1)}<s$. In $\Vick(s)$, each of them pays $s$. In $\Pool(s)$, all $k$ units are sold, $b_j$ of them in expectation at the price $s$ and the others at the price $a$. To compute $b_j$, consider one of the $j$ high bidders. With a low bid, she would compete with the $n-j$ low bidders for $k-j+1$ units. She would therefore lose with probability $1-(k-j+1)/(n-j+1)=(n-k)/(n-j+1)$. If $j>k$, a low bid never wins, so $b_j=k$, and all $k$ winners pay $v^{(k+1)}\ge s$ in both formats.

\paragraph{Expected revenue.}
Now let each buyer bid high with probability $q<1$, independently of the others. Whether a low bid would win does not depend on the buyer's own bid. By \eqref{eq:conditional}, it would win with probability $L(q)/(1-q)$, so the expected number of high bidders who would have won with a low bid is $nqL(q)/(1-q)$. All of them win. Subtracting this number from the expected number $A(q)$ of high winners and using $nL=k-A$ gives the function $A_{\mathrm P}$ of \Cref{sec:layer},
\begin{equation}
\E[b_Y]=\frac{A(q)-kq}{1-q}=A_{\mathrm P}(q),\qquad
A_{\mathrm P}'(q)=\frac{nJ(q)}{(1-q)^2}=\frac{\gamma(q)}{1-q}A'(q).
\label{eq:AP}
\end{equation}
The derivative follows from $A'=nD$ and the definitions of $J$ and $\gamma$. The last terms in \eqref{eq:prices} are the same in both formats. The expected revenue of $\Pool(s)$ therefore exceeds that of $\Vick(s)$ by
\[
ka+(s-a)A_{\mathrm P}(q)-sA(q)=\frac{(a-sq)\bigl(k-A(q)\bigr)}{1-q}.
\]
This is \eqref{eq:avgtradeoff}, because $k-A(q)$ is the expected number of unclaimed units.

\subsection{Proofs for Section \ref{sec:main-theorem}}
We first state the optimal auction in \Cref{thm:main} explicitly, including the case $k=n$. The functions in its formulas are easy to compute, because all are polynomials except $I$, which also contains the term $-\log q$. For $k<n$, the cutoffs solve \eqref{eq:cuts}. If $k=n$, then $D=1$ and $J=0$, so the first equation gives $\alo=e^{-1/\lambda}$, the second has no solution, and we set~$\ahi=1$.

\begin{proposition}[Explicit form of the optimal auction]
\label{prop:full}
Let $1\le k\le n$, $0\le a<1$, and ${\lambda>0}$, and define the atom $\mu$, the lowest value $u$, and the shift $c$ of Nature's distribution $\Fstar$ by
\par\nopagebreak\vspace{8pt}\keepwithtable
\begin{center}
\renewcommand{\arraystretch}{1.15}
\setlength{\tabcolsep}{11pt}
\begin{tabular}{@{}lcccl@{}}
\toprule
Support information & $\mu$ & $u$ & $c$ & Formats used\\
\midrule
Low, $a\le\alo$ & $\alo$ & $\alo$ & $0$ & Vickrey\\
Moderate, $\alo<a<\ahi$ & $a$ & $a$ & $0$ & Vickrey for low $s$, pooling for high $s$\\
High, $a\ge\ahi$ & $\ahi$ & $a$ & $(a-\ahi)/(1-\ahi)$ & Pooling\\
\bottomrule
\end{tabular}\\[8pt]
\end{center}
The distribution $\Fstar$ in \eqref{eq:law} with these parameters and the following auction form a saddle point of $\Loss_\lambda$ over $\calF$ and $\calM$. The seller draws a threshold $s\in[u,1]$ with CDF
\begin{equation}
G(t)=\max\!\left\{\frac{\lambda I(q)}{D(q)},\ \frac{\lambda[I(q)-L(q)]-\Delta(\mu)}{J(q)}\right\},
\qquad q=\qstar(t),
\label{eq:G}
\end{equation}
for $u<t<1$, where $\Delta(\mu)=\lambda[I(\mu)-L(\mu)]-J(\mu)$. She runs $\Vick(s)$ if the first term is larger at $t=s$ and $\Pool(s)$ if the second is larger. If $k=n$, $G$ is the first term alone, and any remaining probability is on $\Pool(1)$. The minimax value is
\begin{equation}
V(\lambda,a)=(\lambda-1)\bigl(ck+(1-c)A(\mu)\bigr)+\lambda(1-c)\,n\mu I(\mu).
\label{eq:V}
\end{equation}
\end{proposition}

At $\Fstar$, the seller earns $ck+(1-c)A(\mu)$, and the benchmark is larger by $(1-c)\,n\mu I(\mu)$. The value \eqref{eq:V} is the weighted benchmark minus the revenue. Under regret and for $a\le\ahi$, it reduces to $V=n\mu I(\mu)$. In \eqref{eq:G}, the first term leaves Nature indifferent at the margin where the seller uses the Vickrey format, and the second term does so where she pools (\Cref{sec:construct}). The constant $\Delta(\mu)$ ensures that the second term reaches one at the highest value. For $k<n$, the seller can draw the threshold by drawing $U$ uniformly on $(0,1)$ and setting $s=G^{-1}(U)$.

\proofhead{Proof of \Cref{thm:main,prop:full}.}\label{app:mainproof}
Let first $k<n$. We follow the steps in \Cref{sec:proof}. We maximize Nature's lower bound on the loss over the atom $\mu$, show that $G$ makes $\qstar(t)$ Nature's best choice at every price level, and verify that the auction attains the bound at $\Fstar$. We use \Cref{lem:revenue,lem:averages,lem:layer}, which are proved in \Cref{app:lotteries}. The case $k=n$ is treated at the end.

\paragraph{Nature's distribution.}
Let $c=\pos{a-\mu}/(1-\mu)$. By \Cref{lem:revenue}, every mechanism has loss at least
\[
\Psi(\mu)=(\lambda-1)ck+(1-c)\bigl(\lambda W(\mu)-A(\mu)\bigr)
\]
at $F_{\mu,c}$. To find the atom that maximizes this bound, let
\[
\Theta(q)=D(q)-\lambda I(q),\qquad \Delta(q)=\lambda[I(q)-L(q)]-J(q).
\]
If $\mu>a$, then $c=0$. Since $W'=nI$ and $A'=nD$, we have $\Psi'(\mu)=-n\Theta(\mu)$.

If $\mu<a$, then $1-c=(1-a)/(1-\mu)$. Using $k-A=nL$, we find that the benchmark $ck+(1-c)W(\mu)$ and the revenue bound $ck+(1-c)A(\mu)$ have the derivatives $n(I(\mu)-L(\mu))$ and $nJ(\mu)$, each multiplied by $(1-a)/(1-\mu)^2$. Hence $\Psi'(\mu)=n(1-a)\Delta(\mu)/(1-\mu)^2$.

Since $\Theta=D(1-\lambda\HV)$ and $\Delta=J(\lambda\HP-1)$, \Cref{lem:averages} and \eqref{eq:cuts} imply that $\Theta(\mu)$ has the sign of $\mu-\alo$ and $\Delta(\mu)$ has the sign of $\ahi-\mu$. Below $a$, the bound $\Psi$ therefore increases up to $\ahi$ and decreases afterward. Above $a$, it increases up to $\alo$ and decreases afterward. As $\alo<\ahi$, its unique maximizer is the atom $\mu$ in the table in \Cref{prop:full}. From now on, $\mu$, $u$, and $c$ take the values in this table. The atom then satisfies
\begin{equation}
\Theta(\mu)\ge0\ \text{ with equality iff } a\le\alo,
\qquad
\Delta(\mu)\ge0\ \text{ with equality iff } a\ge\ahi.
\label{eq:slacks}
\end{equation}

\paragraph{The equations for the threshold distribution.}
Let $g_{\mathrm V}$ and $g_{\mathrm P}$ be the densities of the threshold in the two formats, and let $\ell_t$ be the loss at the price level $t$ in \Cref{lem:layer}. We show in \Cref{app:layer} that Nature's marginal gain at $t$, per additional expected sale, is
\begin{equation}
\frac{\ell_t'(q)}{A'(q)}=\lambda-tg_{\mathrm V}(t)-(t-a)g_{\mathrm P}(t)\frac{\gamma(q)}{1-q}-G(t)h(q).
\label{eq:slope}
\end{equation}
Here $h=-qD'/D$ as in \eqref{eq:count}, and $\gamma(q)=J(q)/((1-q)D(q))$ is the probability in \eqref{eq:conditional} that a high bidder pays the threshold rather than the floor, given that fewer than $k$ rivals are high.

We want this gain to be zero at $q=\qstar(t)$. Suppose that only one format is used near $t$, so that its density is $G'$. We use the Vickrey format only when $c=0$. We use pooling only when $u=a$, and then \eqref{eq:law} gives $t-a=(t-c)(1-q)$. The condition therefore becomes
\begin{equation}
\begin{aligned}
\Vick:\quad&(t-c)G'(t)+h(q)G(t)=\lambda,\\
\Pool:\quad&(t-c)\gamma(q)G'(t)+h(q)G(t)=\lambda,
\end{aligned}
\qquad q=\qstar(t).
\label{eq:branches}
\end{equation}
The two equations differ only in the factor $\gamma$, which reflects the discount that a lottery gives to high bidders.

To solve them, note that $(t-c)\,\mathrm dq/\mathrm dt=-q$ on $(u,1)$ for $q=\qstar(t)$. By the definition of $h$ and $J'=(1-q)D'$, the equations are equivalent to
\[
\frac{\mathrm d}{\mathrm dt}\bigl[D(q)G_{\mathrm V}(t)\bigr]=\frac{\lambda D(q)}{t-c},\qquad
\frac{\mathrm d}{\mathrm dt}\bigl[J(q)G_{\mathrm P}(t)\bigr]=\frac{\lambda(1-q)D(q)}{t-c}.
\]
We integrate the first from the lower endpoint, where we set $G_{\mathrm V}=0$, and the second from the upper endpoint, where we set $G_{\mathrm P}=1$. This gives the solutions in \eqref{eq:two}, which are the two terms in \eqref{eq:G}.

\paragraph{The larger solution.}
Let $\Gamma=J(\HP-\HV)$. By \eqref{eq:order}, $\Gamma(q)$ decreases strictly in $q$ to $\Gamma(1)=0$. The solutions in \eqref{eq:two} satisfy
\[
J(q)\bigl(G_{\mathrm P}(t)-G_{\mathrm V}(t)\bigr)=\lambda\Gamma(q)-\Delta(\mu),\qquad q=\qstar(t).
\]
As $t$ rises from $u$ to $1$, $q$ falls from one to $\mu$, so the right-hand side increases strictly from $-\Delta(\mu)$ to $\lambda\Gamma(\mu)-\Delta(\mu)=J(\mu)\Theta(\mu)/D(\mu)$. The signs in \eqref{eq:slacks} give the three regimes.
\begin{itemize}
\item If $a\le\alo$, then $G_{\mathrm V}>G_{\mathrm P}$ on $(u,1)$, and only the Vickrey format is used.
\item If $a\ge\ahi$, then $G_{\mathrm P}>G_{\mathrm V}$ on $(u,1)$, and only pooling is used.
\item If $\alo<a<\ahi$, the solutions cross once, at $\sstar$. Pooling is used above $\sstar$, Vickrey below.
\end{itemize}
In particular, $c=0$ whenever the Vickrey format is used and $u=a$ whenever pooling is used, as we assumed for \eqref{eq:branches}.

It remains to check that $G=\max\{G_{\mathrm V},G_{\mathrm P}\}$ is a CDF. It is continuous, with $G(u)=0$ and $G(1)=1$. Since $\Delta(\mu)\ge0$, both solutions are at most $\lambda\HP(q)$, so that $h(q)G(t)\le\lambda h(q)\HP(q)<\lambda$ by \eqref{eq:order}. Hence \eqref{eq:branches} gives $G'(t)>0$ except possibly at $\sstar$. Moreover, $G'(t)\le\lambda n/[(u-c)(n-k)]$ because $\gamma\ge(n-k)/n$. Thus $G$ is absolutely continuous, and \Cref{lem:layer} applies with $\beta=0$, where the density of the format used at $t$ is $G'(t)$ and the other density is zero.

\paragraph{The saddle point.}
We first show that $\Fstar$ is the unique worst case for $\Mstar$. At almost every $t\in(u,1)$, the slope \eqref{eq:slope} vanishes at $\qstar(t)$ by \eqref{eq:branches}. Since $G(t)>0$, \Cref{lem:layer} shows that $\qstar(t)$ is the unique maximizer of $\ell_t$. For $a<t<u$ all thresholds are above $t$, so $\ell_t=\lambda A$, and the unique maximizer is $q=1=\qstar(t)$. Hence $\Fstar$ maximizes $\Loss_\lambda(\Mstar,\cdot)$. If $F$ is another maximizer, its tail agrees with $\qstar$ almost everywhere, and by right continuity everywhere. Thus the worst case is unique.

We next show that $\Mstar$ attains the lower bound $\Psi(\mu)$ at $\Fstar$. All inequalities in the proof of \Cref{lem:revenue} hold with equality, because $\Mstar$ gives zero utility to a buyer at the floor, serves nobody below $u$, and serves $\min\{Y,k\}$ of the $Y$ buyers with value one. If $c>0$, it always pools and sells every unit, so the first term in \eqref{eq:bound} equals $ck$. Therefore $\Loss_\lambda(\Mstar,\Fstar)=\Psi(\mu)$, which equals $V(\lambda,a)$ in \eqref{eq:V} because $W(\mu)=A(\mu)+n\mu I(\mu)$. This proves \eqref{eq:saddle}, and $\Mstar$ is optimal.

If $M$ is any optimal mechanism, then $V(\lambda,a)\le\Loss_\lambda(M,\Fstar)\le\sup_F\Loss_\lambda(M,F)=V(\lambda,a)$, so $\Fstar$ is a worst case for $M$.

\paragraph{A unit for every buyer.}
Let $k=n$, so that $A(q)=nq$, $W(q)=nq(1-\log q)$, $c=0$, and $\mu=\max\{a,e^{-1/\lambda}\}$. The proof of \Cref{lem:revenue} does not use $k<n$. Hence every mechanism has loss at least $\lambda W(\mu)-A(\mu)=n\mu(\lambda-1-\lambda\log\mu)$ at $\Fstar$, which is \eqref{eq:V}. We show that the loss of the auction in \Cref{prop:full} never exceeds this bound.

Since $D=1$ and $I(q)=-\log q$, \eqref{eq:G} gives $G(t)=\lambda\log(t/\mu)$. The auction $\Vick(s)$ offers each buyer the price $s$, which has density $\lambda/s$ on $(\mu,1)$. The remaining probability is $1+\lambda\log\mu$. It is zero if $a\le e^{-1/\lambda}$. Otherwise $\mu=a$, and $\Pool(1)$ offers each buyer the price $a$.

A buyer with value $v\ge\mu$ thus pays $\mu(1+\lambda\log\mu)+\lambda(v-\mu)$ in expectation. Subtracting this from $\lambda v$, we find that the loss from her is $\mu(\lambda-1-\lambda\log\mu)$ for every $v\in[\mu,1]$. If $v<\mu$, then $\mu=e^{-1/\lambda}$, and she never buys. The loss from her is $\lambda v$, which is smaller than $\lambda\mu=\mu(\lambda-1-\lambda\log\mu)$. Summing over the $n$ buyers, the loss of the auction is at most \eqref{eq:V} for every $F$, with equality at $\Fstar$. This proves \eqref{eq:saddle}, and $\Fstar$ is a worst case for every optimal mechanism as before. \Halmos

\subsection{Proofs for Section \ref{sec:discussion}}
\proofhead{Proof of \Cref{prop:dependence}.}\label{app:dependence}
For a joint distribution $H$ of the $n$ values, define $\Loss_\lambda(M,H)$ as in \eqref{eq:game}, with expectations taken over $H$. Let $\Mstar$ be the auction in \Cref{thm:main}. We show that
\[
\Loss_\lambda(\Mstar,H)\le V(\lambda,a)
\]
for every joint distribution $H$ of positively dependent values in $[a,1]$. This proves the proposition, because i.i.d.\ draws from $\Fstar$ are positively dependent and give every mechanism a loss of at least $V(\lambda,a)$ by \Cref{sec:bound}.

If values are i.i.d.\ conditional on a common state, the loss is the average over states of losses at i.i.d.\ distributions, each of which is at most $V(\lambda,a)$. It remains to consider exchangeable and affiliated values. We first write the loss at each price level as a function of the number of values above it. We then show that affiliation cannot raise the expected value of this function above its maximum for independent values.

\paragraph{Loss and the number of high values.}
Let $N_t$ be the number of values above $t$. As before, $g_{\mathrm V}$ and $g_{\mathrm P}$ are the densities of the threshold in the two formats, $G$ is its CDF, and $b_j$ is the expected number of winners who pay at least the threshold under pooling when $j$ bids are high, as in \eqref{eq:prices}. For a given profile, integrating \eqref{eq:prices} over the thresholds as in the proof of \Cref{lem:layer} shows that the loss of the auction is a constant plus $\int_a^1\varphi_t(N_t)\dd t$, where
\[
\varphi_t(j)=\bigl(\lambda-tg_{\mathrm V}(t)\bigr)\min\{j,k\}-(t-a)g_{\mathrm P}(t)b_j-kG(t)\one\{j>k\}.
\]
The constant is the first term in \eqref{eq:layers}. If values are independent and each exceeds $t$ with probability $q$, then $N_t\sim\Bin(n,q)$, and the expectation of $\varphi_t(N_t)$ is the function $\ell_t(q)$ in \Cref{lem:layer}. We show that for almost every $t$
\begin{equation}
\E_H[\varphi_t(N_t)]\le\max_{0\le q\le1}\ell_t(q).
\label{eq:dep-level}
\end{equation}
By the proof of \Cref{prop:full}, the maximum is attained at $\qstar(t)$ for almost every $t$. Integrating over $t$ then gives $\Loss_\lambda(\Mstar,H)\le\Loss_\lambda(\Mstar,\Fstar)=V(\lambda,a)$.

For $a<t<u$, the seller sets no thresholds at or below $t$, so $\varphi_t(j)=\lambda\min\{j,k\}\le\lambda k=\ell_t(1)$, and \eqref{eq:dep-level} is immediate. Now fix a level $t\in(u,1)$ at which $q=\qstar(t)\in(0,1)$ maximizes $\ell_t$.

\paragraph{The shape of the loss.}
Let $\psi(j)=\varphi_t(j)-\ell_t(q)$. We need to show that $\E_H[\psi(N_t)]\le0$. We first show that the integers $j$ with $\psi(j)>0$ are consecutive. For $j\le k$, $b_j=(n-k)\bigl((n+1)/(n+1-j)-1\bigr)$ is convex in $j$, so $\psi$ is concave on $\{0,\dots,k\}$ and positive on a set of consecutive integers there. For $j>k$, $\psi(j)$ is constant and at most $\psi(k)$, because $b_k\le k=b_j$. If this constant is positive, then so is $\psi(k)$, and the positive values are again consecutive.

\paragraph{Affiliation.}
Let $w_j$ be the probability that buyers $1,\dots,j$ have values above $t$ and all others do not. By exchangeability, $\Prob(N_t=j)=\binom njw_j$. We show that
\[
w_{j-1}w_{j+1}\ge w_j^2\qquad\text{for }1\le j\le n-1.
\]
Values are affiliated if any two increasing events are nonnegatively correlated conditional on any sublattice. Condition on the sublattice in which $v_i>t$ for $i<j$ and $v_i\le t$ for $i>j+1$, so that only the positions of $v_j$ and $v_{j+1}$ relative to $t$ are open. By exchangeability, this condition has probability $w_{j-1}+2w_j+w_{j+1}$. If the probability is zero, the inequality is trivial. Otherwise, the events $v_j>t$ and $v_{j+1}>t$ are nonnegatively correlated, which means that
\[
w_{j+1}(w_{j-1}+2w_j+w_{j+1})\ge(w_j+w_{j+1})^2.
\]
Expanding both sides gives the claim.

Let $\rho=q/(1-q)$ and $\widetilde w_j=w_j\rho^{-j}$. For independent values that exceed $t$ with probability $q$, the sequence $\widetilde w$ would be constant. In general, it satisfies the same inequality as $w$, so the inequality between arithmetic and geometric means gives $\widetilde w_{j-1}+\widetilde w_{j+1}\ge2\widetilde w_j$. Thus $\widetilde w$ is convex.

\paragraph{Conclusion.}
Let $\omega_j=\binom nj\rho^j\psi(j)$, so that $\E_H[\psi(N_t)]=\sum_j\omega_j\widetilde w_j$. For $Y\sim\Bin(n,q)$ we have $\E[\psi(Y)]=0$ by the definition of $\psi$. Since $q$ is an interior maximizer of $\ell_t$, the derivative of $\E[\varphi_t(Y)]$ in the success probability also vanishes at $q$, so that $\E[(Y-nq)\psi(Y)]=0$. In terms of $\omega$, these two equations are
\[
\sum_{j=0}^n\omega_j=0,\qquad\sum_{j=0}^nj\,\omega_j=0 .
\]
The sum $\sum_j\omega_j\xi(j)$ is therefore zero for every affine function $\xi$.

If $\psi$ is never positive, \eqref{eq:dep-level} is immediate. Otherwise let $\psi(j)>0$ exactly for $j_0\le j\le j_1$. Since $\widetilde w$ is convex, there is an affine function $\xi$ with $\xi(j)\ge\widetilde w_j$ for $j_0\le j\le j_1$ and $\xi(j)\le\widetilde w_j$ for all other $j$. If $j_0<j_1$, take the line through the points of $\widetilde w$ at $j_0$ and $j_1$, and if $j_0=j_1$, take a supporting line at $j_0$. Then $\omega_j$ and $\widetilde w_j-\xi(j)$ never have the same strict sign, and
\[
\E_H[\psi(N_t)]=\sum_{j=0}^n\omega_j\widetilde w_j=\sum_{j=0}^n\omega_j\left(\widetilde w_j-\xi(j)\right)\le0,
\]
which is \eqref{eq:dep-level}.

\paragraph{The ratio and common reserves.}
The argument has two further consequences. First, the optimal ratio does not change either. At the weight $\lambda=\alpha$ of \Cref{thm:ratio}, where $V(\lambda,a)=0$, the bound gives $\Rev(\Mstar,H)\ge\alpha\Bench(H)$ for every such $H$.

Second, the best common reserve in \Cref{thm:rand} remains the best one. It is a lottery of the form in \Cref{lem:layer} with $g_{\mathrm P}=0$. By the proof of \Cref{thm:rand}, at almost every level the maximizer of $\ell_t$ is interior or $\ell_t=\lambda A$, and \eqref{eq:dep-level} follows as before. The loss of this auction is therefore at most $\VR(\lambda,a)$ for all positively dependent values. Where $\VS=\VR$ in \Cref{thm:std}, it also remains optimal among standard mechanisms.

\paragraph{The example without positive dependence.}
Let $n=2$ and $k=1$, and suppose that a randomly chosen buyer has value $1$ and the other has value $a$. We show that the loss of $\Mstar$ then exceeds $V(\lambda,a)$. We have $N_t=1$ for all $a<t<1$, so it suffices to compare $\varphi_t(1)$ with the maximum of $\ell_t$ at each level. For $a<t<u$, both equal $\lambda$. For $u<t<1$, the maximizer $q>0$ of $\ell_t$ is unique, so $\ell_t(q)>\ell_t(0)=0$, and hence $\omega_0=\psi(0)<0$. The two equations for $\omega$ give $\omega_1=-2\omega_0>0$. Thus $\psi(1)>0$, that is, $\varphi_t(1)>\ell_t(q)$. \Halmos

\proofhead{Proof of \Cref{prop:demand}.}\label{app:demand}
The assumption $d\le k<nd$ is without loss of generality. No buyer can receive more than $k$ units, so $d>k$ is equivalent to $d=k$. If $k\ge nd$, the seller can serve every buyer fully, as in the case $k=n$ under unit demand.

Let $\kappa=k/d$, $k'=\lfloor\kappa\rfloor$, and $\theta=\kappa-k'\in[0,1)$. The seller can serve $k'$ buyers fully and meet a share $\theta$ of the demand of one more buyer. We have $1\le k'<n$.

\paragraph{The explicit form of the auction.}
We measure quantities in multiples of $d$ units, so that each buyer demands one and the seller has $\kappa$. Revenue, benchmark, and loss are then also divided by $d$. We show that \Cref{thm:main,prop:full} hold with $\kappa$ in place of $k$ and with
\[
D(q)=\Prob(Z<k')+\theta\,\Prob(Z=k'),\qquad Z\sim\Bin(n-1,q).
\]
Now $D(q)$ is the share of her demand that a buyer above the price can expect to have met after her rivals above the price are served. Accordingly, $A(q)=\E\min\{Y,\kappa\}$ for $Y\sim\Bin(n,q)$, and $I$, $L$, $J$, and $W$ are defined from $A$ and $D$ as in \Cref{sec:bound}.

If $\theta=0$, the claim is \Cref{thm:main,prop:full} with $k'$ units, so let $\theta>0$. A mechanism assigns each buyer an expected quantity $x_i\in[0,1]$ with $\sum_ix_i\le\kappa$, and the payment identity \eqref{eq:env} is unchanged. The proof first shows that revenue and benchmark are averages of their values with $k'$ and $k'+1$ units under unit demand. The proof of \Cref{prop:full} then carries over once we show that the functions $h$ and $\gamma/(1-q)$ remain strictly increasing.

\paragraph{Payments.}
In $\Vick(s)$, a winner pays $\max\{s,v^{(k'+2)}\}$ for each of her first $\theta d$ units and $\max\{s,v^{(k'+1)}\}$ for each further unit. These are the critical bids, because a high bidder receives the former if she is among the $k'+1$ highest bidders and the latter only if she is among the $k'$ highest. In $\Pool(s)$, a low bidder pays $a$ for each unit. A high bidder pays the same as in $\Vick(s)$, except that she pays $a$ instead of $s$ for each unit that she would also have won with a low bid. A higher bid never wins fewer units, so both formats are DSIC, and they are ex post IR.

\paragraph{An average of two auctions.}
In both formats, the high bidder with the $r$th highest bid receives $1$ if $r\le k'$, $\theta$ if $r=k'+1$, and nothing otherwise. If there are $j\le\kappa$ high bids, a low bidder expects $(\kappa-j)/(n-j)$ under pooling. For a fixed $k'$, both quantities are linear in $\theta\in[0,1]$ at every bid profile, and by \eqref{eq:env} so are the expected payments. At $\theta=0$ and $\theta=1$, the auction is the one with $k'$ and $k'+1$ units under unit demand. The expected revenue of each format is therefore the average of its revenues in these two cases, with weights $1-\theta$ and $\theta$. The benchmark, which is the sum of the $k'$ highest values and $\theta$ times the next one, is the same average.

Hence \eqref{eq:layers} holds with $\kappa$ in place of $k$ if $A$, $C$, and $A_{\mathrm P}$ are replaced by the corresponding averages, where $C=A_{\mathrm P}=0$ with $n$ units. The functions $D$, $L$, $I$, $J$, and $W$ are averages in the same sense, and all linear identities between these functions continue to hold. In particular, the slope of $\ell_t$ is given by \eqref{eq:slope} with $h=-qD'/D$ and $\gamma=J/((1-q)D)$.

\Cref{lem:revenue} also holds with $\kappa$ in place of $k$. If $Y$ buyers have value one, they receive at most $\min\{Y,\kappa\}$ in total, so the sales to them are at most $A(\mu)$ in expectation.

Apart from these facts, the proof of \Cref{prop:full} uses only that $h$ and $\gamma/(1-q)$ are strictly increasing, and \Cref{lem:averages} with its consequences \eqref{eq:ode} and \eqref{eq:order}. We now verify these properties. The monotonicity does not follow from the case of unit demand, because averaging the numerators and the denominators of two increasing ratios need not give an increasing ratio.

\paragraph{The function $h$.}
With $k$ units under unit demand, $-qD'=kP_k$ by \eqref{eq:count}, where $P_z=\Prob(Z=z)$. Averaging gives
\[
h=\frac{(1-\theta)k'P_{k'}+\theta(k'+1)P_{k'+1}}{\sum_{z<k'}P_z+\theta P_{k'}}.
\]
Divide the numerator and the denominator by $(1-q)^{n-1}$ and let $\rho=q/(1-q)$. Both become polynomials in $\rho$ with nonnegative coefficients. Every power of $\rho$ in the numerator is at least as large as every power in the denominator, and the denominator also contains smaller powers because $k'\ge1$. Thus $h$ is strictly increasing.

\paragraph{The function $\gamma/(1-q)$.}
Let $N=n-k'\ge1$. If $z$ rivals are high, a buyer expects $(\kappa-z)/(n-z)$ with a low bid if $z\le k'$ and nothing otherwise. As in \eqref{eq:conditional}, $L$ is $1-q$ times the expectation of this quantity. A high bid gives her $1$ if $z<k'$ and $\theta$ if $z=k'$, which is $D$ in expectation. Subtracting $L/(1-q)$ from $D$ and using $n-\kappa=N-\theta$ gives
\[
D\gamma=\frac J{1-q}=\sum_{z<k'}\frac{N-\theta}{n-z}P_z+\frac{\theta(N-1)}NP_{k'}.
\]
We divide by $(1-q)D$, write $1/(1-q)=1+\rho$, and collect powers of $\rho$. Then
\[
\frac\gamma{1-q}=\frac{\sum_{z\le k'+1}c_z\rho^z}{\sum_{z\le k'}d_z\rho^z},\qquad
d_z=\binom{n-1}z\ \ (z<k'),\qquad d_{k'}=\theta\binom{n-1}{k'},
\]
where $c_{k'+1}=\frac{\theta(N-1)}n\binom n{k'}\ge0$ and
\[
\frac{c_z}{d_z}=\frac{(N-\theta)(n+1)}{(n+1-z)(n-z)}\ \ (z<k'),\qquad
\frac{c_{k'}}{d_{k'}}=\frac{N-1}N+\frac{(N-\theta)k'}{\theta N(N+1)}.
\]
We show that $c_z/d_z$ is strictly increasing in $z\le k'$. This is clear for $z<k'$. It remains to compare $z=k'-1$ with $z=k'$, that is, to show that
\[
\frac{N-\theta}{N+2}+\frac{(N-\theta)k'}{(N+1)(N+2)}<\frac{N-1}N+\frac{(N-\theta)k'}{\theta N(N+1)}.
\]
For $N\ge2$ this holds term by term, because $(N-1)(N+2)\ge N^2>N(N-\theta)$ and $\theta N<N+2$. For $N=1$ it reduces to $2<k'(3-\theta)/\theta$, which holds because $k'\ge1$ and $\theta<1$.

Now consider the weights proportional to $d_z\rho^z$ on $z\le k'$. The derivative of $\sum_{z\le k'}c_z\rho^z/\sum_{z\le k'}d_z\rho^z$ with respect to $\log\rho$ is the covariance of $z$ and $c_z/d_z$ under these weights, which is positive because both are strictly increasing in $z$. The remaining term with $c_{k'+1}$ is nondecreasing, because its power of $\rho$ exceeds all powers in the denominator. Hence $\gamma/(1-q)$ is strictly increasing.

\paragraph{The functions $\HV$ and $\HP$.}
Since $-D'=hD/q$, $J'=(1-q)D'$, and $J(1)=0$, the monotonicity of $h$ gives, for $0<q<1$,
\[
D(q)=D(1)+\int_q^1\frac{h(z)D(z)}z\dd z>h(q)I(q),\qquad
J(q)=\int_q^1(1-z)\frac{h(z)D(z)}z\dd z>h(q)\bigl(I(q)-L(q)\bigr).
\]
Thus $h\HV<1$ and $h\HP<1$, and \eqref{eq:ode} and \eqref{eq:order} follow as in the proof of \Cref{lem:averages}. Both functions tend to infinity at zero, because $D(0)=1$ and $J(0)=1-\kappa/n>0$. Their limits at one depend on $N$.

If $N\ge2$, the numerator of $h$ contains a higher power of $\rho$ than the denominator, so $h$ diverges at one, and both $\HV$ and $\HP$ tend to zero. \Cref{lem:averages} then holds as stated, and the cutoffs are the solutions of \eqref{eq:cuts} in $(0,1)$.

If $N=1$, then $D(1)=\theta>0$, so $\HV$ still tends to zero, but $h$ has a finite limit and
\[
\lim_{q\uparrow1}\HP(q)=\frac1{h(1)}=\frac\theta{(n-1)(1-\theta)}=\frac{k-(n-1)d}{(n-1)(nd-k)}.
\]
The equation $\lambda\HP(\ahi)=1$ thus has a unique solution in $(0,1)$ unless $N=1$ and
\[
\lambda\bigl(k-(n-1)d\bigr)\ge(n-1)(nd-k).
\]
If this condition holds, we set $\ahi=1$. In that case $\Delta(\mu)=J(\mu)(\lambda\HP(\mu)-1)>0$ for all $\mu<1$, so that support information is moderate for all $a>\alo$.

\paragraph{The remaining steps.}
The rest of the proof of \Cref{prop:full} is unchanged, except for two points. First, if $N=1$ and $\ahi<1$, then for $a\ge\ahi$ the CDF $G$ starts at $\lambda/h(1)\in(0,1)$ rather than at zero. The seller thus uses the threshold $a$ with positive probability. At this threshold, both formats are the auction without a reserve, and \Cref{lem:layer} applies with $\beta=\lambda/h(1)$. Second, that proof uses a bound on $\gamma$ to show that $G$ is absolutely continuous on $(u,1)$. Here this holds because $G$ is increasing, continuous, and piecewise continuously differentiable there.

\paragraph{The cutoffs.}
It remains to show that the cutoffs lie strictly between those for $k'$ and $k'+1$ units under unit demand. They are the points at which the functions
\[
\lambda I-D=D(\lambda\HV-1)\qquad\text{and}\qquad\lambda(I-L)-J=J(\lambda\HP-1)
\]
change sign from positive to negative. Both are averages of their versions for $k'$ and $k'+1$ units.

Let $k'+1<n$. Each version is positive below its cutoff and negative above it, and by \Cref{prop:cs} the cutoffs for $k'+1$ units are strictly larger than those for $k'$ units. Hence each average is positive up to the smaller cutoff and negative from the larger one on. It therefore changes sign strictly between them.

Let $k'+1=n$. For $n$ units, the two functions are $-\lambda\log q-1$ and $\lambda(q-1-\log q)$. The first changes sign at $e^{-1/\lambda}$, the cutoff $\alo$ for $n$ units, which exceeds the cutoff for $n-1$ units by the argument in the proof of \Cref{prop:cs}. The claim for $\alo$ follows as before. The second is positive on $(0,1)$. Its average with the version for $n-1$ units is then positive up to the cutoff $\ahi$ for $n-1$ units, so the new $\ahi$ is strictly larger than this cutoff. It is smaller than one, the value of $\ahi$ for $n$ units, except in the case above in which $\ahi=1$. \Halmos
\subsection{Proofs for Section \ref{sec:supply}}
\proofhead{Proof of \Cref{prop:cs}.}\label{app:cs}
Let $k<n$. We compare $(n,k)$ with a second pair, in which either one unit is added or one buyer is removed. Set $m=k+1$ in the first case and $m=n$ in the second. A hat denotes the second pair, in which the number of units $\widehat k$ may equal the number of buyers. We first relate the two pairs. We then compare their regrets per unit for part (i), and the functions $\HV$ and $\HP$ that determine the cutoffs for part (ii).

\paragraph{One more unit or one fewer buyer.}
Define the normalized quantities
\[
p=\frac Ak,\qquad x=\frac{nqD}k,\qquad y=\frac{nqI}k.
\]
At every $q\in(0,1)$, they satisfy
\begin{equation}
\widehat p=p-\frac xm,\qquad \widehat x=\frac{(m-1)x+hx}m,\qquad \widehat y=\frac{(m-1)y+x}m,
\label{eq:step}
\end{equation}
where $h=kP_k/D$. Only the last identity is needed here. The other two are used in the proof of \Cref{prop:ratio-cs}. To derive \eqref{eq:step}, recall from \eqref{eq:count} that $A-C=nqD$ and $kP_k(z)=-zD'(z)$, and note that $D(1)=0$ because $k<n$.

Suppose first that a unit is added. Then $A$ increases by $\Prob(Y>k)=C/k=p-x$, and $D$ increases by $P_k=hD/k$. Since $P_k(z)/z=-D'(z)/k$, integrating from $q$ to $1$ shows that $I$ increases by $D/k$. Dividing by $k+1$ instead of $k$ gives \eqref{eq:step} with $m=k+1$.

Suppose next that a buyer is removed. She adds a sale if she is high and fewer than $k$ others are, so $A$ falls by $qD$. Each remaining buyer has one fewer rival. This raises the probability $D$ that fewer than $k$ rivals are high by the probability that the removed rival is high and exactly $k-1$ of the other $n-2$ are,
\[
q\Prob(\Bin(n-2,q)=k-1)=\frac{kP_k}{n-1}=\frac{hD}{n-1}.
\]
As before, it follows that $I$ increases by $D/(n-1)$. Replacing the factor $n$ in $x$ and $y$ by $n-1$ gives \eqref{eq:step} with $m=n$.

\paragraph{The minimax regret.}
For all $k\le n$, the minimax value $V(\lambda,a)$ is the maximum over $(0,1]$ of the function $\Psi$ in \Cref{sec:bound}. Indeed, every $\Psi(\mu)$ is a lower bound on the value by \Cref{lem:revenue}, whose proof also covers $k=n$, and the atom in \Cref{prop:full} attains the value. Now let $\lambda=1$, so that $V$ is the minimax regret. For $\mu<1$, let
\[
w(\mu)=1-c=\min\left(\frac{1-a}{1-\mu},\,1\right).
\]
This function is nondecreasing in $\mu$ and is the same for both pairs. Since $W=A+n\mu I$, we have $\Psi=w\,n\mu I=k\,w\,y$ on $(0,1)$, and $\Psi(1)=0$. The regret per unit $V/k$ is therefore the maximum of $wy$, and likewise $\widehat V/\widehat k$ is the maximum of $w\widehat y$. Both maxima are positive and attained in $(0,1)$.

To compare them, we express $y$ through $\widehat y$. By $I'=-D/q$ and \eqref{eq:step},
\[
\mu y'(\mu)=y(\mu)-x(\mu)=m\bigl(y(\mu)-\widehat y(\mu)\bigr),
\]
so $\mu^{-m}y(\mu)$ has derivative $-m\mu^{-m-1}\widehat y(\mu)$. We integrate from $\mu$ to $1$ and use $y(1)=0$. Since $w(\mu)\le w(\nu)$ for $\nu\ge\mu$,
\[
w(\mu)y(\mu)=w(\mu)\,m\mu^m\int_\mu^1\nu^{-m-1}\widehat y(\nu)\dd\nu\ \le\ m\mu^m\int_\mu^1\nu^{-m-1}w(\nu)\widehat y(\nu)\dd\nu\ \le\ (1-\mu^m)\,\frac{\widehat V}{\widehat k}.
\]
At a maximizer $\mu\in(0,1)$ of $wy$, the left side is $V/k$. Since $1-\mu^m<1$ and $\widehat V>0$, it follows that $V/k<\widehat V/\widehat k$. If a unit is added, this shows that the regret per unit, and thus the regret itself, increases strictly with $k$. If a buyer is removed, then $\widehat k=k$, and the regret decreases strictly with $n$.

\paragraph{The cutoffs.}
Now let $\lambda>0$ be arbitrary, and consider only pairs with fewer units than buyers. By the definitions of $I$, $L$, and $J$,
\[
\HV(q)=\int_q^1\frac{D(z)}{D(q)}\,\frac{\dd z}z,\qquad
\HP(q)=\frac{\displaystyle\int_q^1\frac{D(z)}{D(q)}\,\frac{1-z}z\dd z}{\displaystyle1-q-\int_q^1\frac{D(z)}{D(q)}\dd z}.
\]
The last denominator equals $J(q)/D(q)>0$. Both functions therefore increase strictly if the ratio $D(z)/D(q)$ increases strictly for all $z\in(q,1)$.

If one unit is added, $D$ becomes $D+P_k=D(1+h/k)$. Since $h$ is strictly increasing, the ratio increases strictly. If one buyer is added, $D$ becomes $D-qP_{k-1}$, the probability that fewer than $k$ of $n$ rivals are high. Here $D/P_{k-1}=\sum_{j<k}P_j/P_{k-1}$ is a sum of positive multiples of nonpositive powers of $q/(1-q)$, so $P_{k-1}/D$ is nondecreasing. Hence $qP_{k-1}/D$ is strictly increasing, and the ratio decreases strictly.

Thus $\HV$ and $\HP$ increase strictly with $k$ and decrease strictly with $n$ at every $q\in(0,1)$. By \eqref{eq:cuts}, the cutoffs $\alo$ and $\ahi$ solve $\HV=1/\lambda$ and $\HP=1/\lambda$. Since both functions are strictly decreasing in $q$ by \Cref{lem:averages}, the cutoffs also increase strictly with $k$ and decrease strictly with $n$. An increase in $\lambda$ lowers $1/\lambda$ and therefore raises both cutoffs. \Halmos

\section{Proofs for Section \ref{sec:proof}}
\label{app:lotteries}

\subsection{Proofs for Section \ref{sec:bound}}
\proofhead{Proof of \Cref{lem:revenue}.}\label{app:revenue}
We express payments through the allocation, take expectations at $F_{\mu,c}$ to bound the revenue, and then compute the benchmark.

\paragraph{Payment identity.}
Fix a buyer $i$ and rival reports $\vmi$, and write $\xi(t)=x_i(t,\vmi)$ and $U(t)=t\xi(t)-p_i(t,\vmi)$ for her winning probability and utility when she has value $t$ and reports it. For $z<t$, the incentive constraints between the values $z$ and $t$ give
\[
(t-z)\xi(z)\le U(t)-U(z)\le(t-z)\xi(t).
\]
Thus $\xi$ is nondecreasing and hence Riemann integrable, even if it jumps. Summing over a partition of $[a,t]$ and refining it gives $U(t)-U(a)=\int_a^t\xi(z)\dd z$, which is the identity of \citet{myerson},
\begin{equation}
p_i(t,\vmi)=t\xi(t)-\int_a^t\xi(z)\dd z-U(a),\qquad U(a)\ge0.
\label{eq:env}
\end{equation}
The inequality is IR at the floor. Setting $U(a)=0$ preserves DSIC and IR and weakly increases revenue, and the resulting payments lie in $[0,1]$. In lower bounds on the loss we may therefore assume $U(a)=0$.

\paragraph{Revenue.}
Keep $\vmi$ fixed and draw $v_i$ from $F_{\mu,c}$. We claim that
\begin{equation}
\E[p_i(v_i,\vmi)]=c\,\E[\xi(v_i)]+(1-c)\mu\,\xi(1)-\int_a^u\xi(t)\dd t-U(a).
\label{eq:identity}
\end{equation}
The value $v_i$ equals one with probability $\mu$, and on $(u,1)$ it has a density $f$ with $(t-c)f(t)=\Prob(v_i>t)$. Hence, exchanging the order of integration in the second line,
\begin{align*}
\E[(v_i-c)\xi(v_i)]&=(1-c)\mu\,\xi(1)+\int_u^1\Prob(v_i>t)\,\xi(t)\dd t,\\
\E\!\left[\int_a^{v_i}\xi(t)\dd t\right]&=\int_a^u\xi(t)\dd t+\int_u^1\Prob(v_i>t)\,\xi(t)\dd t.
\end{align*}
Subtracting the second line from the first and using \eqref{eq:env} gives \eqref{eq:identity}. If $\mu=1$, then $u=1$ and the integrals over $(u,1)$ vanish.

The last two terms in \eqref{eq:identity} are nonpositive, so we drop them. We take expectations over the rivals and sum over $i$. The first term becomes $c$ times the expected number of sales, and the terms $\mu\xi(1)$ add up to the expected number of sales to buyers with value one. There are $\Bin(n,\mu)$ such buyers, and at most $k$ of them are served, so this number is at most $A(\mu)$. This proves \eqref{eq:bound}.

\paragraph{The benchmark.}
Let $T$ have distribution $F_{\mu,0}$, whose tail is $\min\{1,\mu/t\}$ on $[0,1)$. We apply \eqref{eq:fb} with floor zero, substitute $q=\mu/t$, and integrate by parts with $A'=nD$ and $A(1)=k$. The expected sum of the $k$ highest of $n$ draws of $T$ is
\[
k\mu+\int_\mu^1A(\mu/t)\dd t=k\mu+\mu\int_\mu^1\frac{A(q)}{q^2}\dd q=A(\mu)+n\mu I(\mu)=W(\mu).
\]
Since $c+(1-c)T$ has distribution $F_{\mu,c}$, the benchmark there is $ck+(1-c)W(\mu)$. \Halmos

\proofhead{Proof of \Cref{lem:averages}.}\label{app:averages}
We write $\HV$ and $\HP$ as averages of the decreasing function $1/h$, which gives their limits and monotonicity, and then compare them.

Let $Q$ be the $k$th smallest of $n-1$ independent uniform draws on $(0,1)$. It exceeds $q$ when fewer than $k$ draws are at most $q$, so its survival function is $D$ and its density is $-D'$. By \eqref{eq:count}, $-D'/h=D/q$, and therefore
\[
I(q)=\int_q^1\frac{-D'(z)}{h(z)}\dd z,\qquad
I(q)-L(q)=\int_q^1(1-z)\,\frac{-D'(z)}{h(z)}\dd z.
\]
Moreover, $J'=(1-q)D'$ and $J(1)=0$, so that $J(q)=D(q)\,\E[1-Q\mid Q>q]>0$ for $q<1$. Dividing the integrals by $D$ and $J$ gives
\begin{equation}
\HV(q)=\E\!\left[\frac1{h(Q)}\,\middle|\,Q>q\right],\qquad
\HP(q)=\frac{\E[(1-Q)/h(Q)\mid Q>q]}{\E[1-Q\mid Q>q]}.
\label{eq:average}
\end{equation}
Since $h$ increases strictly from zero to infinity (\Cref{app:count}), both averages are strictly smaller than $1/h(q)$ and tend to zero as $q\uparrow1$. As $q\downarrow0$, $I$ diverges, whereas $D(0)=1$, $L(0)=k/n$, and $J(0)=1-k/n>0$. Hence both functions tend to infinity. Differentiating $\HV=I/D$ and $\HP=(I-L)/J$ and using $qD'=-hD$ and $J=(1-q)\gamma D$ from \eqref{eq:count} and \eqref{eq:conditional} gives
\begin{equation}
q\HV'=h\HV-1<0,\qquad q\gamma\HP'=h\HP-1<0,
\label{eq:ode}
\end{equation}
so both functions decrease strictly.

It remains to show that $\HP>\HV$. Let $\Gamma=J(\HP-\HV)=I-L-J\HV$. Since $I'-L'=-(1-q)D/q$ and $J'=-(1-q)hD/q$, \eqref{eq:ode} gives
\[
\Gamma'=(1-q)D\,\frac{h\HV-1}q-J\HV'=\bigl((1-q)D-J\bigr)\HV'=L\HV'<0
\]
on $(0,1)$. Since $\Gamma$ tends to zero at one, $\Gamma>0$ and $\HP>\HV$. We record that
\begin{equation}
0<\HV(q)<\HP(q)<\frac1{h(q)},\qquad \Gamma\ \text{decreases strictly to zero on }(0,1).
\label{eq:order}
\end{equation}
This proves the lemma. \Halmos

\subsection{Proofs for Section \ref{sec:layer}}
\proofhead{Proof of \Cref{lem:layer}.}\label{app:layer}
We take expectations in \eqref{eq:prices} to obtain the revenue of each format, average over the lottery to obtain \eqref{eq:layers}, and then show that $\ell_t$ has a single peak.

\paragraph{Revenue of each format.}
Fix a threshold $s$ and let $q=\Prob_F(v_i\ge s)$. The number of high bidders is $Y\sim\Bin(n,q)$, so the expected number of units sold to them is $\E\min\{Y,k\}=A(q)$. By \eqref{eq:AP}, the expected number of winners who pay at least $s$ under pooling is $\E[b_Y]=A_{\mathrm P}(q)$. The last term in \eqref{eq:prices} is the same in both formats. Its expectation is
\[
\E\left[k\pos{v^{(k+1)}-s}\right]=\int_s^1k\Prob(v^{(k+1)}>t)\dd t=\int_s^1C(q_t)\dd t,
\]
because $v^{(k+1)}>t$ exactly when more than $k$ values exceed $t$. This proves \eqref{eq:vick} and \eqref{eq:pool}.

\paragraph{Loss of the lottery.}
We now average these revenues over the threshold and the format. The probability $\Prob_F(v_i\ge s)$ differs from $q_s=\Prob_F(v_i>s)$ only if $F$ has an atom at $s$. There are at most countably many atoms, so we may replace it by $q_s$ when we integrate against the densities. At the threshold $a$, which may have positive probability $\beta$, every bidder is high, and $\Vick(a)$ earns $aA(1)=ka$ plus the integral in \eqref{eq:vick}. After exchanging the order of integration, the integrals in \eqref{eq:vick} and \eqref{eq:pool} contribute $\int_a^1G(t)C(q_t)\dd t$ in total, because $C(q_t)$ enters exactly when the threshold is at most $t$. The expected revenue of $M$ is therefore
\[
ka\left(\beta+\int_a^1g_{\mathrm P}(t)\dd t\right)+\int_a^1\bigl[t\,g_{\mathrm V}(t)A(q_t)+(t-a)g_{\mathrm P}(t)A_{\mathrm P}(q_t)+G(t)C(q_t)\bigr]\dd t.
\]
Subtracting it from $\lambda$ times the benchmark \eqref{eq:fb} gives \eqref{eq:layers}.

\paragraph{The maximizer of $\ell_t$.}
By \eqref{eq:count} and \eqref{eq:AP}, $C'/A'=kP_k/D=h$ and $A_{\mathrm P}'/A'=\gamma/(1-q)$ on $(0,1)$. Dividing $\ell_t'$ by $A'$ thus gives \eqref{eq:slope}. Let $G(t)>0$. Both $h$ and $\gamma/(1-q)$ are strictly increasing in $q$ by \Cref{app:count}, and $h$ has the coefficient $-G(t)<0$ in \eqref{eq:slope}. The ratio $\ell_t'/A'$ is therefore strictly decreasing. It has the same sign as $\ell_t'$, because $A'=nD>0$ on $(0,1)$. Hence $\ell_t'$ changes sign at most once, from positive to negative, and $\ell_t$ has a unique maximizer on $[0,1]$. If $\ell_t'(q)=0$ at some $q\in(0,1)$, then $\ell_t$ increases before $q$ and decreases after it, so $q$ is the maximizer. \Halmos

\subsection{Proofs for Section \ref{sec:necessity}}
We first show that all optimal mechanisms serve each bid with the same probability at $\Fstar$, averaged over buyers. The other results follow from this. For a mechanism $M=(x,p)$, let
\[
X(t)=\frac1n\sum_{i=1}^n\E_{\vmi\sim\Fstar}\bigl[x_i(t,\vmi)\bigr]
\]
be the probability that a buyer with bid $t$ is served, averaged over her identity and over rival bids drawn from $\Fstar$. Let $\bar p(t)$ be her expected payment, averaged in the same way. As in \Cref{app:mainproof}, we write $\Theta(q)=D(q)-\lambda I(q)$ and $\Delta(q)=\lambda[I(q)-L(q)]-J(q)$.

\begin{lemma}[Service probabilities]
\label{lem:service}
Let $k<n$, and let $\mu$, $u$, and $c$ be as in \Cref{prop:full}. Every optimal mechanism in $\calM$ satisfies
\begin{equation}
X(t)=\begin{cases}
0,&a\le t<u,\\
\Theta(\mu)+\lambda I(\qstar(t)),&u\le t<1,\\
A(\mu)/(n\mu),&t=1,
\end{cases}
\label{eq:X}
\end{equation}
and $\bar p(t)=tX(t)-\int_a^tX(z)\dd z$ for every $t\in[a,1]$.
\end{lemma}

\proofhead{Proof of \Cref{lem:service}.}
An optimal mechanism $M$ loses at most $V=V(\lambda,a)$ at every distribution. We change $\Fstar$ slightly and bound the loss of $M$ from below to first order. Moving mass to the floor bounds $X(a)$, and moving mass between the value one and values in $(u,1)$ determines $X$ there.

\paragraph{Revenue near $\Fstar$.}
For fixed rival bids $\vmi$, define
\[
R_i(t,\vmi)=\bigl(t-c-(1-c)\one\{t=1\}\bigr)x_i(t,\vmi)-\int_a^tx_i(z,\vmi)\dd z.
\]
By \eqref{eq:env}, buyer $i$ pays at most $R_i+cx_i$, plus $(1-c)x_i$ if her value is one. By \eqref{eq:identity}, $\int R_i(t,\vmi)\dd\Fstar(t)=-\int_a^ux_i(t,\vmi)\dd t\le0$ for \emph{every} $\vmi$.

Let $\eta$ be a signed measure for which $F_\epsilon=\Fstar+\epsilon\eta$ is a probability distribution. Then
\begin{equation}
\Rev(M,F_\epsilon)\le ck+(1-c)A(F_\epsilon\{1\})+\epsilon\sum_{i=1}^n\E_{\vmi\sim\Fstar}\!\left[\int R_i(t,\vmi)\dd\eta(t)\right]+O(\epsilon^2).
\label{eq:perturb}
\end{equation}
The first two terms are valid because $c\ge0$, at most $k$ units are sold, and at most $A(F_\epsilon\{1\})$ of them in expectation go to buyers with value one. For the terms $R_i$, condition on the rivals, whose values are drawn from $F_\epsilon$. The integral of $R_i$ against $\Fstar$ is nonpositive and can be dropped, which leaves $\epsilon\int R_i\dd\eta$. Drawing the rivals from $\Fstar$ instead of $F_\epsilon$ changes the expectation of this term by $O(\epsilon^2)$. Since $\lvert R_i\rvert\le2$, the error is uniform in $M$.

\paragraph{Moving mass to the floor.}
Let $a>\alo$, so that $u=a$ and $a-c=(1-c)\mu$. Take $\eta=\delta_a-\Fstar$, where $\delta_t$ is the point mass at $t$, and let $\epsilon>0$. Since $u=a$, the integral of $R_i$ against $\Fstar$ is zero, and $R_i(a,\vmi)=(a-c)x_i(a,\vmi)$. The sum in \eqref{eq:perturb} is therefore $n(a-c)X(a)$.

The tail of $F_\epsilon$ is $(1-\epsilon)\qstar$. By \eqref{eq:fb}, the derivative of the benchmark at $\epsilon=0$ is $-n\int_a^1\qstar(t)D(\qstar(t))\dd t$, which equals $-n(a-c)I(\mu)$ after the substitution $q=\qstar(t)=(a-c)/(t-c)$. The derivative of $(1-c)A((1-\epsilon)\mu)$ is $-n(1-c)\mu D(\mu)=-n(a-c)D(\mu)$. Since $V=\lambda\Bench(\Fstar)-ck-(1-c)A(\mu)$, we obtain
\begin{equation}
\Loss_\lambda(M,F_\epsilon)\ \ge\ V+n\epsilon(a-c)\bigl(\Theta(\mu)-X(a)\bigr)-O(\epsilon^2),
\label{eq:atom}
\end{equation}
uniformly over $M\in\calM$. If $M$ is optimal, its loss is at most $V$, and hence $X(a)\ge\Theta(\mu)$.

\paragraph{Interior bids.}
Let $\eta=\nu-\delta_1$, where $\nu$ is any probability measure on $(u,1)$ with a bounded density with respect to $\Fstar$. Since $\Fstar$ has an atom at one, $F_\epsilon$ is a probability distribution for small $\epsilon$ of either sign. As before, \eqref{eq:perturb} bounds the loss from below by $V$ plus a term linear in $\epsilon$, up to $O(\epsilon^2)$. Since an optimal mechanism loses at most $V$ for both signs of $\epsilon$, the linear term is zero.

We compute this term. Moving one buyer's value from one to $t$ lowers the expected sum of the $k$ highest values by $\int_t^1D(\qstar(z))\dd z$, because she raises the number of these values above level $z$ only if fewer than $k$ rivals exceed $z$. The derivative of $(1-c)A(F_\epsilon\{1\})$ is $-n(1-c)D(\mu)$. Finally,
\[
R_i(t,\vmi)-R_i(1,\vmi)=(t-c)x_i(t,\vmi)+\int_t^1x_i(z,\vmi)\dd z.
\]
Summing over buyers and using that $\nu$ is arbitrary, we find
\[
(t-c)X(t)+\int_t^1X(z)\dd z=(1-c)D(\mu)-\lambda\int_t^1D(\qstar(z))\dd z
\]
for almost every $t\in(u,1)$. Hence $X$ agrees almost everywhere with a continuous function. Since every $x_i$ is nondecreasing in the buyer's own bid, so is $X$, and the equation holds for every $t\in(u,1)$.

Letting $t\uparrow1$ gives $X(1-)=D(\mu)$. Differentiating gives $(t-c)X'(t)=\lambda D(\qstar(t))$. Integrating from $t$ to one with the substitution $q=\qstar(z)$, for which $\dd z/(z-c)=-\dd q/q$, yields the second line of \eqref{eq:X} for $t\in(u,1)$.

\paragraph{Endpoints.}
Since $X$ is nondecreasing and $I(1)=0$, letting $t\downarrow u$ gives $X(u)\le\Theta(\mu)$. If $a>\alo$, then $u=a$, and we have shown the reverse inequality. If $a\le\alo$, then $\Theta(\mu)=0$ by \eqref{eq:slacks}, so $X(t)=0$ for all $t\le u$. At $t=1$, an optimal mechanism loses exactly $V$ at $\Fstar$, so \eqref{eq:bound} holds with equality and the expected number of sales to buyers with value one is $A(\mu)$. This number is also $n\mu X(1)$.

\paragraph{Payments.}
Averaging \eqref{eq:env} over buyers and over rival bids drawn from $\Fstar$ gives $\bar p(t)=tX(t)-\int_a^tX(z)\dd z-\bar U$, where $\bar U\ge0$ is the average utility of a buyer at the floor. By \eqref{eq:identity}, revenue at $\Fstar$ is at least $n\bar U$ below the bound \eqref{eq:bound}. An optimal mechanism attains the bound, so $\bar U=0$. \Halmos

\proofhead{Proof of \Cref{thm:necessary}.}\label{app:necessary}
We show that at $\Fstar$ every optimal mechanism has $X(a)=\Theta(\mu)$ and leaves $n\Delta(\mu)$ units unsold in expectation. The signs of $\Theta(\mu)$ and $\Delta(\mu)$ in \eqref{eq:slacks} then give (i) and (ii). For the first claim, if $a\ge\alo$, then $u=a$, and \Cref{lem:service} gives $X(a)=\Theta(\mu)$ because $I(1)=0$. If $a<\alo$, then $a<u$, and $X(a)=0=\Theta(\mu)$.

\paragraph{Unsold units.}
By \Cref{lem:service}, buyers with value one receive $A(\mu)$ units in expectation. Under $\Fstar$, $q=\qstar(t)$ transforms the distribution of the values below one into Lebesgue measure on $(\mu,1)$. Since $\int_\mu^1I(q)\dd q=L(\mu)-\mu I(\mu)$, integrating $nX$ against $\Fstar$ gives the expected number of units sold,
\[
A(\mu)+n(1-\mu)\Theta(\mu)+n\lambda\bigl(L(\mu)-\mu I(\mu)\bigr)=k-n\Delta(\mu),
\]
where the equality uses $A=k-nL$ and $J=(1-\mu)D-L$ at $\mu$.

\paragraph{Standard mechanisms.}
Let $a>\alo$. If $M$ is standard, then $X(a)=0$, because under $\Fstar$ all $n-1\ge k$ rivals bid strictly above $a$ almost surely. By \eqref{eq:atom}, the loss of every standard mechanism at $F_\epsilon=(1-\epsilon)\Fstar+\epsilon\delta_a$ exceeds $V$ by at least $n\epsilon(a-c)\Theta(\mu)-O(\epsilon^2)$. The remainder is uniform over mechanisms and $\Theta(\mu)>0$, so a small fixed $\epsilon>0$ gives $\VS>V$. \Halmos

\proofhead{Proof of \Cref{cor:sale}.}\label{app:sale}
We show that the distribution and the pooling auction in the last row of the table in \Cref{prop:full} form a saddle point for every $a$ when all units must be sold. The distribution $F_{\ahi,c}$ has the shift $c=(a-\ahi)/(1-\ahi)$, which is negative if $a<\ahi$, and its lowest value is $a$.

\paragraph{Optimality.}
If all units are always allocated, the first term in \eqref{eq:bound} equals $ck$ whatever the sign of $c$. The loss of every such mechanism at $F_{\ahi,c}$ is therefore at least \eqref{eq:V} with $\mu=\ahi$. Now let the seller run $\Pool(s)$ and draw $s$ from the pooling solution $G_{\mathrm P}(t)=\lambda\HP(\qstar(t))$ in \eqref{eq:two}, where $\qstar$ is the tail of $F_{\ahi,c}$. Since $\Delta(\ahi)=0$, it increases from zero at $a$ to one at the top. As in \Cref{app:mainproof}, the slope \eqref{eq:slope} vanishes at $\qstar(t)$, so $F_{\ahi,c}$ is the worst case for this auction. The auction serves as many buyers with value one as possible and gives a buyer at the floor zero utility, so its loss equals the bound.

\paragraph{The cost of the restriction.}
If $a\ge\ahi$, this is the auction in \Cref{thm:main}, and the restriction does not raise the minimax value. If $a<\ahi$, every mechanism that is optimal in $\calM$ leaves units unsold with positive probability at $\Fstar$ by \Cref{thm:necessary}. The auction above sells all units, so it is not optimal in $\calM$, and the minimax value is strictly higher under the restriction. \Halmos

\label{app:lotteryset}
\paragraph{All optimal lotteries over the two formats.}
Consider all lotteries over $\Vick(s)$ and $\Pool(s)$ with $s\in[a,1]$. Let $K_{\mathrm V}$ and $K_{\mathrm P}$ be the measures of the threshold in each format, with total mass one, and let $K(t)=K_{\mathrm V}([a,t])+K_{\mathrm P}([a,t])$ be the CDF of the threshold. The parameters $\mu$, $u$, and $c$ of $\Fstar$ are as in \Cref{prop:full}, and we write $q=\qstar(t)$ for $u<t<1$.

\begin{proposition}[Optimal lotteries]
\label{prop:lotteries}
A lottery over the two formats is optimal in $\calM$ if and only if $K_{\mathrm V}$ and $K_{\mathrm P}$ have densities $g_{\mathrm V}$ and $g_{\mathrm P}$ supported on $[u,1]$ that satisfy
\begin{equation}
(t-c)\bigl(g_{\mathrm V}(t)+\gamma(q)g_{\mathrm P}(t)\bigr)+h(q)K(t)=\lambda\qquad\text{for almost every }u<t<1.
\label{eq:control}
\end{equation}
If $a\le\alo$ or $a\ge\ahi$, the optimal lottery is unique. If $\alo<a<\ahi$, the smallest and largest possible values of $K(t)$ for $t\in(u,1)$ are
\begin{equation}
\max\!\left\{\lambda\HV(q),\,\lambda\HP(q)-\frac{\Delta(\mu)}{J(q)}\right\}
\quad\text{and}\quad
\min\!\left\{\lambda\HP(q),\,\lambda\HV(q)+\frac{\Theta(\mu)}{D(q)}\right\},
\label{eq:KK}
\end{equation}
respectively. Each bound is the CDF of an optimal lottery.
\end{proposition}

The lower bound is the auction of \Cref{thm:main}, which uses reserves at low thresholds and pooling at high ones. The upper bound corresponds to the opposite order.

\proofhead{Proof of \Cref{prop:lotteries}.}
We suppress the argument $q=\qstar(t)$ of $D$, $J$, $h$, $\gamma$, $\HV$, and $\HP$. Recall that $h=-qD'/D$ increases from zero to infinity and that $\gamma=J/((1-q)D)$ lies in $[(n-k)/n,1)$.

\paragraph{Necessity.}
Consider an optimal lottery and a bid $t\in(u,1)$ under $\Fstar$. If the bid meets the threshold, it wins with probability $D$. If the threshold is $s>t$, it wins only under pooling, with probability $D(q_s)(1-\gamma(q_s))$ by \eqref{eq:conditional}. Here $q_s$ is the probability that a rival bids at least $s$, so $q_s=\qstar(s)$ for $s<1$ and $q_1=\mu$. Hence
\[
X(t)=D\,K(t)+\int_{(t,1]}D(q_s)\bigl(1-\gamma(q_s)\bigr)\dd K_{\mathrm P}(s).
\]
As $t\uparrow1$, the right-hand side tends to $D(\mu)\bigl(1-K_{\mathrm V}\{1\}-\gamma(\mu)K_{\mathrm P}\{1\}\bigr)$, whereas $X(1-)=D(\mu)$ by \Cref{lem:service}. Since $\gamma(\mu)>0$, neither measure has an atom at one.

On $(u,1)$, we differentiate both sides as measures. By \eqref{eq:X}, $X'(t)=\lambda D/(t-c)$, and by \eqref{eq:count}, $\frac{\mathrm d}{\mathrm dt}D(\qstar(t))=hD/(t-c)$. Dividing by $D$, we obtain
\[
\dd K_{\mathrm V}+\gamma\dd K_{\mathrm P}=\frac{\lambda-hK(t)}{t-c}\dd t.
\]
Both measures are nonnegative and $\gamma$ is bounded away from zero, so both have densities on $(u,1)$, and these satisfy \eqref{eq:control}. The right-hand side must be nonnegative, so $K(t)\le\lambda/h$. Since $h\to\infty$ as $t\downarrow u$, it follows that $K(u)=0$. Thus no threshold is at or below $u$.

\paragraph{Sufficiency.}
Suppose that the densities satisfy \eqref{eq:control}. Using $J'(q)=(1-q)D'(q)$ and $J=(1-q)\gamma D$, we obtain, with derivatives in $t$,
\begin{equation}
\begin{aligned}
(DK)'&=\frac{\lambda D}{t-c}+D(1-\gamma)g_{\mathrm P},\\
(JK)'&=\frac{\lambda(1-q)D}{t-c}-(1-q)D(1-\gamma)g_{\mathrm V}.
\end{aligned}
\label{eq:prod}
\end{equation}
Since $K(u)=0$ and $K(1)=1$, integrating over $(u,1)$ gives
\[
\Theta(\mu)=\int_u^1D(1-\gamma)g_{\mathrm P}(t)\dd t,\qquad
\Delta(\mu)=\int_u^1(1-q)D(1-\gamma)g_{\mathrm V}(t)\dd t.
\]
Since $D(1-\gamma)>0$ on $(u,1)$, \eqref{eq:slacks} implies that $g_{\mathrm P}=0$ if $a\le\alo$ and $g_{\mathrm V}=0$ if $a\ge\ahi$. In these two cases \eqref{eq:prod} determines $K$, so the lottery is that of \Cref{prop:full}, which is optimal.

If $\alo<a<\ahi$, then $c=0$ and $u=a$, so $t-a=t(1-q)$, and \eqref{eq:control} states that the slope \eqref{eq:slope} vanishes at $\qstar(t)$. Moreover, $K(t)>0$ for every $t>a$, since otherwise the left-hand side of \eqref{eq:control} would be zero on $(a,t)$. By \Cref{lem:layer}, the loss is maximized at $\Fstar$. The revenue bound \eqref{eq:bound} holds there with equality as in \Cref{app:mainproof}, so the largest loss is $V$ and the lottery is optimal.

\paragraph{The two bounds.}
Let $\alo<a<\ahi$, so that $\mu=a$. The term with $g_{\mathrm P}$ in \eqref{eq:prod} is nonnegative, and that with $g_{\mathrm V}$ is nonpositive. Integrating the first equation from $u$ to $t$ and from $t$ to one gives $\lambda\HV\le K(t)\le\lambda\HV+\Theta(\mu)/D$. Integrating the second in the same way gives $\lambda\HP-\Delta(\mu)/J\le K(t)\le\lambda\HP$. Hence $K$ lies between the expressions in \eqref{eq:KK}. The lower bound is the CDF in \Cref{prop:full}.

It remains to show that the upper bound is also the CDF of an optimal lottery. The first expression in the minimum exceeds the second if and only if $\lambda N>\Theta(a)$, where $N=D(\HP-\HV)$. We have $N(1)=0$, and $\lambda N(a)>\Theta(a)>0$ because $\lambda\HP(a)>1$ for $a<\ahi$. By \eqref{eq:count} and \eqref{eq:ode},
\[
\frac{qN'(q)}{D}=\left(\frac1\gamma-1\right)(h\HP-1)<0.
\]
As $t$ rises from $a$ to one, $q=a/t$ falls from one to $a$, so $\lambda N(q)$ crosses $\Theta(a)$ exactly once. The upper bound therefore equals $\lambda\HP$ before this switch and $\lambda\HV+\Theta(a)/D$ after it. The first piece satisfies the pooling equation in \eqref{eq:branches} and the second the Vickrey equation. The seller pools before the switch and uses reserves after it. The upper bound equals zero at $a$ and one at the top, and it increases by \eqref{eq:branches} because it is at most $\lambda\HP<\lambda/h$. Thus it is the CDF of a lottery, which is optimal because it satisfies \eqref{eq:control}. \Halmos

\section{Proofs for Section \ref{sec:vickrey}}
\label{app:rand}

\subsection{Proofs for Section \ref{sec:fixed}}
We first state the optimal fixed reserve in closed form and then prove it together with \Cref{thm:fixed}. Recall that $B=\lambda A-C$ is maximized at $\pi_0$, where $h(\pi_0)=\lambda$.

\begin{proposition}[Closed form for the optimal fixed reserve]
\label{prop:fixed-full}
Let $k<n$. There is a unique $q_f\in(0,\pi_0)$ with $q_fD(q_f)=\lambda L(q_f)$. The reserve and the cutoff in \Cref{thm:fixed} are
\[
t_f=\frac{\lambda-h(q_f)}{1+\lambda-h(q_f)},\qquad
a_f=\frac{B(\pi_0)-V_f}{B(\pi_0)+k(1-\lambda)},\qquad\text{where}\quad V_f=\lambda k-A(q_f).
\]
The minimax value is $\VD(\lambda,a)=\min\{V_f,V_a(\lambda,a)\}$. For $a<t_f$, the worst-case loss of the reserve $t_f$ is $V_f$. It is approached by distributions that equal $1$ with probability $q_f$ and a value just below $t_f$ otherwise, but it is not attained.
\end{proposition}

\proofhead{Proof of \Cref{thm:fixed} and \Cref{prop:fixed-full}.}\label{app:fixed}
We find the worst-case loss of each reserve above the floor, minimize it over the reserve, and compare the minimum with the worst-case loss $V_a$ without a reserve.

\paragraph{The worst case of a fixed reserve.}
For $s,q\in[0,1]$, let
\[
\varphi(s,q)=\lambda ks+(1-s)B(q)-sA(q).
\]
Fix a reserve $s\in(a,1]$. We show that its worst-case loss is $\max_q\varphi(s,q)$ and that no $F$ attains it.

Let $z=\Prob_F(v_i\ge s)$. Since $A\le k$, the benchmark \eqref{eq:fb} is at most $ks+\int_s^1A(q_t)\dd t$. Subtracting the revenue \eqref{eq:vick} from $\lambda$ times this bound gives the first inequality in
\begin{equation}
\Loss_\lambda(\Vick(s),F)
\le\lambda ks-sA(z)+\int_s^1B(q_t)\dd t
\le\max_{0\le q\le1}\varphi(s,q).
\label{eq:fixed-worst}
\end{equation}
For the second inequality, first let $s<1$. Since $q_t\le z$ for $t\ge s$, the term $sA(z)$ is at least the average of $sA(q_t)$ over $t\in[s,1]$. The middle expression is therefore at most the average of $\varphi(s,q_t)$ over the same $t$, which is at most the maximum. For $s=1$ the middle expression is $\varphi(1,z)$.

Conversely, let the value be $1$ with probability $q$ and $s-\epsilon\ge a$ otherwise. As $\epsilon\downarrow0$, the benchmark tends to $ks+(1-s)A(q)$. The revenue is $sA(q)+(1-s)C(q)$, so the loss tends to $\varphi(s,q)$.

The maximizer of $\varphi(s,\cdot)$ is unique and smaller than one, because $\partial\varphi/\partial q$ has the sign of ${(1-s)(\lambda-h(q))-s}$ on $(0,1)$ and $h$ increases strictly from zero to infinity. It is zero if $s\ge\lambda/(1+\lambda)$, and otherwise it solves $h(q)=\lambda-s/(1-s)$.

If some $F$ attained the maximum, both inequalities in \eqref{eq:fixed-worst} would be equalities. If $z<1$, the first is strict, because all $n$ values are then below $s$ with positive probability. If $z=1$ and $s<1$, equality in the second requires $A(q_t)=A(z)=k$, and thus $q_t=1$, for almost every $t\in[s,1]$. For $z=1$ and any $s$, equality would thus mean that $q=1$ maximizes $\varphi(s,\cdot)$, which it does not.

\paragraph{The probability $q_f$.}
We show that $q_f$ is well defined and that $h(q_f)<\lambda$, so that $t_f\in(0,1)$. Let $\zeta(q)=qD(q)/L(q)$, so that $q_f$ solves $\zeta(q_f)=\lambda$. To compare $\zeta$ with $h$, let
\begin{equation}
w(q)=\frac{D(q)}{-D'(q)}=\frac{1-q}{n-k}\cdot\frac{D(q)}{P_{k-1}(q)}.
\label{eq:width}
\end{equation}
The ratio $D/P_{k-1}=\sum_{j<k}P_j/P_{k-1}$ is nonincreasing, because each term is a positive multiple of a nonpositive power of $q/(1-q)$. Hence $w$ is strictly decreasing. Let $Q$ be the quantile in \eqref{eq:average}, which has survival function $D$. Since $L(q)$ is the integral of $D=-wD'$ over $[q,1]$, we have
\[
\frac{L(q)}{D(q)}=\E[w(Q)\mid Q>q]<w(q)=\frac q{h(q)},
\]
where the last equality is \eqref{eq:count}. Hence $\zeta>h$ on $(0,1)$. Differentiating $\log\zeta$ gives $q\zeta'/\zeta=1+\zeta-h>0$, so $\zeta$ is strictly increasing. Since $\zeta(0)=0$ and $\zeta(\pi_0)>h(\pi_0)=\lambda$, there is a unique solution $q_f$, it lies in $(0,\pi_0)$, and $h(q_f)<\zeta(q_f)=\lambda$.

\paragraph{The best reserve above the floor.}
For fixed $q$, the function $\varphi(s,q)$ is affine in $s$ with slope
\[
\lambda k-B(q)-A(q)=n\bigl(\lambda L(q)-qD(q)\bigr),
\]
where we use $k-A=nL$ and $A-C=nqD$. The slope is zero at $q=q_f$. Hence $\varphi(s,q_f)$ is the same for every $s$, and setting $s=0$ and $s=1$ shows that it equals $B(q_f)=\lambda k-A(q_f)=V_f$. The worst-case loss of every reserve $s$ is therefore at least $V_f$, with equality if and only if $q_f$ maximizes $\varphi(s,\cdot)$, that is, $h(q_f)=\lambda-s/(1-s)$. The only solution is $s=t_f$.

\paragraph{Comparison with no reserve.}
By \eqref{eq:VA}, $V_a$ is affine in $a$. It is strictly decreasing, because $B(\pi_0)>B(1)=k(\lambda-1)$. At $a=0$ it equals $B(\pi_0)>B(q_f)=V_f$. At $a=t_f$ it is smaller than $V_f$, since the definition of $\varphi$ gives
\[
V_a(\lambda,t_f)=\varphi(t_f,\pi_0)-t_f\bigl(k-A(\pi_0)\bigr)<\varphi(t_f,\pi_0)\le V_f.
\]
Hence $V_a=V_f$ at a unique $a$, which is the $a_f$ in the proposition and lies in $(0,t_f)$. If $a<a_f$, then $V_f<V_a$, and $t_f$ is the unique best fixed reserve. If $a>a_f$, then $V_a<V_f$, and no reserve is best. At $a=a_f$ both are optimal. In all cases the minimax value is $\min\{V_f,V_a\}$. \Halmos

\subsection{Proofs for Section \ref{sec:random}}
\label{app:rand-pre}
We first solve the three conditions in \Cref{sec:random}. We then state the solution in closed form and prove it together with \Cref{thm:rand}.

\paragraph{Notation.}
Recall that under $\Fp$ a value exceeds $t$ with probability $\pi$ if $a\le t<r$ and with probability $\pi r/t$ if $r\le t<1$. We call a value high if it is at least $r$. Let $y=\pi r$, which is the probability of the highest value. Without a reserve, a buyer who faces $j<k$ high rivals wins with probability $g_j(\pi)$ in \eqref{eq:gj}. The average of this probability, given that fewer than $k$ rivals are high, is
\begin{equation}
g(\pi)=\sum_{j<k}\frac{P_j(\pi)}{D(\pi)}\,g_j(\pi)=\pi+\frac{L(\pi)}{D(\pi)},
\label{eq:gavg}
\end{equation}
where we set $g(1)=1$ by continuity.

\paragraph{Nature does not want to use the gap.}
At a price level $t$ in the gap $(a,r)$, the seller's reserve is below $t$ only if she uses no reserve, which has probability $\beta$. By \eqref{eq:slope}, Nature's marginal gain from making values above $t$ more likely is $\lambda-\beta h(q)$, where $h(q)$ is the gain from competition per additional sale. This gain is zero at $q=\pi$ if $\beta=\lambda/h(\pi)$.

\paragraph{The seller is indifferent.}
We show below that every reserve in $[r,1]$ earns $A(y)$, the revenue of the reserve one. Without a reserve, revenue differs from $A(y)$ only because buyers with fewer than $k$ high rivals pay $a\,g(\pi)$ on average instead of $y$. Hence
\begin{equation}
\Rev(\Vick(a),\Fp)=A(y)+nD(\pi)\bigl(a\,g(\pi)-y\bigr).
\label{eq:floor-price}
\end{equation}
For $\pi<1$, the seller is thus indifferent exactly when $y=a\,g(\pi)$.

\paragraph{Nature does not want to change the values above $r$.}
At a price level $t\in[r,1)$, Nature's best choice must be the probability $q=y/t$. The CDF $K$ of the reserve therefore solves the Vickrey equation in \eqref{eq:branches} with $c=0$, and it starts at $K(r)=\beta$. The solution is $K(t)=\lambda H(y/t;\pi)$, where
\begin{equation}
H(q;\pi)=\frac{I(q)-I(\pi)+D(\pi)/h(\pi)}{D(q)},\qquad 0<q\le\pi.
\label{eq:capavg}
\end{equation}
The CDF reaches one at the highest value if $\lambda H(y;\pi)=1$. If $\pi=1$, there is no gap, and $H(q;1)=\HV(q)$, because $D(1)/h(1)=0$ by continuity.

\paragraph{When no reserve is optimal.}
The worst case without a reserve in \Cref{sec:fixed} is $\Fp$ with $\pi=\pi_0$ and $r=1$, where $h(\pi_0)=\lambda$. There $y=\pi_0$, so by \eqref{eq:floor-price} using no reserve is at least as good as the reserve one if and only if $a\,g(\pi_0)\ge\pi_0$. This gives the cutoff $a_0=\pi_0/g(\pi_0)$.

\begin{proposition}[Closed form for the optimal random reserve]
\label{prop:rand-full}
Let $k<n$ and $a_0=\pi_0/g(\pi_0)$. Let $\pi$ and $r$ be given by the following table, and let $y=\pi r$ and $\beta=\lambda/h(\pi)$.
\par\vspace{8pt}
\begin{center}
\renewcommand{\arraystretch}{1.15}
\setlength{\tabcolsep}{11pt}
\begin{tabular}{@{}llll@{}}
\toprule
Support information & $\pi$ & $r$ & Optimal reserve\\
\midrule
$a\le\alo$ & $1$ & $\alo$ & Continuous on $[\alo,1]$\\
$\alo<a<a_0$ & solves $\lambda H(a\,g(\pi);\pi)=1$ & $a\,g(\pi)/\pi$ & None w.p.\ $\beta$, else in $[r,1]$\\
$a\ge a_0$ & $\pi_0$ & $1$ & None\\
\bottomrule
\end{tabular}\\[8pt]
\end{center}
The equation in the second row has a unique solution in $(\pi_0,1)$. The distribution $\Fp$ forms a saddle point of $\Loss_\lambda$ over $\calF$ and $\calM_{\Rand}$ with the reserve CDF
\[
K(t)=\begin{cases}
\beta,&a\le t<r,\\
\lambda H(y/t;\pi),&r\le t\le1.
\end{cases}
\]
The minimax value is the weighted benchmark at $\Fp$ minus the seller's revenue,
\begin{equation}
\begin{aligned}
\VR(\lambda,a)&=\lambda\widehat W(y,\pi)-A(y)-nD(\pi)\pos{a\,g(\pi)-y},\\
\widehat W(y,\pi)&=\Bench(\Fp)=A(y)+naL(\pi)+ny[I(y)-I(\pi)].
\end{aligned}
\label{eq:randval}
\end{equation}
\end{proposition}

The next four paragraphs collect facts that the proof uses.

\paragraph{The benchmark.}
By \eqref{eq:fb}, $\Bench(\Fp)=ka+(r-a)A(\pi)+\int_r^1A(y/t)\dd t$. Substituting $q=y/t$ and integrating by parts with $A'=nD$, the last integral equals $A(y)-rA(\pi)+ny[I(y)-I(\pi)]$. Using $k-A(\pi)=nL(\pi)$ gives the second line of \eqref{eq:randval}.

\paragraph{Revenue of a reserve.}
Consider the revenue \eqref{eq:vick} at $\Fp$ as a function of the reserve $t$. On $(r,1)$ the tail is $q=y/t$, and the derivative of revenue is $A(q)-qA'(q)-C(q)=0$ by \eqref{eq:count}. Hence every reserve in $[r,1]$ earns $A(y)$. On $(a,r)$ the tail is constant, and the derivative is $A(\pi)-C(\pi)=n\pi D(\pi)$, which is positive for $\pi<1$. A reserve in $(a,r)$ then earns less than the reserve $r$.

It remains to prove \eqref{eq:floor-price}. If at least $k$ rivals are high, only high buyers can win, and they pay the $k$th highest rival bid with or without the reserve $r$. If $j<k$ rivals are high, the $k$th highest rival bid is $a$. Without a reserve, a buyer then wins with probability $g_j(\pi)$ and pays $a$. With the reserve $r$, she wins if her value is high and pays $r$. Averaging over $j$ and summing over buyers gives the claim. The last equality in \eqref{eq:gavg} follows from \eqref{eq:gj} and \eqref{eq:conditional}.

\paragraph{Cutoffs.}
By \eqref{eq:order}, $\HP(\pi_0)<1/h(\pi_0)=1/\lambda=\HP(\ahi)$. Since $\HP$ is decreasing, $\ahi<\pi_0$. By \eqref{eq:gavg} and \eqref{eq:gj}, $q<g(q)<1$ on $(0,1)$, and therefore $\pi_0<a_0<1$. Hence $\alo<\ahi<\pi_0<a_0<1$.

\paragraph{The capped average.}
Let $Q$ be the $k$th smallest of $n-1$ independent uniform draws, as in \eqref{eq:average}. It has survival function $D$ and density $-D'$, and $-D'/h=D/q$ by \eqref{eq:count}. For $q\le\pi$, the numerator in \eqref{eq:capavg} is therefore the integral of $-D'/h$ from $q$ to $\pi$ plus the remaining probability $D(\pi)$ times $1/h(\pi)$. This shows that
\[
H(q;\pi)=\E\!\left[\frac1{h(\min\{Q,\pi\})}\,\middle|\,Q>q\right].
\]
For $q>\pi$ we define $H$ by the same formula, which gives $H(q;\pi)=1/h(\pi)$. Since $1/h$ is strictly decreasing, $H(q;\pi)$ is nonincreasing in $q$, strictly so for $q<\pi$, and strictly decreasing in $\pi$ for every $q\in(0,1)$. It is also continuous. The function $g$ is strictly increasing, because $L'=-D$ gives $g'=-LD'/D^2>0$ on $(0,1)$.

\proofhead{Proof of \Cref{thm:rand} and \Cref{prop:rand-full}.}\label{app:rand-saddle}
We show that $\pi$ is well defined, that $K$ and $\Fp$ are best responses to each other, and that both are unique. We then compare $K$ with fixed reserves.

\paragraph{The equation for $\pi$.}
Let $\alo<a<a_0$. By the monotonicity of $g$ and $H$, the function $\pi\mapsto H(a\,g(\pi);\pi)$ is continuous and strictly decreasing. At $\pi=\pi_0$ we have $a\,g(\pi_0)<\pi_0$ because $a<a_0$, so its value exceeds $1/h(\pi_0)=1/\lambda$. At $\pi=1$ its value is $\HV(a)<1/\lambda$ because $a>\alo$. Hence $\lambda H(a\,g(\pi);\pi)=1$ has a unique solution in $(\pi_0,1)$.

At the solution $a\,g(\pi)<\pi$, since otherwise $H(a\,g(\pi);\pi)=1/h(\pi)<1/\lambda$. Together with $g(\pi)>\pi$, this gives $a<r<1$ for $r=a\,g(\pi)/\pi$. Since $h(\pi)>h(\pi_0)=\lambda$, we also have $0<\beta<1$. At the solution, $H(a\,g(\pi);\pi)$ is strictly decreasing in $a$ as well. Hence $\pi$ decreases continuously in $a$, from $1$ at $\alo$ to $\pi_0$ at $a_0$, and $\beta=\lambda/h(\pi)$ increases continuously from zero to one.

\paragraph{Nature's best response.}
In all three cases $K$ is a CDF. It equals $\beta=\lambda/h(\pi)$ on $[a,r)$ and increases on $[r,1]$ from $\lambda H(\pi;\pi)=\beta$ to $\lambda H(y;\pi)=1$. We now apply \Cref{lem:layer}. On $(r,1)$, differentiating \eqref{eq:capavg} shows that $tK'(t)+h(y/t)K(t)=\lambda$, so the slope \eqref{eq:slope} vanishes at $q=y/t$. On $(a,r)$ the slope is $\lambda-\beta h(q)$, which vanishes at $q=\pi$ if $\beta>0$. If $\beta=0$, then $\pi=1$, and $\ell_t=\lambda A$ is maximized at $q=1$. In each case the maximizer is unique and equals the tail probability of $\Fp$ at $t$. Hence $\Fp$ is the unique worst case for $K$.

\paragraph{The seller's best response.}
In the first case, $\Fp=\Fstar$ and $K=G$, and the claim follows from \Cref{prop:full}. In the second case $y=a\,g(\pi)$. By \eqref{eq:floor-price}, the seller then earns $A(y)$ both without a reserve and with every reserve in $[r,1]$, and she earns less with a reserve in $(a,r)$. In the third case $r=1$ and $a\,g(\pi_0)\ge\pi_0=y$, so using no reserve is at least as good as the reserve one and strictly better than any reserve in between. In all cases $K$ is a best response to $\Fp$, which proves the saddle point. Combining the benchmark with \eqref{eq:floor-price} gives the value \eqref{eq:randval}. In the first case it is $V$, and in the third it is $V_a$, because using no reserve is optimal.

\label{app:unique}
\paragraph{Uniqueness.}
We showed that the worst case of $K$ is unique. For $a\le\alo$, the uniqueness of $K$ follows from \Cref{prop:lotteries}, because $\VR=V$. For $a>\alo$, let $\widehat K$ be the CDF of any optimal reserve distribution. By the saddle point, $\widehat K$ maximizes revenue against $\Fp$, and $\Fp$ is a worst case for $\widehat K$. Reserves in $(a,r)$ earn less than the reserve $r$, so $\widehat K$ is supported on $\{a\}\cup[r,1]$. We show in three steps that $\widehat K=K$.

\paragraph{No atom at one.}
Suppose that $\widehat K$ has an atom at one. Change $\Fp$ by capping all values at $1-\epsilon$. The expected revenue at the reserve one falls from $A(y)>0$ to zero, whereas the benchmark and the revenue at every other fixed reserve converge to their old values as $\epsilon\downarrow0$. By bounded convergence the loss is strictly higher for small $\epsilon>0$, a contradiction. This completes the case $a\ge a_0$, where $r=1$. From now on, let $\alo<a<a_0$.

\paragraph{The distribution on $(r,1)$.}
Change the tail $y/t$ on $(r,1)$ to $y/t+\epsilon\psi(t)$, where $\psi$ is a smooth function with compact support in $(r,1)$. Both signs of small $\epsilon$ are feasible, because the derivative of $y/t$ is negative and bounded away from zero. Since $\Fp$ is a worst case for $\widehat K$, the derivative of the loss at $\epsilon=0$ is zero. By \eqref{eq:fb}, \eqref{eq:vick}, and $C'=hA'$, this means that
\[
\int_r^1\psi(t)A'(y/t)\left(\lambda-h(y/t)\widehat K(t)\right)\dd t=\int_{(r,1)}t\,\psi(t)A'(y/t)\dd\widehat K(t).
\]
Since $\psi$ is arbitrary, $\widehat K$ is absolutely continuous on $(r,1)$ and solves the same linear differential equation as $K$. Both solutions tend to one as $t\uparrow1$, because $\widehat K$ has no atom at one. Hence $\widehat K=K$ on $(r,1]$, and by right continuity also at $r$.

\paragraph{The atom at the floor.}
We have $\widehat K(a)\le\widehat K(r)=K(r)=\beta$. Suppose that $\widehat K(a)<\beta$. Since $\widehat K$ is constant on $[a,r)$, the loss at each price level in $(a,r)$ is $\lambda A(q)-\widehat K(a)C(q)$. Its derivative at $q=\pi$ is $A'(\pi)\bigl(\lambda-h(\pi)\widehat K(a)\bigr)>0$, because $\beta h(\pi)=\lambda$. Now let Nature move a small probability from the value $a$ to a value $t_0\in(a,r)$. The tail rises on $[a,t_0)$ and is unchanged elsewhere, so sales at reserves in $[r,1]$ do not change. The loss thus increases, a contradiction. Hence $\widehat K(a)=\beta$, and $\widehat K=K$.

\paragraph{The value of randomization.}
A fixed reserve above $a$ is never optimal in $\calM_{\Rand}$. If it were, its worst-case loss would be attained at $\Fp$, by the saddle point. But the proof of \Cref{thm:fixed} shows that no distribution attains it. By the uniqueness of $K$, using no reserve is optimal in $\calM_{\Rand}$ if and only if $a\ge a_0$. Hence a random reserve is strictly better than the best fixed reserve if and only if $a<a_0$. At $a=a_f$, the reserve $t_f>a$ is an optimal fixed reserve, but it is not optimal in $\calM_{\Rand}$. Randomization thus strictly improves on it, and therefore $a_f<a_0$. \Halmos

\paragraph{The case of a single unit.}
For $k=1$, the cutoff $a_0$ and the fixed reserve $t_f$ in \Cref{prop:fixed-full} simplify to $a_0=n\lambda/[(1+\lambda)n-1]$ and $t_f=\lambda/(n+\lambda)$, as in \citet[Theorem~3 and Proposition~C-5]{abb-support}.

\section{Proofs for Section \ref{sec:standard}}
\label{app:standard}

\subsection{Proofs for Section \ref{sec:std-result}}
\proofhead{Proof of \Cref{thm:std}.}\label{app:stdproof}
The classes of mechanisms are nested, so $V\le\VS\le\VR\le V_a$. We define the cutoff $a_s$, prove the equalities in the theorem, and then show that the other inequalities are strict. The equalities for $a>\alo$ use the lower bound in \Cref{lem:ramsey}, and the strict inequality $\VS<\VR$ uses the construction in \Cref{sec:improve}.

\paragraph{The cutoff.}
Recall that $\pi_0\in(0,1)$ is the probability of the value $1$ in the worst case without a reserve, and that $a_0=\pi_0/g(\pi_0)$, where $g(\pi_0)$ is the weighted average of the $g_j(\pi_0)$ over $j<k$ in \eqref{eq:gavg}. Let $a_s=\pi_0/g_{k-1}(\pi_0)$. By \eqref{eq:gj}, $g_{k-1}(\pi_0)>\pi_0$, and hence $a_s<1$. Since $g_j(\pi_0)$ is strictly decreasing in $j$, the average $g(\pi_0)$ is at least its smallest term $g_{k-1}(\pi_0)$. Hence $a_0\le a_s$, with equality if and only if $k=1$.

\paragraph{Equalities.}
If $a\le\alo$, the optimal auction in \Cref{thm:main} is a Vickrey auction with a common random reserve. Hence $V=\VS=\VR$.

Let $a\ge a_s$. We apply \Cref{lem:ramsey} in the form \eqref{eq:stdlower} with $\pi=\pi_0$ and $r=1$. Then $\Fp$ is the worst case without a reserve. For every $j<k$ we have $a\,g_j(\pi_0)\ge a\,g_{k-1}(\pi_0)\ge\pi_0$, so the positive parts in \eqref{eq:stdlower} can be dropped. By \eqref{eq:gavg} and \eqref{eq:floor-price},
\[
A(\pi_0)+n\sum_{j<k}P_j(\pi_0)\bigl(a\,g_j(\pi_0)-\pi_0\bigr)
=A(\pi_0)+nD(\pi_0)\bigl(a\,g(\pi_0)-\pi_0\bigr)=\Rev(\Vick(a),\Fp).
\]
The lower bound on $\VS$ is therefore the loss of the auction without a reserve at its worst case, which is $V_a$. Hence $\VS=\VR=V_a$.

Let $k=1$ and $\alo<a<a_0=a_s$. We apply \Cref{lem:ramsey} with $\pi$ and $r$ from \Cref{prop:rand-full}. The sum in \eqref{eq:stdlower} has only the term $j=0$, which vanishes because $g=g_0$ and $\pi r=a\,g_0(\pi)$. The bound is then $\lambda\Bench(\Fp)-A(\pi r)$, which equals $\VR$ by \eqref{eq:randval}. Hence $\VS=\VR$.

\paragraph{Strict inequalities.}
If $a>\alo$, then $V<\VS$ by \Cref{thm:necessary}. If $k>1$ and $\alo<a<a_s$, then $\VS<\VR$ by the construction in \Cref{sec:improve}, which \Cref{app:construct} completes.

\paragraph{When no reserve is optimal.}
An auction without a reserve is optimal among standard mechanisms if and only if $\VS=V_a$. We have shown this equality for $a\ge a_s$. If $a<a_0$, then $\VS\le\VR<V_a$, because by \Cref{thm:rand} randomizing the reserve strictly improves on every fixed reserve, including no reserve. If $a_0\le a<a_s$, then $k>1$ and $a>\alo$, and hence $\VS<\VR\le V_a$. \Halmos

\subsection{Proofs for Section \ref{sec:improve}}
\label{app:construct}
\paragraph{A better standard mechanism.}
Let $1<k<n$ and $\alo<a<a_s$. We prove that some standard mechanism has a strictly smaller worst-case loss than the best common reserve. Let $\pi$, $r$, and $\beta$ be as in \Cref{prop:rand-full}, with $\beta=1$ if $a\ge a_0$. We call the optimal common reserve the \emph{original auction}. The \emph{modified auction} adds the rule of \Cref{sec:improve} when no reserve is used. We show that the modified auction earns more at every distribution close to $\Fp$, and that the loss of the original auction is below $\VR$ by a fixed amount at every other distribution. Using the modified auction with a small probability then lowers the worst-case loss.

\paragraph{The change in revenue.}
\Cref{sec:improve} shows that $\pi r>a\,g_{k-1}(\pi)$. We fix the price $t$ halfway between $a\,g_{k-1}(\pi)/\pi$ and $r$. Then $\pi t>a\,g_{k-1}(\pi)$, and $a<t<r$ because $g_{k-1}(\pi)>\pi$. By the calculation in \Cref{sec:improve}, the modified auction earns more than the original one at $\Fp$ by
\[
\kappa=n\beta P_{k-1}(\pi)\bigl(\pi t-a\,g_{k-1}(\pi)\bigr)>0.
\]

For other distributions, we need the change in revenue at each bid profile. Let $N$ be the number of bids that are at least $t$. When no reserve is used, the rule changes revenue in only two cases. If $N=k$, each of the $k$ winners has exactly $k-1$ rivals who bid at least $t$, so she pays $t$ instead of $v^{(k+1)}$. If $N=k-1$, the lowest winner bids less than $t$ and is excluded, and the seller loses her payment of $v^{(k+1)}$. The change is
\begin{equation}
k\bigl(t-v^{(k+1)}\bigr)\one\{N=k\}-v^{(k+1)}\one\{N=k-1\}.
\label{eq:change}
\end{equation}

\paragraph{Two kinds of distributions.}
Fix $\epsilon$ with
\[
0<\epsilon<\min\!\left\{t-a,\ \pi,\ 1-\pi,\ \frac\kappa{2k(1+4n)}\right\},
\]
and consider any $F\in\calF$.

\emph{Case 1: $\Prob_F(v_i>a+\epsilon)\le\pi+\epsilon$ and $\Prob_F(v_i\ge t)\ge\pi-\epsilon$.} We show that the modified auction earns at least $\kappa/2$ more than the original one at $F$. Generate each buyer's values under $F$ and under $\Fp$ from the same uniform quantile, where smaller quantiles correspond to higher values. A buyer whose quantile is below $\pi-\epsilon$ bids at least $t$ in both profiles. A buyer whose quantile is above $\pi+\epsilon$ bids at most $a+\epsilon<t$ under $F$ and $a$ under $\Fp$.

If no quantile lies in $[\pi-\epsilon,\pi+\epsilon]$, then $N$ is the same in both profiles, and all bids below $t$ are within $\epsilon$ of $a$. The changes \eqref{eq:change} in the two profiles then differ by at most $k\epsilon$. With probability at most $2n\epsilon$, some quantile lies in this interval. The two changes then differ by at most $2k$, because each is at most $k$ in absolute value. Since no reserve is used with probability $\beta\le1$, the expected gains at $F$ and at $\Fp$ differ by at most $k\epsilon+2n\epsilon\cdot2k=k(1+4n)\epsilon<\kappa/2$. The gain at $F$ is therefore more than $\kappa/2$.

\emph{Case 2: one of the two conditions fails.} We show that the loss of the original auction at $F$ is below $\VR$ by at least a constant $\delta>0$ that does not depend on $F$. By \Cref{lem:layer}, this loss is a constant plus an integral over price levels. By the proof of \Cref{prop:rand-full}, $\Fp$ maximizes the integrand at every level. At the levels in $(a,r)$, the integrand is $B_\beta(q)=\lambda A(q)-\beta C(q)$, where $q$ is the probability that a value exceeds the level. Its derivative $A'(q)(\lambda-\beta h(q))$ is positive for $q<\pi$ and negative for $q>\pi$, because $h$ is strictly increasing and $\beta h(\pi)=\lambda$.

If the first condition fails, then $q>\pi+\epsilon$ at every level in $(a,a+\epsilon)$. If the second fails, then $q<\pi-\epsilon$ at every level in $(t,r)$. In either case the loss is below $\VR$ by at least
\[
\delta=\min\{\epsilon,r-t\}\bigl(B_\beta(\pi)-\max\{B_\beta(\pi-\epsilon),B_\beta(\pi+\epsilon)\}\bigr)>0.
\]

\paragraph{The mixture.}
Use the modified auction with probability $\theta=\min\{1,\delta/(2k)\}$ and the original auction otherwise. This mechanism is standard, because both auctions are. In Case 1 its loss is at most $\VR-\theta\kappa/2$. In Case 2 the rule lowers expected revenue by at most $k$, so the loss is at most $\VR-\delta+\theta k\le\VR-\delta/2$. Since $\theta$, $\kappa$, and $\delta$ do not depend on $F$, the worst-case loss is strictly smaller than $\VR$. \Halmos

\subsection{Proofs for Section \ref{sec:stdlower}}
\proofhead{Proof of \Cref{lem:ramsey}.}\label{app:ramsey}
\textbf{The bound as a formula.}\enspace As in \Cref{sec:improve}, we call a value high if it is at least $r$ and low otherwise. If the seller in the lemma rejects all low bids, she runs $\Vick(r)$ and earns $A(\pi r)$ at $\Fp$. A buyer faces $j<k$ high rivals with probability $P_j(\pi)$. If her low bids are rejected, she pays $r$ when her value is high, or $\pi r$ in expectation. If they are accepted, she pays $a$ whenever she wins, or $a\,g_j(\pi)$ in expectation, with $g_j$ as in \eqref{eq:gj}. The seller chooses the larger of the two for each $j$. The lemma therefore states that every standard mechanism $M$ satisfies
\begin{equation}
\sup_{F\in\calF}\Loss_\lambda(M,F)\ \ge\ \lambda\Bench(\Fp)-A(\pi r)-n\sum_{j<k}P_j(\pi)\pos{a\,g_j(\pi)-\pi r},
\label{eq:stdlower}
\end{equation}
where $\pos{x}=\max\{x,0\}$.

To prove this, fix a standard mechanism $M$ and let $y=\pi r$. By \eqref{eq:env} we may assume that a buyer with value $a$ has utility zero, so that all payments lie in $[0,1]$. We replace the atom of $\Fp$ at the floor by many values just above it. We choose these values after observing $M$, so that the rivals' low bids do not help $M$ to predict whether a low bid is among the $k$ highest. At the resulting distribution, $M$ earns at most $A(y)$ plus $n$ times the sum in \eqref{eq:stdlower}, up to a small error.

\paragraph{The perturbed distribution.}
Let $\epsilon>0$ with $a+\epsilon<r$. With probability $\pi$, draw a high value as under $\Fp$. With probability $1-\pi$, draw a low value uniformly from $m$ distinct points in $(a,a+\epsilon)$, which we choose below. The $n$ values are i.i.d.\ draws from this distribution.

Fix a buyer $i$ and rival bids $\vmi$, and let $w_i(\vmi)=x_i(a+\epsilon,\vmi)$. Since $x_i$ is nondecreasing in the buyer's own bid, she wins with probability at most $w_i(\vmi)$ if her value is low, and at least $w_i(\vmi)$ if she bids between $a+\epsilon$ and $r$. Given that her value is high, its distribution is $F_{r,0}$. By \eqref{eq:identity} with $\mu=u=r$ and $c=0$,
\[
\pi\,\E[p_i(v_i,\vmi)\mid v_i\text{ high}]\ \le\ y\,x_i(1,\vmi)-\pi(r-a-\epsilon)\,w_i(\vmi).
\]
If her value is low, she pays at most $(a+\epsilon)w_i(\vmi)$. Since $M$ is standard, she pays only if fewer than $k$ rivals bid more than she does. Let $\rho_i(\vmi)$ be the probability of this event for a low value drawn as above. Together,
\[
\E[p_i(v_i,\vmi)]\ \le\ y\,x_i(1,\vmi)+w_i(\vmi)\Bigl((1-\pi)(a+\epsilon)\rho_i(\vmi)-\pi(r-a-\epsilon)\Bigr).
\]
A buyer has value one with probability $y$. The first term on the right, summed over buyers, is therefore in expectation the number of sales to buyers with value one, which is at most $A(y)$.

We call the second term the \emph{contribution of low bids}. If at least $k$ rivals are high, it is zero, because $w_i(\vmi)=0$. Suppose that $j<k$ rivals are high. A buyer with a low value then competes with $n-1-j$ low rivals for $k-j$ units. If $\rho_i(\vmi)$ were equal to $(k-j)/(n-j)$, the expression in parentheses would be $a\,g_j(\pi)-y$ up to $\epsilon$, as desired. But $\rho_i(\vmi)$ is larger if the low rivals' bids are lower, and $M$ could make $w_i(\vmi)$ large precisely in this case. We now choose the $m$ points to rule this out. On them, $w_i$ will depend, up to a small error, only on the \emph{order} of the low rivals' bids, that is, on which low rival bids the most, which the second most, and so on.

\paragraph{Ramsey's theorem.}
Round $w_i$ down to a multiple of $\epsilon$, so that it takes finitely many values. With two buyers and one unit, there is at most one low rival, and infinitely many of her low bids lead to the same rounded value.

With three buyers and one unit, there can be two low rivals. We then need an infinite set of points such that \emph{all} pairs of points from this set lead to the same rounded values. To find it, take any point $t_1$ from an infinite set. Infinitely many of the other points form pairs with $t_1$ that lead to the same values, whichever of the two rivals bids more. Keep only these points, take $t_2$ from them, and continue in this way. In the resulting sequence $t_1,t_2,\dots$, the values for a pair depend only on the point that was chosen first. There are finitely many possible values, so infinitely many points of the sequence lead to the same values with all later points. These points form the desired set.

The theorem of \citet{ramsey} extends this argument from pairs to sets of any size $e$. If each $e$-element subset of an infinite set is given one of finitely many colors, then there is an infinite subset all of whose $e$-element subsets have the same color.

\paragraph{The choice of the low values.}
Start with an infinite set of points in $(a,a+\epsilon)$. If $j<k$ rivals are high, the low rivals' bids form a set of $e=n-1-j$ points. For every buyer $i$, every set of $j$ high rivals, and every order in which the other rivals can bid the $e$ points, average $w_i$ over the values of the high rivals and round down to a multiple of $\epsilon$. The color of the $e$ points is the list of these rounded averages. There are finitely many colors, because the list is finite and each entry takes finitely many values.

Apply Ramsey's theorem for $j=0$, then to the resulting infinite subset for $j=1$, and so on up to $j=k-1$. In the final infinite set, for every $j<k$, all subsets of size $n-1-j$ have the same color. Take any $m\ge n$ of its points as the low values. For each buyer and each set of high rivals, the rounded average now depends only on the order of the low rivals' bids, as long as these are distinct.

\paragraph{Bounding the contribution of low bids.}
Fix a buyer $i$ and a set of $j<k$ high rivals, and condition on the order of the low rivals' bids, assuming that they are distinct. The rounded average is then a constant $\hat w\in[0,1]$. If buyer $i$ also has a low value, and it differs from those of her rivals, it is equally likely to take each of the $n-j$ positions among the low values, whatever the order of the rivals. In $k-j$ of these positions, fewer than $k$ rivals bid more. The expected contribution of low bids is therefore at most
\[
\hat w\left((1-\pi)a\,\frac{k-j}{n-j}-\pi(r-a)\right)+O\!\left(\epsilon+\frac1m\right)
\ \le\ \pos{a\,g_j(\pi)-y}+O\!\left(\epsilon+\frac1m\right),
\]
because the expression in the large parentheses equals $a\,g_j(\pi)-y$. The error $\epsilon$ comes from the rounding and from replacing $a+\epsilon$ by $a$. The error $1/m$ comes from low values that coincide, which happens with probability at most $n(n-1)/(2m)$. The constants depend only on $n$.

Averaging over the rivals' bids and summing over buyers, we find that $M$ earns at most
\[
A(y)+n\sum_{j<k}P_j(\pi)\pos{a\,g_j(\pi)-y}+O\!\left(\epsilon+\frac1m\right).
\]
The benchmark is at least $\Bench(\Fp)$, because the low values lie above $a$. Letting $m\to\infty$ and then $\epsilon\to0$ proves \eqref{eq:stdlower}. \Halmos

\subsection{Proofs for Section \ref{sec:order}}
\proofhead{Proof of \Cref{prop:no-saddle}.}\label{app:order}
For $a\le\alo$ the claim follows from \eqref{eq:saddle}, since $\Mstar$ is standard. Let $\alo<a<1$. The proof has three steps. We first construct, for any given $F$, a standard mechanism that uses the details of $F$, and bound its loss. We then maximize this bound over $F$. Finally, we use \Cref{lem:ramsey} to show that $\VS$ is strictly larger than the maximum.

\paragraph{Quantiles.}
Fix $F$, and let $v(q)$ be its nonincreasing quantile function, where small quantiles correspond to high values. Let
\[
R(q)=\sup_{0<z\le q}z\,v(z),\qquad f(q)=-D'(q).
\]
The function $R$ is nondecreasing and satisfies $aq\le R(q)\le q$. We generate the values from independent uniform quantiles, which resolves ties uniformly. A buyer with quantile $q$ is among the first $k$ with probability $D(q)$, so
\[
\Bench(F)=n\int_0^1D(q)v(q)\dd q.
\]

\paragraph{A price that depends on the rivals.}
Draw independent uniform priority marks $U_i$, where smaller marks come first. Assign to a report $t$ of buyer $i$ the quantile $Q_i(t)=\Prob_F(v_i>t)+U_i\Prob_F(v_i=t)$. At truthful reports the quantiles are independent and uniform, because each atom fills its quantile interval uniformly, and almost surely their order agrees with the order by bid and priority. For a given buyer let $Q$ be the $k$th smallest quantile among her rivals. At truthful reports, $Q$ has survival function $D$ and density $f$.

Choose a number $z\in(0,Q)$ as a function of the rivals' reports and marks. The buyer wins if she is among the first $k$ by bid and priority and bids at least $v(z)$, and she then pays her critical bid. If $Q=0$, which has probability zero at truthful reports, she does not win. We apply this rule to all buyers at once. At most $k$ of them win, since one common order determines who is among the first $k$. The rule is standard, and it is truthful for all reports in $[a,1]$ because $z$ does not depend on the buyer's own report.

With truthful reports, the buyer's own quantile is below $z$ with probability $z$. She then wins almost surely, because $z<Q$, and pays at least $v(z)$. Given the rivals' reports and marks, her expected payment is thus at least $z\,v(z)$. Let $z$ be the first number in a fixed enumeration of the rationals in $(0,Q)$ for which $z\,v(z)$ is within a given tolerance of $R(Q)$. Such a rational exists because $v$ is nonincreasing, so that lowering $z$ slightly reduces $z\,v(z)$ at most slightly. This choice is measurable. Letting the tolerance tend to zero, the supremum of the revenue of standard mechanisms at $F$ is at least $n\int_0^1f(q)R(q)\dd q$.

Recall that $\Theta=D-\lambda I$, so that $\Theta'(q)=\lambda D(q)/q-f(q)$. Since $v(q)\le R(q)/q$, the weighted benchmark is at most $n\int_0^1\lambda D(q)R(q)/q\dd q$. Subtracting the revenue gives
\begin{equation}
\inf_{M\in\calM_{\Std}}\Loss_\lambda(M,F)\ \le\ n\int_0^1\Theta'(q)R(q)\dd q.
\label{eq:known}
\end{equation}
The integral is finite because $R(q)\le q$.

\paragraph{Maximizing the bound.}
By \eqref{eq:count}, $\Theta'=(D/q)(\lambda-h)$, which is positive below $\pi_0$ and negative above. Let $z=R(\pi_0)\in[a\pi_0,\pi_0]$. For given $z$, the right-hand side of \eqref{eq:known} is largest if $R$ is as large as possible below $\pi_0$ and as small as possible above. Since $R$ is nondecreasing and $aq\le R(q)\le q$, this means
\[
R(q)=\min\{q,z\}\ \text{ for }q\le\pi_0,\qquad R(q)=\max\{z,aq\}\ \text{ for }q\ge\pi_0.
\]
Let $\Phi(z)$ be the value for this $R$. Since $R(q)$ depends on $z$ only for $q$ between $z$ and $\min\{1,z/a\}$, where it equals $z$,
\[
\Phi'(z)=n\bigl(\Theta(\min\{1,z/a\})-\Theta(z)\bigr).
\]
By the sign of $\Theta'$, the function $\Theta$ increases strictly below $\pi_0$ and decreases strictly above. Moreover, $\Theta(1)=0$, and $\Theta(q)>0$ for $\alo<q<1$ by \Cref{app:mainproof}.

On $[a\pi_0,\min\{a,\pi_0\}]$ we have $z\le\pi_0\le z/a\le1$, so $\Phi'$ is strictly decreasing. It is positive at $z=a\pi_0$, where $z/a=\pi_0$ maximizes $\Theta$. At the right endpoint it is negative. If $a>\pi_0$, this holds because $z=\pi_0$ maximizes $\Theta$. If $a\le\pi_0$, then $\Phi'(z)=-n\Theta(z)<0$ on all of $[a,\pi_0]$, because $z\ge a>\alo$. Hence $\Phi$ has a unique maximizer $\hat z$, and $a\pi_0<\hat z<\min\{a,\pi_0\}$. For every $F$, the left-hand side of \eqref{eq:known} is at most $\Phi(\hat z)$.

\paragraph{A strict comparison.}
It remains to show that $\VS>\Phi(\hat z)$. We first find a distribution at which the auction without a reserve has the loss $\Phi(\hat z)$. For any $F$, the revenue of this auction is $n\int_0^1f(q)\,q\,v(q)\dd q$, because each of the $k$ units sells for $v^{(k+1)}$ and the $(k+1)$st smallest of $n$ uniform quantiles has density $nqf(q)/k$. Its loss is therefore $n\int_0^1\Theta'(q)\,q\,v(q)\dd q$, the right-hand side of \eqref{eq:known} with $q\,v(q)$ in place of $R(q)$. Let $\pi=\hat z/a$, so that $\pi_0<\pi<1$. For the quantile function $v(q)=\min\{1,\max\{a,\hat z/q\}\}$, the product $q\,v(q)$ is the maximizing function $R$ for $z=\hat z$. The loss at this distribution is thus $\Phi(\hat z)$.

We now lower the values at quantiles slightly below $\pi$ to the floor. Choose $\pi'\in(\pi_0,\pi)$ so close to $\pi$ that $a\,g_{k-1}(\pi')>\hat z$. This is possible because \eqref{eq:gj} gives $a\,g_{k-1}(\pi)>a\pi=\hat z$. Apply \Cref{lem:ramsey} to the distribution $\Fp$ with $\pi'$ in place of $\pi$ and $r=\hat z/\pi'\in(a,1)$. Every price in $[r,1]$ then earns $\pi'r=\hat z$ from a single buyer. Since $g_j\ge g_{k-1}$ for $j<k$, all terms inside the positive parts in \eqref{eq:stdlower} are positive, so it is best to accept low bids for every $j$. The lower bound on $\VS$ is therefore the loss of the auction without a reserve at this distribution. Compared with the previous distribution, only the values at quantiles in $(\pi',\pi)$ have changed, from $\hat z/q$ to $a$. The loss without a reserve is thus larger by
\[
n\int_{\pi'}^{\pi}\Theta'(q)(aq-\hat z)\dd q>0,
\]
since both factors are negative on $(\pi',\pi)$. Hence $\VS>\Phi(\hat z)$, which proves the strict inequality. \Halmos

\section{Proofs for Section \ref{sec:ratio}}
\label{app:ratio}

\subsection{Proofs for Section \ref{sec:ratio-opt}}
\label{app:zero}
\paragraph{The zero of the minimax value.}
Let $1\le k\le n$ and $0<a<1$, and let $\mathcal C$ be $\calM$ or one of the classes in \Cref{sec:classes}. Raising the weight from $\lambda_1$ to $\lambda_2$ increases the loss of every mechanism at every $F$ by $(\lambda_2-\lambda_1)\Bench(F)$, which lies between $ka(\lambda_2-\lambda_1)$ and $k(\lambda_2-\lambda_1)$. Taking the supremum over $F$ and the infimum over mechanisms gives, for $\lambda_1<\lambda_2$,
\begin{equation}
ka(\lambda_2-\lambda_1)\ \le\ V_{\mathcal C}(\lambda_2,a)-V_{\mathcal C}(\lambda_1,a)\ \le\ k(\lambda_2-\lambda_1).
\label{eq:secant}
\end{equation}
Hence $V_{\mathcal C}(\cdot,a)$ is continuous and strictly increasing. At $\lambda=0$ the loss is minus the revenue. The auction without a reserve always earns at least $ka$, and no mechanism earns more at the point mass at $a$, so $V_{\mathcal C}(0,a)=-ka<0$. At $\lambda=1$ the unrestricted value is positive by \eqref{eq:V}, and the values of the other classes are at least as large. Therefore $V_{\mathcal C}(\cdot,a)$ has a unique zero, and it lies in $(0,1)$.

This zero is the maximin ratio $\alpha_{\mathcal C}$. A mechanism whose worst-case loss at this weight is at most $\epsilon$ guarantees a ratio within $\epsilon/(ka)$ of the zero, because $\Bench(F)\ge ka$. At any larger weight the minimax loss is positive, so no larger ratio can be guaranteed.

In the unrestricted class, let $\Mstar$ and $\Fstar$ be the saddle point of \Cref{prop:full} at $\lambda=\alpha$. Its value is zero, so $\Loss_\alpha(\Mstar,F)\le0\le\Loss_\alpha(M,\Fstar)$ for all $F$ and $M$. Dividing by $\Bench(F)$ and $\Bench(\Fstar)$ shows that $\Mstar$ has a ratio of at least $\alpha$ at every $F$ and that no mechanism has a ratio above $\alpha$ at $\Fstar$. Hence $\Mstar$ and $\Fstar$ also form a saddle point for the ratio.

\paragraph{A floor of zero.}
If $a=0$, the maximin ratio of every class is zero. By \eqref{eq:identity}, no mechanism earns more than $n\mu$ against the equal-revenue distribution that starts at $\mu$. The benchmark is at least the mean of a single draw, which is $\mu(1-\log\mu)$. The ratio is therefore at most $n/(1-\log\mu)$, which tends to zero as $\mu\downarrow0$. No single distribution with a positive benchmark forces a ratio of zero on all auctions, since some positive price sells with positive probability.

\paragraph{Formulas for the ratio.}
Let $k<n$ and $0<a<1$, and let $\tau$ be the cutoff in \Cref{thm:ratio}. If $a\le\tau$, then $\alpha=A(a)/W(a)$. If $a>\tau$, there is a unique $\mu\in(0,a)$ that satisfies the second equality in
\begin{equation}
\alpha=\frac{J(\mu)}{I(\mu)-L(\mu)}=\frac{ck+(1-c)A(\mu)}{ck+(1-c)W(\mu)},\qquad c=\frac{a-\mu}{1-\mu},
\label{eq:alphapool}
\end{equation}
and the maximin ratio is the common value. The first equality says that $\mu$ is the cutoff $\ahi$ at the weight $\lambda=\alpha$, and the last expression is the seller's share of the benchmark at $\Fstar$. We prove these formulas together with the theorem.

\proofhead{Proof of \Cref{thm:ratio}.}\label{app:ratioproof}
The saddle point is shown above. It remains to locate $a$ relative to the cutoffs $\alo(\lambda)$ and $\ahi(\lambda)$ of \Cref{thm:main} at the weight $\lambda=\alpha$. We show that $a>\alo(\alpha)$ always holds and that $a<\ahi(\alpha)$ if and only if $a<\tau$. Let $\sigma=A/W$ and $\Lambda=1/\HP=J/(I-L)$.
By \Cref{lem:averages}, $\Lambda$ increases strictly from zero to infinity, and $\Lambda(\ahi(\lambda))=\lambda$ by \eqref{eq:cuts}. The cutoff $\tau$ is the solution in $(0,1)$ to $\sigma(\tau)=\Lambda(\tau)$. We show below that it is unique, with $\sigma>\Lambda$ below $\tau$ and $\sigma<\Lambda$ above it.

\paragraph{The first regime cannot arise.}
Fix $\lambda>0$. The function $\lambda W(q)-A(q)$ tends to zero as $q\downarrow0$, and its derivative $n(\lambda I(q)-D(q))$ is positive on $(0,\alo(\lambda))$. The function is therefore positive on $(0,\alo(\lambda)]$. If $a\le\alo(\lambda)$, then $V(\lambda,a)$ is its value at $\alo(\lambda)$, and hence $V(\lambda,a)>0$. Since $V(\alpha,a)=0$, we have $a>\alo(\alpha)$.

\paragraph{The two cases.}
Suppose first that $\sigma(a)\ge\Lambda(a)$, and let $\lambda=\sigma(a)$. Then $\lambda W(a)-A(a)=0$, so $a>\alo(\lambda)$ by the preceding argument. Moreover, $\lambda\ge\Lambda(a)$ means that $a\le\ahi(\lambda)$. Nature's atom is therefore $a$, and $V(\lambda,a)=\lambda W(a)-A(a)=0$. Hence $\alpha=\sigma(a)$.

Suppose instead that $\sigma(a)<\Lambda(a)$. For $0<\mu\le a$, consider the weight $\Lambda(\mu)$. Its upper cutoff is $\mu\le a$, so $V(\Lambda(\mu),a)$ is given by \eqref{eq:V} for the high regime, with the atom $\mu$ and the shift $c$ in \eqref{eq:alphapool}. As $\mu$ increases from zero to $a$, the weight increases strictly from zero to $\Lambda(a)$. By \eqref{eq:secant}, the value then increases strictly and continuously from $-ka$ to $\Lambda(a)W(a)-A(a)>0$. It has a unique zero $\mu\in(0,a)$, and $\alpha=\Lambda(\mu)$. Setting \eqref{eq:V} to zero and solving for the weight gives the second equality in \eqref{eq:alphapool}. In this case $\ahi(\alpha)=\mu<a$. In the first case, $a\le\ahi(\alpha)$, with equality if and only if $\sigma(a)=\Lambda(a)$. Thus $a<\ahi(\alpha)$ if and only if $\sigma(a)>\Lambda(a)$.

\paragraph{A single crossing.}
It remains to show that $\sigma-\Lambda$ changes sign exactly once, from positive to negative. All functions are evaluated at $q$. Let $\varrho=q/(1-q)$, $T=C+k\varrho$, and $S=I-DA/T$. By \eqref{eq:count} and $nL=k-A$, we have $A-nqJ=(1-q)C+qk=(1-q)T$. Since $W=A+nqI$ and $J+L=(1-q)D$, it follows that
\[
A(I-L)-WJ=I(A-nqJ)-A(J+L)=(1-q)\,T\,S.
\]
Hence $\sigma-\Lambda$ has the sign of $S$. To study its slope, let $E=Ah-C$ and $\omega=q(k-A)/A$. From $qI'=-D$, $qD'=-hD$, $qA'=A-C$, and $qT'=h(A-C)+k\varrho/(1-q)$ we obtain
\begin{align*}
\frac{qT^2}DS'&=-T^2+hAT-(A-C)T+qAT'\\
&=(A+k\varrho)(Ah-T)+\frac{Ak\varrho}{1-q}\\
&=(A+k\varrho)\,\varrho\left(\frac E\varrho-\frac{k\omega}{1+\omega}\right),
\end{align*}
where the last step uses $Ah-T=E-k\varrho$ and $(1-q)(A+k\varrho)=A(1+\omega)$. We show that $E/\varrho$ increases strictly and $\omega$ decreases strictly, so that the factor in large parentheses increases strictly.

First, $E'=Ah'$ because $A'h=C'$ by \eqref{eq:count}. Differentiating $h=kP_k/D$ gives $q(1-q)h'/h=k-\E[Z\mid Z<k]\ge1$. Hence $q(1-q)E'-E\ge Ah-E=C>0$. Since $q(1-q)\varrho'=\varrho$, this means that $E/\varrho$ increases strictly. It starts at zero, because $A=O(q)$, $h=O(q^k)$, and $C=O(q^{k+1})$ near zero.

Second, $A^2\omega'=A(k-A)-knqD$. Here $A\le nq$, and \eqref{eq:conditional} gives $k-A=nL=n(1-q)D(1-\gamma)\le k(1-q)D$. The derivative is therefore negative, and $\omega$ decreases strictly from $k/n$ to zero.

The factor in large parentheses is thus negative near zero and positive near one, so $S$ is first strictly decreasing and then strictly increasing. Since $S(0+)=\infty$ and $S(1-)=0$, it crosses zero exactly once, from above, while it is decreasing. The crossing point is $\tau$.

\paragraph{Conclusion.}
We have shown that $a>\alo(\alpha)$ and that $a<\ahi(\alpha)$ if and only if $a<\tau$. The auction at $\lambda=\alpha$ therefore uses both formats if $a<\tau$ and only pooling otherwise. By \Cref{thm:necessary}, $a>\alo(\alpha)$ also implies $\VS(\alpha,a)>0$, and hence $\astd<\alpha$. By \Cref{cor:sale}, a requirement to sell all units lowers the ratio if and only if $a<\tau$. Finally, $\tau$ is smaller than the cutoff $\ahi(1)$ for regret, because $A<W$ gives $\Lambda(\tau)=\sigma(\tau)<1=\Lambda(\ahi(1))$. \Halmos

\proofhead{Proof of \Cref{prop:ratio-cs}.}\label{app:ratiocs}
We use the notation of the proof of \Cref{prop:cs}. For $k<n$, a hat denotes the pair in which one unit is added ($m=k+1$) or one buyer is removed ($m=n$). The normalized quantities $p=A/k$, $x=nqD/k$, and $y=nqI/k$ satisfy \eqref{eq:step}. We show that $\widehat\alpha<\alpha$ and, if there are still fewer units than buyers, $\widehat\tau>\tau$. Both parts of the proposition follow.

\paragraph{The ratio.}
Fix $\lambda\in(0,1)$. Recall that $V(\lambda,a)$ is the maximum of the bound $\Psi$ in \Cref{sec:bound} over $(0,1]$. With $w=1-c$ as before, we have
\[
\Psi(\mu)=k(1-\lambda)\bigl(w(\mu)N(\mu)-1\bigr),\qquad
N(\mu)=1-p(\mu)+\frac\lambda{1-\lambda}\,y(\mu),
\]
for $\mu<1$. By $A'=nD$ and $I'=-D/q$, we have $\mu p'(\mu)=x(\mu)$ and $\mu y'(\mu)=y(\mu)-x(\mu)$. Together with \eqref{eq:step}, this gives
\[
\mu N'(\mu)=-x(\mu)+\frac\lambda{1-\lambda}\bigl(y(\mu)-x(\mu)\bigr)=m\bigl(N(\mu)-\widehat N(\mu)\bigr).
\]
Hence $\mu^{-m}N(\mu)$ has derivative $-m\mu^{-m-1}\widehat N(\mu)$. Since $N(1)=0$,
\begin{equation}
N(\mu)=m\mu^m\int_\mu^1\nu^{-m-1}\widehat N(\nu)\dd\nu .
\label{eq:Nstep}
\end{equation}

Now let $\lambda=\widehat\alpha$, which lies in $(0,1)$ by \Cref{app:zero}. Then $\widehat V(\lambda,a)=0$. Since $w$ does not depend on $n$ or $k$, this gives $w(\nu)\widehat N(\nu)\le1$ for all $\nu\in(0,1)$. Since $w$ is nondecreasing, $\widehat N(\nu)\le1/w(\nu)\le1/w(\mu)$ for $\mu\le\nu<1$. By \eqref{eq:Nstep}, $w(\mu)N(\mu)\le1-\mu^m<1$, and therefore $\Psi(\mu)<0$ for every $\mu\in(0,1)$. Moreover, $\Psi(1)=-(1-\lambda)k<0$. The maximum of $\Psi$ is therefore negative, so $V(\widehat\alpha,a)<0$. Since $V(\cdot,a)$ is strictly increasing with zero $\alpha$, it follows that $\widehat\alpha<\alpha$.

\paragraph{The cutoff.}
Suppose that there are still fewer units than buyers in the second pair. Let $\varrho$, $T$, $S$, $E$, and $\omega$ be as in the proof of \Cref{thm:ratio}, where we showed that $S>0$ if and only if $q<\tau$. The same holds for the second pair, so it suffices to show that $\widehat S(\tau)>0$. Let $r=T/k$. Since $C=A-nqD$, we have $r=p-x+\varrho$, and $ry-px=nqTS/k^2$ has the sign of $S$. For the second pair, \eqref{eq:step} gives $\widehat r=r-hx/m$, and hence
\[
m^2\bigl(\widehat r\,\widehat y-\widehat p\,\widehat x\bigr)=(mr-hx)\bigl((m-1)y+x\bigr)-(mp-x)\bigl((m-1)x+hx\bigr).
\]
We evaluate this at $q=\tau$, where $S=0$ and hence $ry=px$. Substituting $y=px/r$ and collecting terms, we find that the right side equals
\[
x\bigl(mr+(m-1)x\bigr)\left(1-\frac{hp}r\right).
\]
Since $x$ and $r$ are positive, it remains to show that $hp<r$. This is equivalent to $E=Ah-C<k\varrho$. Since $S$ crosses zero from above at $\tau$, we have $S'(\tau)\le0$. By the formula for $S'$ in the proof of \Cref{thm:ratio}, $E/\varrho\le k\omega/(1+\omega)<k$ at $\tau$. \Halmos

\subsection{Proofs for Section \ref{sec:ratio-classes}}
\proofhead{Proof of \Cref{prop:ratio-reserve}.}\label{app:corratio}
\textbf{Reduction to cutoffs.}\enspace By \Cref{app:zero}, each ratio is the unique weight at which the minimax value of its class is zero. By \eqref{eq:VA}, $\alpha_a$ is therefore the solution $\lambda$ to
\begin{equation}
ka(1-\lambda)=(1-a)B(\pi_0),
\label{eq:ratio-floor}
\end{equation}
where $B=\lambda A-C$ and $\pi_0=\pi_0(\lambda)$ is defined by $h(\pi_0)=\lambda$. At this weight $V_a=0$, so $\arand=\alpha_a$ if and only if $\VR=V_a$, and $\astd=\alpha_a$ if and only if $\VS=V_a$. By \Cref{thm:rand,thm:std}, these conditions are $a\ge a_0(\lambda)$ and $a\ge a_s(\lambda)$, respectively, where $a_0(\lambda)=\pi_0/g(\pi_0)$ and $a_s(\lambda)=\pi_0/g_{k-1}(\pi_0)$, with $g_{k-1}$ and $g$ as in \eqref{eq:gj} and \eqref{eq:gavg}. We show that, at $\lambda=\alpha_a$, each inequality changes from false to true exactly once as $a$ increases.

\paragraph{Unique cutoffs.}
For each $\lambda\in(0,1)$, let $a(\lambda)$ be the floor that solves \eqref{eq:ratio-floor}, that is, the floor at which $\alpha_a=\lambda$. We compare the odds $x/(1-x)$ of $a(\lambda)$, $a_0(\lambda)$, and $a_s(\lambda)$. Write $\pi=\pi_0(\lambda)$, which increases with $\lambda$, and recall that $\zeta(q)=qD(q)/L(q)$. Since $g(\pi)-\pi=L(\pi)/D(\pi)$ and $g_{k-1}(\pi)-\pi=(1-\pi)/(n-k+1)$, the three odds, each divided by $\lambda=h(\pi)$, are
\begin{equation}
\frac{B(\pi)}{k\lambda(1-\lambda)},\qquad\frac{\zeta(\pi)}{h(\pi)},\qquad\frac{(n-k+1)D(\pi)}{(n-k)P_{k-1}(\pi)},
\label{eq:odds}
\end{equation}
respectively. The last one uses $h(q)=q/w(q)$ with $w$ as in \eqref{eq:width}.

The first expression increases strictly from zero to infinity as $\lambda$ goes from zero to one. Indeed, $B(\pi)/\lambda=\max_q\bigl(A(q)-C(q)/\lambda\bigr)$ is positive and increasing in $\lambda$, and it is at most $A(\pi)$, which tends to zero as $\lambda\downarrow0$. In particular, $a(\lambda)$ increases strictly from zero to one. The third expression is nonincreasing because $D/P_{k-1}$ is, and we show below that the second is nonincreasing too.

The first expression therefore crosses the second at exactly one weight $\lambda_0$ and the third at exactly one weight $\lambda_s$. Let $\tau_0=a(\lambda_0)$ and $\tau_s=a(\lambda_s)$, which lie in $(0,1)$. Then $a\ge a_0(\alpha_a)$ if and only if $\alpha_a\ge\lambda_0$, that is, $a\ge\tau_0$. In the same way, $a\ge a_s(\alpha_a)$ if and only if $a\ge\tau_s$. By \Cref{thm:std}, $a_0=a_s$ at every weight if $k=1$, so $\tau_0=\tau_s$. If $k>1$, then $a_0<a_s$ at every weight. The first expression thus reaches the second at a smaller weight than the third, and $\tau_0<\tau_s$.

\paragraph{The second expression is nonincreasing.}
We write $h/\zeta$ as an average of ratios of $w$ and use that $w$ is convex. By \eqref{eq:width}, $w$ is a positive linear combination of the functions $(1-q)^{i+1}/q^i$ for $0\le i\le k-1$. Their second derivatives are $i(i+1)(1-q)^{i-1}/q^{i+2}\ge0$, so $w$ is convex. For $0<\nu<1$, define $z=z(q,\nu)\ge q$ by $D(z)=\nu D(q)$. Since $w=-D/D'$, we have $\partial z/\partial q=w(z)/w(q)$. Substituting $\nu=D(z)/D(q)$ in $L(q)=\int_q^1D(z)\dd z$ gives
\[
\frac{h(q)}{\zeta(q)}=\frac{L(q)}{D(q)w(q)}=\int_0^1\frac{w(z(q,\nu))}{w(q)}\dd\nu,\qquad
\frac{\partial}{\partial q}\log\frac{w(z(q,\nu))}{w(q)}=\frac{w'(z(q,\nu))-w'(q)}{w(q)}\ge0,
\]
where the inequality holds because $w$ is convex and $z\ge q$. Hence $\zeta/h$ is nonincreasing.

\paragraph{Standard mechanisms.}
It remains to compare $\astd$ with $\arand$. Let $\lambda=\arand$, so that $\VR=0$. Since $V\le\VR=0$, we have $a>\alo$ at this weight, as in the proof of \Cref{thm:ratio}. For $k=1$, \Cref{thm:std} gives $\VS=\VR=0$, and hence $\astd=\arand$.

Let $1<k<n$. If $a\ge\tau_s$, then $\astd=\alpha_a\le\arand\le\astd$, so the two ratios are equal. Conversely, suppose that $\astd=\arand$. Then $\VS=\VR=0$ at $\lambda=\arand$. Since $a>\alo$, \Cref{thm:std} implies that $V_a=0$ as well. Thus $\astd=\alpha_a$, and therefore $a\ge\tau_s$. \Halmos

\label{app:compute}
\paragraph{Computing the ratio of the best random reserve.}
For $a\ge\tau_0$, $\arand=\alpha_a$ solves \eqref{eq:ratio-floor}. For $a<\tau_0$, $\arand$ can be found from a single equation in $\pi$. Let $y=a\,g(\pi)$, let $H$ and $\widehat W$ be as in \eqref{eq:capavg} and \eqref{eq:randval}, and consider the values $\pi\in(0,1)$ with $y<\pi$. Among them, the equation
\begin{equation}
\frac1{H(y;\pi)}=\frac{A(y)}{\widehat W(y,\pi)}
\label{eq:ratio-direct}
\end{equation}
has a unique solution, and the common value of the two sides is $\arand$.

\emph{Existence.} At $\lambda=\arand$ we have $a>\alo$, as shown above. Moreover, $a<a_0$, because otherwise $V_a=\VR=0$ and $\arand=\alpha_a$, which contradicts $a<\tau_0$. The second case of \Cref{prop:rand-full} therefore applies. Its parameter $\pi$ satisfies $y<\pi$ and $\lambda H(y;\pi)=1$. By \eqref{eq:randval}, $\VR=0$ means that $\lambda\widehat W(y,\pi)=A(y)$. Hence $\pi$ solves \eqref{eq:ratio-direct}, with common value $\lambda=\arand$.

\emph{Uniqueness.} Since $\pi/g(\pi)=\zeta(\pi)/(1+\zeta(\pi))$ is strictly increasing and tends to one, the values $\pi$ with $y<\pi$ form an interval with upper endpoint one. As shown in the proof of \Cref{prop:rand-full}, $\pi\mapsto H(a\,g(\pi);\pi)$ is strictly decreasing, so the weight $\lambda(\pi)=1/H(y;\pi)$ is strictly increasing. Fix $\pi$ in the interval, and take $\alo$, $\pi_0$, and $a_0$ at the weight $\lambda(\pi)$. Since $y<\pi$, we have $H(y;\pi)>1/h(\pi)$. Hence $h(\pi_0)=\lambda(\pi)<h(\pi)$, so $\pi_0<\pi<1$ and
\[
\HV(a)=H(a\,g(1);1)<\frac1{\lambda(\pi)}<H(a\,g(\pi_0);\pi_0).
\]
The first inequality implies $a>\alo$. The second implies $a\,g(\pi_0)<\pi_0$, because $H(q;\pi_0)=1/h(\pi_0)=1/\lambda(\pi)$ for $q\ge\pi_0$, and hence $a<a_0$. Thus $\pi$ is the parameter in the second case of \Cref{prop:rand-full} at the weight $\lambda(\pi)$, where $\VR=\lambda(\pi)\widehat W(y,\pi)-A(y)$. The left side of \eqref{eq:ratio-direct} therefore exceeds the right side exactly when $\VR>0$ at this weight, that is, when $\lambda(\pi)>\arand$. The two sides are equal only if $\lambda(\pi)=\arand$, which holds for at most one $\pi$. \Halmos

\subsection{Proofs for Section \ref{sec:numbers}}
\label{app:stdbound}
\paragraph{An upper bound for standard mechanisms.}
We derive the upper bound on $\astd$ that \Cref{tab:ratio} reports for several units. Let $k<n$ and $0<a<1$. By \Cref{app:zero}, $\VS=0$ at the weight $\lambda=\astd$. Fix any $0<\pi<1$ and $a<r\le1$, and let $y=\pi r$. The right side of \eqref{eq:stdlower} is a lower bound on $\VS$, so at $\lambda=\astd$ it is at most zero. Solving for $\astd$ gives
\[
\astd\ \le\ \frac{A(y)+n\sum_{j<k}P_j(\pi)\pos{a\,g_j(\pi)-y}}{\widehat W(y,\pi)},
\]
where $g_j$ is defined in \eqref{eq:gj}, and $\widehat W(y,\pi)=\Bench(\Fp)$ is given in \eqref{eq:randval}.

\paragraph{The numbers in the text.}
Every pair $(\pi,r)$ with $0<\pi<1$ and $a<r\le1$ gives a valid bound. We chose the pairs below numerically to make the bounds as tight as possible. For $n=8$, the entries for $k=4$ and $k=7$ in the third row of \Cref{tab:ratio} are the values of the upper bound, rounded up, at the following pairs.
\par\vspace{8pt}
\begin{center}
\renewcommand{\arraystretch}{1.15}
\setlength{\tabcolsep}{11pt}
\begin{tabular}{@{}lcc@{}}
\toprule
& $k=4$ & $k=7$\\
\midrule
$a/b=0.25$ & $(0.415,0.320)$ & $(0.814,0.279)$\\
$a/b=0.5$ & $(0.372,0.669)$ & $(0.767,0.576)$\\
\bottomrule
\end{tabular}\\[8pt]
\end{center}
For $k=1$, the entries equal those for the best random reserve, because $\astd=\arand$ by \Cref{prop:ratio-reserve}. To bound the gain over the best random reserve for eight buyers, we minimized the upper bound over $(\pi,r)$ for $k=2,\dots,7$ and $a/b=0.005,0.010,\dots,0.995$. It exceeds $\arand$ by at most $1.29$ percentage points, with the largest difference at $k=3$ and $a/b=0.14$. For $k=1$ and $k=8$, there is no gain. The lower bound of $0.682$ on $\VS$ in \Cref{sec:std-result}, for two units, three buyers, $a=0.3$, and $\lambda=1$, is the right side of \eqref{eq:stdlower} at $(\pi,r)=(0.804,0.337)$, rounded down.

\proofhead{Proof of \Cref{prop:large}.}\label{app:large}
Let $\ell=-\log a$ and $\rho=k/n$, and let $Y\sim\Bin(n,\rho)$. For part (i), we show that
\begin{equation}
\frac1{1+\ell}\ \le\ \arand\ \le\ \astd\ \le\ \frac{1+\delta}{1+(1-\delta)\ell},\qquad
\delta=\frac{\E\bigl[\pos{k-Y}\bigr]}k\le\frac1{2\sqrt k}.
\label{eq:large}
\end{equation}
Both bounds tend to $1/(1+\ell)$ as $k$ grows.

\paragraph{The lower bound.}
Use no reserve with probability $1/(1+\ell)$, and otherwise draw the reserve from the density $1/[(1+\ell)s]$ on $[a,1]$. A buyer with one of the $k$ highest values $v$ pays at least the reserve $s$ whenever $s\le v$. Her expected payment is therefore at least
\[
\frac a{1+\ell}+\int_a^v\frac{s}{(1+\ell)s}\dd s=\frac v{1+\ell}.
\]
Adding over these $k$ buyers shows that revenue is at least the share $1/(1+\ell)$ of the $k$ highest values at every profile.

\paragraph{The upper bound.}
Let $\epsilon>0$ with $a'=a+\epsilon<1$. With probability $\rho$, draw a buyer's value from the equal-revenue distribution $F_{a',0}$, and call it high. Otherwise draw it uniformly from $(a,a')$, and call it low. Then $Y$ is the number of high values. Let $M$ be a standard mechanism, and fix the rivals' bids. By \eqref{eq:identity}, a buyer with a high value pays at most $a'$ in expectation. A buyer with a low value pays at most $a'$ times her probability of winning. Low values are distinct almost surely, so at most $\pos{k-Y}$ of them are among the $k$ highest values, and only these can be served. Since $\E[Y]=k$, revenue is at most $a'k(1+\delta)$.

For the benchmark, choose $\min\{Y,k\}$ of the buyers with high values at random, and fill the remaining $\pos{k-Y}$ places with other buyers. The mean of $F_{a',0}$ is $a'(1-\log a')$, so the benchmark is at least $k\bigl[(1-\delta)a'(1-\log a')+\delta a\bigr]$. Dividing and letting $\epsilon\to0$ gives the upper bound in \eqref{eq:large}. Finally, $\E[Y]=k$ implies $\E[\pos{k-Y}]=\frac12\E|Y-k|\le\frac12\sqrt{k(1-\rho)}$, and hence $\delta\le1/(2\sqrt k)$.

\paragraph{The optimal mechanism.}
For part (ii), let $\rho\to\theta\in(0,1)$. We show that $\alpha$ converges to \mbox{$1/[1+\log(\theta/a)]$} if $\theta\log(\theta/a)\ge1-a$. Otherwise it converges to $a/[a+(1-a)x]$, where $x\in(0,1)$ solves $\log(1/x)=1+(1-a-\theta)x/a$.

 For $0<\mu\le a$, let $c=(a-\mu)/(1-\mu)$. By \Cref{lem:revenue}, no mechanism has a ratio above
\[
R_n(\mu)=\frac{ck+(1-c)A(\mu)}{ck+(1-c)W(\mu)}
\]
at $F_{\mu,c}$. By \Cref{app:zero}, $\alpha$ equals $R_n(\mu)$ at the atom of the worst case, which is at most $a$. Thus $\alpha$ is the minimum of $R_n$ over $(0,a]$.

We compute the limit of $R_n$. The number of buyers above a price that each exceeds with probability $q$ has standard deviation at most $\sqrt n/2$. Hence $A(q)/n$ differs from $\min\{q,\rho\}$ by at most $1/(2\sqrt n)$. As in the proof of \Cref{lem:revenue}, $W(\mu)=k\mu+\int_\mu^1A(\mu/t)\dd t$. Replacing $A(q)/n$ by $\min\{q,\rho\}$ in this formula shows that $W(\mu)/n$ differs by at most $1/(2\sqrt n)$ from $\mu\bigl(1+\log(\rho/\mu)\bigr)$ if $\mu\le\rho$ and from $\rho$ otherwise. The denominator of $R_n$ is at least $ka$, so $R_n$ converges uniformly on $(0,a]$. The limit is $R(\mu)=1$ if $\mu>\theta$. If $\mu\le\theta$, substituting for $c$ and writing $x=\mu/\theta$ gives
\begin{equation}
\frac1{R(\mu)}=1+(1-a)\,\frac{x\log(1/x)}{a+(1-a-\theta)x}.
\label{eq:largeopt}
\end{equation}
Since $R$ is continuous, tends to one as $\mu\downarrow0$, and is below one for $\mu<\theta$, it has a minimum on $(0,a]$, and $\alpha$ converges to it.

\paragraph{The formula for the limit.}
It remains to maximize the fraction in \eqref{eq:largeopt} over $0<x\le\min\{a/\theta,1\}$. Its denominator equals $(a-\theta x)+(1-a)x$, which is positive because $\theta x\le a$. The derivative of the fraction has the same sign as
\[
\varphi(x)=a\Bigl(\log\frac1x-1\Bigr)-(1-a-\theta)x.
\]
It tends to infinity as $x\downarrow0$ and strictly decreases, because $-x\varphi'(x)$ is the denominator.

Suppose first that $\theta\log(\theta/a)\ge1-a$. Then $a<\theta$ and $\varphi(a/\theta)\ge0$, so the maximum is at $x=a/\theta$. The fraction there equals $\log(\theta/a)/(1-a)$, and $\alpha$ converges to $1/[1+\log(\theta/a)]$. This case holds exactly when $a$ is below a cutoff in $(0,\theta)$, because $\theta\log(\theta/a)-(1-a)$ strictly decreases in $a$ on $(0,\theta]$, tends to infinity as $a\downarrow0$, and is negative at $a=\theta$.

Otherwise $\varphi$ is negative at the upper end of the range, since $\varphi(a/\theta)<0$ if $a\le\theta$ and $\varphi(1)=\theta-1<0$ if $a>\theta$. The maximum is therefore at the zero of $\varphi$, where $\log(1/x)=1+(1-a-\theta)x/a$. The fraction there equals $x/a$, and $\alpha$ converges to $a/[a+(1-a)x]$. For $a=\theta=1/2$, we have $x=1/e$, and the limit is $e/(1+e)\approx0.731$.

Both limits exceed $1/(1+\ell)$. In the first case, this holds because $\theta<1$. In the second case, we need $(1-a)x/a<\ell$. If $x\le a$, the left side is at most $1-a<\ell$. If $x>a$, the equation for $x$ and $\theta x<a$ imply that the left side is $\log(1/x)-1+\theta x/a<\log(1/x)<\ell$. \Halmos

\section{Standard Mechanisms for a Single Unit}
\label{app:one}

For a single unit, \Cref{thm:std} states that a common random reserve is optimal among standard mechanisms. Theorem~2 of \citet{abb-support} instead states that, for every $a\ge\alo$, some \emph{generous} second-price auction is optimal in this class. We show that this fails for $\alo<a<a_0$, where every generous auction is strictly worse than the best common random reserve. The two papers agree on the unrestricted problem and on second-price auctions with random reserves.

The generous auction in their Definition~7 uses a random reserve, with one exception: if the second-highest bid is exactly $a$, it always allocates to a highest bidder. The exception is meant to avoid losing a sale when values are low. But it does not help in the worst case without a reserve (\Cref{sec:fixed}), in which each value is $1$ with probability $\pi_0$ and $a$ otherwise. If the second-highest value is $a$, the exception applies, and the auction sells at the price $a$. If the second-highest value is $1$, every reserve is met, and the auction sells at the price $1$. In both cases, the seller earns the second-highest value, just as she would without a reserve.

Every generous auction therefore has a worst-case $\lambda$-regret of at least $V_a$, whatever the distribution of its reserve. By \Cref{thm:rand}, a common random reserve does strictly better if $a<a_0$. For example, consider regret with two buyers and $a=1/2$, where $a_0=2/3$. The worst-case regret of every generous auction is at least $0.25$, whereas the best random reserve has a worst-case regret of about $0.247$. If $a\ge a_0$, no reserve is optimal among standard mechanisms, and it is also a generous auction, whose reserve is always $a$.

The proof of optimality in their online appendix (Theorem~5) maximizes the regret over $F(v)$ separately for each $v>a$, with $F(a)$ held fixed, and so it misses that Nature can also change $F(a)$.

\end{APPENDICES}

\end{document}